\documentclass[11pt]{article}
\usepackage[letterpaper,margin=1in,headheight=14pt,footskip=30pt]{geometry}
\usepackage{amsmath,amssymb,amsthm,mathtools,microtype,xcolor,fancyhdr}
\usepackage{graphicx}
\usepackage{float}
\providecommand{\TechnicalIntro}{1}
\newif\iftechnicalintro
\ifnum\TechnicalIntro=1\relax
  \technicalintrotrue
\else
  \technicalintrofalse
  \usepackage{tikz}
\fi

\ifdefined\pdfminorversion
  \ifnum\pdfminorversion<7 \pdfminorversion=7\relax\fi
\fi

\definecolor{ink}{HTML}{14465B}
\definecolor{link}{HTML}{006861}
\usepackage[bookmarks=true,bookmarksopen=false,colorlinks=true,linkcolor=link,urlcolor=link,citecolor=link]{hyperref}
\theoremstyle{definition}
\newtheorem{definition}{Definition}
\usepackage{xspace}
\newcommand{\GL}{\textsf{Glauber dynamics}\xspace}
\newtheorem{theorem}{Theorem}
\newtheorem{lemma}{Lemma}
\newtheorem{proposition}{Proposition}
\newtheorem{corollary}{Corollary}
\newcommand{\E}{\mathbb E}
\newcommand{\TV}{\mathrm{TV}}
\newcommand{\KL}[2]{D_{\mathrm{KL}}(#1\Vert #2)}
\newcommand{\1}{\mathbf 1}
\newcommand{\Var}{\operatorname{Var}}

\newcommand{\ssroot}{https://github.com/KeShih/proper-coloring-rapid-mixing/blob/1d16bbff8e1a0b9b97e504be4b5ae4b12831b494}
\newcommand{\notehead}[2]{%
  \begin{center}\vspace*{-18pt}
  {\color{ink}\LARGE\bfseries #1\par}
  {\large #2\par}
  \vspace{6pt}
  \begin{tabular}{@{}c@{\hspace{3.2em}}c@{}}
    {\large Magnús M. Halldórsson} & {\large Chhaya Trehan}\\[2pt]
    \href{mailto:mmh@ru.is}{\texttt{mmh@ru.is}} &
    \href{mailto:chhayat@ru.is}{\texttt{chhayat@ru.is}}\\[3pt]
    \multicolumn{2}{c}{Reykjavík University}
  \end{tabular}
  \end{center}\vspace{-5pt}%
}
\newcommand{\frontheading}[1]{%
  \par\addvspace{7pt}\noindent{\color{ink}\normalsize\bfseries #1}\par\nobreak\noindent\ignorespaces}
\allowdisplaybreaks[1]
\begin{document}
\thispagestyle{plain}

\newcommand{\shorttitle}{Entropy tensorisation from random restrictions}
\hypersetup{
  pdftitle={Entropy tensorisation from random restrictions},
  pdfauthor={Magnús M. Halldórsson and Chhaya Trehan}
}
\newcommand{\mc}{\operatorname{mc}}
\newcommand{\dd}{\mathsf{d}}
\newcommand{\Ct}{C_{\rm pin}}
\newcommand{\Co}{C_{\rm full}}
\newcommand{\Id}{\mathrm I}
\newcommand{\osc}{\operatorname{osc}}
\setcounter{tocdepth}{3}
\hypersetup{bookmarksnumbered=true,bookmarksdepth=3}
\notehead{Entropy tensorisation from random restrictions}{One influence criterion for colourings and mutual choices}

\begingroup
\small
\setlength{\parskip}{2pt}
\setlength{\parindent}{0pt}
\pdfbookmark[1]{Abstract}{abstract}
\frontheading{Abstract}

We develop a criterion for approximate entropy tensorisation
on finite product spaces that remains effective even when
each coordinate interacts with a growing number of others.
Building on the random-block approach of Chen, Liu and
Vigoda~\cite{CLV23} and Blanca et al.~\cite{BCCPSV21},
we combine random restrictions with bounds on conditional
influences among free coordinates. In our graph-based
applications, the free vertices may form large connected
components, even in the presence of hard constraints.

Informally, entropy tensorisation allows us to bound
the relative entropy between two joint distributions
by comparing their conditional distributions one
coordinate at a time. A key algorithmic consequence
is that, for a target distribution $\mu$ on $n$
coordinates, each update of Glauber dynamics reduces
the relative entropy of the current distribution with
respect to $\mu$ by at least a $1/(Cn)$ fraction,
where $C$ is the tensorisation parameter.
When $C$ is independent of $n$, this contraction,
together with a mild additional assumption on the
conditional probabilities, implies that Glauber dynamics,
starting from any feasible initial configuration, mixes
to $\mu$ within total variation distance $\varepsilon$
in $O(n\log(n/\varepsilon))$ updates.

We apply our criterion to four sampling problems on
graphs, where each coordinate corresponds to a vertex
of a graph $G$. In each case, we obtain a tensorisation
constant $C$ that is independent of both the number
of vertices $n$ and the maximum degree $\Delta$ of $G$.
As a consequence, we obtain a mixing time bound of
$O(n\log(n/\varepsilon))$ updates for Glauber dynamics
in all four applications.

In particular, for uniform proper $q$-colourings of $G$,
we recover the entropy tensorisation and optimal mixing
time bounds of Shao and Shi~\cite{SS26v3} whenever
$q\geq\max\{\Delta+2,(1+\delta)\Delta\}$
for any fixed $\delta>0$.

For weighted proper list colourings, normalise the largest
weight in each list to one. These bounds hold if the total
list weight at each vertex $v$ is at least
$\deg(v)+\max\{2,\delta\Delta\}$. For weighted list Potts
models with both hard and soft constraints, the same condition
suffices when each degree is replaced by the sum of incident
edge penalties and $\Delta$ by the maximum such sum.

Our fourth application concerns mutual preferences on the
complete graph. Each of $n$ people chooses one other person
or abstains. Each pair of people who choose each other
contributes a reward factor $R\ge 1$ to the weight of the
configuration. Thus a configuration with $k$ such pairs
has probability proportional to $R^k$.
For any fixed $0<\delta<1$, we obtain the same bounds for
$1\leq R\leq n^{1-\delta}$.
We also determine the sharp asymptotic constant. For
$R=n^\gamma$ with fixed $0\le\gamma<1$, the optimal
tensorisation constant converges to
$1+\frac{\gamma}{2(1-\gamma)}$ as $n\to\infty$.

\pdfbookmark[1]{AI acknowledgement and formal verification}{ai-acknowledgment}
\frontheading{AI acknowledgement and formal verification}
With the help of OpenAI Astra, we initially developed our approach
based on random restrictions to study the mixing time of Glauber
dynamics for proper graph colourings at $q=\lceil 1.1555\Delta\rceil$.
Astra then extended the argument to $q\geq(1+\delta)\Delta$
for every fixed $\delta>0$ and all sufficiently large $\Delta$.
Its subsequent extension to weighted list colourings led to our
general criterion for approximate entropy tensorisation. Astra also
helped us identify further applications to weighted list Potts models
and mutual preferences. It developed most of the mathematical
arguments and wrote most of the manuscript and Lean code.

With AI assistance, the authors added the introduction
(Section~\ref{Sec:intro-human}) and improved the exposition of
Section~\ref{sec:criterion} to explain the main ideas behind the
proofs to a broad audience in theoretical computer science.
They are currently reviewing the remaining sections.

We used Lean to verify our general criterion for approximate entropy
tensorisation and the bounds it gives for colourings, Potts models
and mutual preferences. Some Lean proofs differ from those presented here.

\endgroup
\smallskip
\noindent\small\textcolor{ink}{\bfseries Read first}\quad
\hyperref[sec:our-approach]{Idea, p.~\pageref*{sec:our-approach}}\quad
\hyperref[master]{Theorem, p.~\pageref*{master}}\quad
\hyperref[sec:potts]{Colourings, p.~\pageref*{sec:potts}}\quad
\hyperref[sec:preferences]{Preferences, p.~\pageref*{sec:preferences}}\quad
\hyperref[sec:delete]{Deletion, p.~\pageref*{sec:delete}}\par\normalsize

\section{Introduction and Related Work}\label{Sec:intro-human}
Sampling from the joint distribution of a collection of
random variables may be computationally challenging even
when it is easy to sample each variable conditional on
the values of all the others. In this paper, we study
conditions under which we can exploit the ease of sampling
from these conditional distributions to efficiently
generate approximate samples from the joint distribution.

Let $\mu$ be the joint distribution of $n$ random
variables $X_1,\ldots,X_n$, where each $X_i$ takes
values in a finite set $\Omega_i$. We refer to an
element $x=(x_1,\ldots,x_n)$ of the product space
$\Omega=\prod_{i=1}^n \Omega_i$ as a \emph{configuration}.
The \emph{support} of $\mu$ is the set
$\operatorname{supp}(\mu)=\{x\in\Omega:\mu(x)>0\}$.
We call the configurations in this set \emph{feasible}.

A natural approach to sampling from $\mu$ is to run
\emph{Glauber dynamics}, a Markov chain on the set of
feasible configurations. The chain starts from an
arbitrary feasible configuration.
At each step, given the current configuration
$x=(x_1,\ldots,x_n)$, we choose a coordinate $i$
uniformly at random from $[n]$ and replace $x_i$ by a
value drawn from the conditional distribution
$\mu_i(\cdot\mid x_{-i})$, defined by
\[
    \mu_i(a\mid x_{-i})
    := \mu(X_i=a\mid X_{-i}=x_{-i}),
    \qquad a\in\Omega_i.
\]
Here $x_{-i}$ denotes the values of all coordinates of $x$
except coordinate $i$. We use $X_{-i}$ analogously.

Let $X^{(t)}$ denote the configuration after $t$ updates of
\GL, with $X^{(0)}$ denoting the initial configuration.
The distribution $\mu$ is stationary for \GL.
To see this, suppose that $X^{(t)}$ has distribution $\mu$.
An update at a fixed coordinate $i$ preserves the marginal
distribution of $X^{(t)}_{-i}$ and draws the new value at $i$
from its conditional distribution under $\mu$. The resulting
configuration therefore has distribution $\mu$ for every
choice of $i$, and hence also for a uniformly random choice.

Stationarity alone does not guarantee that \GL converges
to $\mu$ from every feasible initial configuration.
For this, we require that the chain be \emph{irreducible},
that is, any feasible configuration can be reached from
any other feasible configuration through a sequence of
single-coordinate updates, each occurring with positive
probability. Furthermore, since every feasible configuration
has a positive probability of remaining unchanged after an
update, the chain is \emph{aperiodic}. It follows from
the fundamental theorem of finite Markov chains
\cite[Section~1.5 and Theorem~4.9]{LP17}
that, if \GL is irreducible, then $\mu$ is its unique
stationary distribution and, for every feasible initial
configuration $x^{(0)}$,
\[
    \lim_{t\to\infty}
    \Pr\bigl(X^{(t)}=x \mid X^{(0)}=x^{(0)}\bigr)
    = \mu(x),
    \qquad \text{for every } x\in\Omega.
\]

How many updates of \GL suffice to bring the distribution
of $X^{(t)}$ within distance $\varepsilon$ of $\mu$, regardless
of the initial configuration? We measure this distance in
total variation.

\begin{definition}[Total variation distance]
\label{Def:TV-distance}
Let $\rho$ and $\mu$ be two probability distributions
on a finite set $\Omega$. The \emph{total variation
distance} between $\rho$ and $\mu$ is defined as
\[
    \|\rho-\mu\|_{\mathrm{TV}}
    := \frac{1}{2}\sum_{x\in\Omega}|\rho(x)-\mu(x)|
    = \max_{A\subseteq\Omega}|\rho(A)-\mu(A)|.
\]
\end{definition}
Observe that if $\|\rho-\mu\|_{\mathrm{TV}}\leq\varepsilon$,
then the probability of any event under $\rho$ differs
from its probability under $\mu$ by at most $\varepsilon$.
Thus, total variation distance provides a natural measure
of the quality of an approximate sample.

\begin{definition}[Mixing time {\cite[Section~4.5]{LP17}}]
\label{Def:mixing-time}
Let $P$ be the transition matrix of a finite, irreducible
and aperiodic Markov chain with state space $\mathcal X$
and stationary distribution $\mu$. For $0<\varepsilon<1$,
the \emph{mixing time} of the chain is defined as
\[
    t_{\mathrm{mix}}(\varepsilon)
    :=
    \min\left\{
        t\in\mathbb Z_{\geq 0} :
        \max_{x\in\mathcal X}
        \|P^t(x,\cdot)-\mu\|_{\mathrm{TV}}
        \leq\varepsilon
    \right\}.
\]
Here, $P^t(x,\cdot)$ denotes the distribution of the chain
after $t$ steps, starting from state $x$. By convention,
we write
$
    t_{\mathrm{mix}}:=t_{\mathrm{mix}}(1/4)
$.
\end{definition}

For \GL, $\mathcal X=\operatorname{supp}(\mu)$ and time is
measured in single-coordinate updates.

A common approach to bounding the mixing time of a reversible
Markov chain is to study its relaxation time, which is
determined by the eigenvalues of its transition matrix.

\begin{definition}[Spectral gap and relaxation time
{\cite[Section~12.2]{LP17}}]
\label{Def:relaxation-time}
Let $P$ be the transition matrix of a finite, irreducible,
aperiodic and reversible Markov chain with state space
$\mathcal X$ of size $N\geq 2$. By reversibility, the
eigenvalues of $P$ are real. Counting multiplicities,
we write them in non-increasing order as
\[
    1=\lambda_1>\lambda_2\geq\cdots\geq\lambda_N>-1.
\]
The \emph{spectral gap} of the chain is defined as
\[
    \operatorname{gap}(P):=1-\lambda_2,
\]
and its \emph{absolute spectral gap} is defined as
\[
    \operatorname{gap}_*(P)
    :=1-\max_{2\leq i\leq N}|\lambda_i|.
\]
The \emph{relaxation time} of the chain is defined as
the reciprocal of its absolute spectral gap, that is,
\[
    t_{\mathrm{rel}}
    :=\frac{1}{\operatorname{gap}_*(P)}.
\]
\end{definition}
As we show in Appendix~\ref{App:GL}, \GL is reversible with
respect to $\mu$ and its transition matrix has non-negative
eigenvalues. The two spectral gaps therefore coincide. When the
chain is irreducible and has at least two states, we obtain
\[
    t_{\mathrm{rel}}
    = \frac{1}{\operatorname{gap}(P)}
    = \frac{1}{1-\lambda_2}.
\]

The mixing time of a reversible Markov chain can be
bounded in terms of its relaxation time and the smallest
probability assigned to a state by its stationary
distribution. In particular, letting
$\mu_{\min}=\min_{x\in\mathcal X}\mu(x)$, it follows
from Levin and Peres~\cite[Theorem~12.4]{LP17} that
\begin{equation}
\label{eq:relaxation-mixing}
    t_{\mathrm{mix}}(\varepsilon)
    \leq t_{\mathrm{rel}}
    \log\left(\frac{1}{\varepsilon\mu_{\min}}\right).
\end{equation}

In many sampling problems the number of feasible configurations
is exponential in $n$. For example, if $\mu$ is uniform on
$|\mathcal X|=2^{\Theta(n)}$ states, then
$\log(1/\mu_{\min})=\Theta(n)$. Even if $t_{\mathrm{rel}}=O(n)$,
the relaxation time bound~\eqref{eq:relaxation-mixing} gives only
\[
    O\left(n^2+n\log(1/\varepsilon)\right).
\]
To obtain a sharper bound, we study how quickly the relative
entropy of the distribution of the chain with respect to $\mu$
decreases. We will see how entropy contraction can reduce the
dependence on $\mu_{\min}$ from $\log(1/\mu_{\min})$ to
$\log\log(1/\mu_{\min})$.

\begin{definition}[Relative entropy]
\label{Def:relative-entropy}
Let $\rho$ and $\mu$ be two probability distributions
on a finite set $\mathcal X$ such that
$\operatorname{supp}(\rho)\subseteq\operatorname{supp}(\mu)$.
The \emph{relative entropy}, also known as the
\emph{Kullback--Leibler (KL) divergence}, of $\rho$
with respect to $\mu$ is defined as
\[
    D_{\mathrm{KL}}(\rho\Vert\mu)
    :=
    \sum_{x\in\operatorname{supp}(\rho)}
    \rho(x)\log\frac{\rho(x)}{\mu(x)}.
\]
\end{definition}
Throughout this paper, $\log$ denotes the natural
logarithm, unless stated otherwise.

Pinsker's inequality connects relative entropy to the total
variation distance used to define mixing time
(Definition~\ref{Def:mixing-time}).

\begin{definition}[Pinsker's inequality~{\cite[Lemma~2]{Can22}}]
\label{def:pinsker}
For $\rho$ and $\mu$ as in Definition~\ref{Def:relative-entropy},
\begin{equation}
\label{eq:pinsker}
    \|\rho-\mu\|_{\mathrm{TV}}
    \leq
    \sqrt{\frac{1}{2}D_{\mathrm{KL}}(\rho\Vert\mu)}.
\end{equation}
\end{definition}

Let $\rho_t$ denote the distribution of $X^{(t)}$ when
\GL starts from a feasible configuration $x^{(0)}$.
By Pinsker's inequality~\eqref{eq:pinsker}, to prove $t_{\mathrm{mix}}(\varepsilon)\leq t$,
it suffices to show that
$D_{\mathrm{KL}}(\rho_t\Vert\mu)\leq 2\varepsilon^2$
for every such starting configuration.

\paragraph{Bounding the initial relative entropy.}

Since $\rho_0$ assigns probability $1$ to $x^{(0)}$, we have
\begin{equation}
\label{eq:initial-relative-entropy}
    D_{\mathrm{KL}}(\rho_0\Vert\mu)
    = \log\frac{1}{\mu(x^{(0)})}
    \leq \log\frac{1}{\mu_{\min}}.
\end{equation}

\paragraph{From entropy contraction to mixing time.}

Suppose that there exists a constant $C\geq 1$,
independent of $n$, such that each update of \GL
reduces the relative entropy by at least a $1/(Cn)$
fraction. In other words, for every $t\geq 0$,
\begin{equation}
\label{eq:entropy-contraction}
    D_{\mathrm{KL}}(\rho_{t+1}\Vert\mu)
    \leq
    \left(1-\frac{1}{Cn}\right)
    D_{\mathrm{KL}}(\rho_t\Vert\mu).
\end{equation}
We iterate entropy contraction~\eqref{eq:entropy-contraction} and use
the initial entropy bound~\eqref{eq:initial-relative-entropy} and $1-x\leq e^{-x}$ to obtain
\begin{align*}
    D_{\mathrm{KL}}(\rho_t\Vert\mu)
    &\leq
    \left(1-\frac{1}{Cn}\right)^t
    D_{\mathrm{KL}}(\rho_0\Vert\mu)
    \leq
    \exp\left(-\frac{t}{Cn}\right)
    \log\frac{1}{\mu_{\min}}.
\end{align*}

By Pinsker's inequality~\eqref{eq:pinsker}, any $t$ making this bound at most
$2\varepsilon^2$ is an upper bound on $t_{\mathrm{mix}}(\varepsilon)$.
Solving for $t$ gives, for
$0<\varepsilon\leq 1/2$ and $|\mathcal X|\geq 2$,
\begin{equation}
\label{eq:entropy-mixing}
    t_{\mathrm{mix}}(\varepsilon)
    \leq
    \left\lceil
    Cn\left(
        \log\log\frac{1}{\mu_{\min}}
        +\log\frac{1}{2\varepsilon^2}
    \right)
    \right\rceil.
\end{equation}

For the uniform distribution on $2^{\Theta(n)}$ states,
the entropy bound on mixing time~\eqref{eq:entropy-mixing} gives
$t_{\mathrm{mix}}(\varepsilon)=O\bigl(n\log(n/\varepsilon)\bigr)$.
For fixed $\varepsilon$ and $t_{\mathrm{rel}}=O(n)$, this improves the
relaxation time bound~\eqref{eq:relaxation-mixing} from $O(n^2)$ to $O(n\log n)$.

This leads us to the following question.

\begin{quote}
\emph{Under what conditions on the target distribution
$\mu$ does \GL satisfy the entropy contraction inequality
\eqref{eq:entropy-contraction}?}
\end{quote}

One sufficient condition is \emph{approximate entropy
tensorisation}. We show in Section~\ref{sec:our-approach}
how this implies the entropy contraction
inequality~\eqref{eq:entropy-contraction}. Our main challenge,
however, is to establish entropy tensorisation itself.
To this end, we first introduce two related notions of
independence that quantify the dependence among the
coordinates of a random configuration drawn from $\mu$,
even when each coordinate interacts with many others.

\paragraph{Spectral and entropic independence.}
Anari, Liu and Oveis Gharan~\cite{ALO20} introduced
\emph{spectral independence} to study the mixing of Glauber
dynamics. For any family of functions $f_i:\Omega_i\to\mathbb R$,
one for each coordinate $i$, it bounds the variance of
$\sum_i f_i(X_i)$ by a constant times the sum of the variances
of the individual functions. Anari, Jain, Koehler, Pham and
Vuong~\cite{AJKPV21} introduced the entropy analogue,
\emph{entropic independence}. It bounds the sum of the marginal
relative entropies over all coordinates by a constant times
the joint relative entropy.

\paragraph{From entropic independence to entropy tensorisation.}
Entropic independence concerns the marginal distributions
of individual coordinates. What happens if we instead
consider the conditional distribution of each coordinate
given the values of all the others? To understand how these
two perspectives relate to the joint relative entropy, we
use the chain rule for relative entropy.

\begin{definition}[Chain rule for relative entropy
{\cite[Theorem~2.5.3]{CT06}}]
\label{def:chain-rule}

Let $\rho$ and $\mu$ be joint distributions of a pair
$(Y,Z)$ with $\operatorname{supp}(\rho)\subseteq
\operatorname{supp}(\mu)$. Both $Y$ and $Z$ may be vectors
of finite-valued random variables. Write $\rho_Y$ and
$\mu_Y$ for the marginals of $Y$, and $\rho_Z(\cdot\mid y)$
and $\mu_Z(\cdot\mid y)$ for the conditional distributions
of $Z$ given $Y=y$. Then
\begin{equation}
\label{eq:chain-rule}
\begin{aligned}
    D_{\mathrm{KL}}(\rho\Vert\mu)
    &=
    \underbrace{
        D_{\mathrm{KL}}(\rho_Y\Vert\mu_Y)
    }_{\text{Marginal relative entropy of }Y}
    \\[6pt]
    &\quad+
    \underbrace{
        \mathbb{E}_{y\sim\rho_Y}
        \left[
        D_{\mathrm{KL}}\big(
        \rho_Z(\cdot\mid y)
        \Vert
        \mu_Z(\cdot\mid y)
        \big)
        \right]
    }_{\text{Expected conditional relative entropy of }
       Z\text{ given }Y}.
\end{aligned}
\end{equation}

\end{definition}
First we compare the marginals on $Y$. We then compare
the conditional distributions of $Z$ given the same value
of $Y$, averaging over $Y\sim\rho_Y$.

Return to the $n$ coordinates $X_1,\ldots,X_n$.
Let $V=[n]$ and let $\rho$ be any distribution with
$\operatorname{supp}(\rho)\subseteq\operatorname{supp}(\mu)$.
Write $D=D_{\mathrm{KL}}(\rho\Vert\mu)$.

We can reveal the coordinate values one at a time in any order.
By repeatedly applying the chain rule~\eqref{eq:chain-rule}, we can express $D$ as a sum of
$n$ terms, one for each coordinate. The individual contribution
of a fixed coordinate to $D$ may vary with the order, but the
sum of all $n$ contributions is always $D$.

\begin{itemize}
    \item \emph{Revealing coordinate $i$ first.}
    We compare the marginal distributions $\rho_i$ and $\mu_i$
    of $X_i$. The contribution of coordinate $i$ to $D$ is
    \[
        M_i := D_{\mathrm{KL}}(\rho_i\Vert\mu_i).
    \]

    \item \emph{Revealing coordinate $i$ last.}
    We have already revealed $X_{-i}$. The contribution of
    coordinate $i$ to $D$ is now the expected relative entropy
    between the two conditional distributions of $X_i$,
    \[
        e_i :=
        \mathbb{E}_{x_{-i}\sim\rho_{-i}}
        \left[
        D_{\mathrm{KL}}\big(
        \rho_i(\cdot\mid x_{-i})
        \Vert
        \mu_i(\cdot\mid x_{-i})
        \big)
        \right].
    \]
\end{itemize}

We say that $\mu$ satisfies \emph{entropic independence} with
constant $A\geq 1$ if, for every such $\rho$,
\begin{equation}
    \label{eq:ei}
    \sum_{i\in V} M_i \leq A D.
\end{equation}
By the data processing inequality~\cite[Corollary~2.18]{PW25}, $M_i\leq D$ for every
coordinate $i$. Indeed, if we reveal $X_i$ first in the chain
rule~\eqref{eq:chain-rule}, the remaining term is non-negative.
Summing gives entropic independence~\eqref{eq:ei} with $A=n$.
We seek an $A$ independent of $n$.

We say that $\mu$ satisfies \emph{approximate entropy
tensorisation}, also called \emph{single-coordinate
factorisation}, with constant $C$ if, for every such $\rho$,
\begin{equation}\label{eq:et}
    D \leq C\sum_{i\in V} e_i.
\end{equation}

For a product distribution $\mu$, both inequalities hold
with constant $1$, giving
\[
    \underbrace{\sum_{i\in V}M_i}
    _{\text{Marginal relative entropies}}
    \;\leq\;
    \underbrace{D}
    _{\text{Joint relative entropy}}
    \;\leq\;
    \underbrace{\sum_{i\in V}e_i}
    _{\text{Expected conditional relative entropies}}.
\]

\paragraph{Pinnings.}
A \emph{pinning} fixes the coordinates in $S\subseteq V$
to $x_S=(x_i)_{i\in S}$. It is \emph{feasible} if
\mbox{$\mu(X_S=x_S)>0$}, i.e., if $x_S$ extends to a feasible
configuration. The other coordinates are \emph{free}.
Entropic independence~\eqref{eq:ei} or approximate entropy
tensorisation~\eqref{eq:et} holds \emph{uniformly} if the same
constant works after every feasible pinning, including the empty pinning.

\paragraph{From block updates to single-coordinate updates.}
A \emph{block update} jointly resamples a set of coordinates
(the \emph{block}) under $\mu$ conditional on the values outside
the block.

Suppose entropic independence~\eqref{eq:ei} holds uniformly with constant
$A$ and $n\geq\lceil A\rceil$. Let $\rho'$ be the distribution
obtained from $\rho$ by \emph{one update} of a uniformly random
block of $\lceil A\rceil$ coordinates. By Anari~et~al.~\cite[Theorem~5]{AJKPV21},
for some $c_A>0$ depending only on $A$,
\[
    \KL{\rho'}{\mu}
    \leq \left(1-\frac{c_A}{n^A}\right)\KL{\rho}{\mu}.
\]
The entropy contraction inequality~\eqref{eq:entropy-contraction}
concerns a single coordinate. The bound for a joint update need
not hold when we update the same coordinates one at a time.

Consider a distribution $\mu$ on $n$ fair bits $X_1,\ldots,X_n$,
where $X_1$ and $X_2$ are constrained to agree. The remaining
$n-2$ bits are mutually independent and independent of the
first pair. A joint update of $X_1$ and $X_2$ can take the
pair from $00$ to $11$. At $00$, updating either bit alone
leaves it at zero because it must agree with the other.
See also Anari et al.~\cite[Remark~6]{AJKPV21}.

One might attribute this to the disconnected support of $\mu$. Now modify only the marginal
$\mu_{12}$ of $(X_1,X_2)$, giving $01$ and $10$ the same small positive
probability and keeping $00$ and $11$ equally likely.
Every configuration now has positive probability, so $\mu$
has \emph{full support}. With single-coordinate updates, the pair may take
a very long time to leave $00$, as it can do so only via $01$ or $10$.

Appendix~\ref{App:full-support} shows that even with full support,
uniform
entropic independence~\eqref{eq:ei} with $A=2$ guarantees neither a
tensorisation constant independent of $n$ nor polynomial
mixing time for single-coordinate \GL. This motivates the
following question.

\begin{quote}
\emph{Under what additional conditions does uniform
entropic independence imply approximate entropy
tensorisation with a constant independent of the
number of coordinates?}
\end{quote}

\begin{samepage}
Chen, Liu and Vigoda~\cite{CLV23} establish approximate
entropy tensorisation for bounded-degree spin systems
satisfying spectral independence and two additional
conditions. First, there is a constant $b>0$ such that,
after every feasible pinning, each value of a free coordinate
has marginal probability either zero or at least $b$.
Second, after every feasible pinning, we must be able to
move between any two feasible configurations consistent
with the pinning by changing one free coordinate at a time
while maintaining feasibility.
\par
\end{samepage}

Their tensorisation constant depends on both the maximum
degree and $b$. For proper graph colourings,
the number of colours may grow with the maximum degree,
making individual colour probabilities arbitrarily small.

\subsection{Our approach}
\label{sec:our-approach}

Our approach follows a standard two-step strategy in the
literature.\footnote{See, for example,
\cite[Lemma~2.3]{CLV23} and
\cite[Theorem~3.2]{BCCPSV21}.}
We first establish \emph{block factorisation of entropy}
and then use it to prove approximate entropy
tensorisation~\eqref{eq:et}.

The challenge is to keep the tensorisation constant bounded
when a coordinate interacts with many other coordinates. For the four
sampling problems on graphs considered here, we seek a constant
independent of both the number of vertices $n$ and the maximum
degree $\Delta$ of the graph.
We use proper colourings as our running example.

\paragraph{Random restrictions.}
Recall that $V=[n]$ indexes the coordinates $X_1,\ldots,X_n$.
A \emph{random restriction} leaves a random block $U\subseteq V$
free and pins the coordinates in $V\setminus U$.
Write $X_U=(X_i)_{i\in U}$ for the free coordinates and
$X_{-U}=(X_i)_{i\in V\setminus U}$ for the pinned coordinates.

For a fixed $U$, how much of the joint relative entropy $D$
remains on the free coordinates?
\begin{definition}[Expected conditional relative entropy]
\label{def:rr-conditional-kl}
For each choice of pinned values $x_{-U}$, compare the
conditional distributions of $X_U$ under $\rho$ and $\mu$.
The \emph{expected conditional relative entropy} on $U$ is
\[
    D_U :=
    \mathbb{E}_{x_{-U}\sim\rho_{-U}}
    \left[
    D_{\mathrm{KL}}\!\left(
        \rho(X_U\in\cdot\mid X_{-U}=x_{-U})
        \,\Big\Vert\,
        \mu(X_U\in\cdot\mid X_{-U}=x_{-U})
    \right)
    \right].
\]
\end{definition}

\paragraph{Relative entropy removed by a joint update of $U$.}
Applying the chain rule~\eqref{eq:chain-rule} with
$Y=X_{-U}$ and $Z=X_U$ gives
\begin{equation}
\label{eq:rr-chain-rule}
    D =
    D_{\mathrm{KL}}(\rho_{-U}\Vert\mu_{-U})
    + D_U.
\end{equation}
A joint update of $U$ leaves $X_{-U}$ unchanged and resamples
$X_U$ from its conditional distribution under $\mu$ given
$X_{-U}$. In the chain rule~\eqref{eq:rr-chain-rule}, the first term is unchanged
and the second vanishes, so the decrease is exactly $D_U$.
We therefore seek a lower bound on $\E_U[D_U]$ for a random block $U$.

%

\begingroup
We next consider what happens when we update a random block $U$
instead of a single coordinate.

\begin{definition}[Block factorisation of entropy]
\label{def:rr-factorisation}
Fix any distribution on blocks $U\subseteq V$.
The blocks may have different sizes. We say that $\mu$ satisfies
\emph{block factorisation of entropy} with constant $K$
if, for every distribution $\rho$ with
$\operatorname{supp}(\rho)\subseteq\operatorname{supp}(\mu)$,
\begin{equation}
\label{eq:rr-block}
    D \leq K\,\mathbb E_U[D_U].
\end{equation}
\end{definition}

\paragraph{Step 1 in proving approximate entropy tensorisation~\eqref{eq:et}. Block factorisation.}
We choose $U$ independently of the
configuration, leaving each coordinate free independently with
probability $p$. Thus
$|U|\sim\operatorname{Bin}(n,p)$ and $\E_U[|U|]=pn$.

Block factorisation~\eqref{eq:rr-block} involves two averages.
For fixed $U$, we average over $x_{-U}\sim\rho_{-U}$
to obtain $D_U$ (Definition~\ref{def:rr-conditional-kl}).
We then average $D_U$ over the choice of $U$.

To estimate how much relative entropy a joint update of $U$
removes, we pin the coordinates outside $U$ one at a time.
We condition both $\rho$ and $\mu$ on each pinned value and
track the relative entropy left on the free coordinates.
No resampling takes place during this analysis.

If we pin only $i$, then $-U=\{i\}$ and $U=V\setminus\{i\}$.
By the chain rule~\eqref{eq:rr-chain-rule},
\[
    D = \KL{\rho_i}{\mu_i}+D_{V\setminus\{i\}}
      = M_i+D_{V\setminus\{i\}}.
\]
Pinning $i$ first accounts for $M_i=D-D_{V\setminus\{i\}}$
and leaves expected relative entropy $D_{V\setminus\{i\}}$
on the $n-1$ free coordinates.

If we choose $i$ uniformly at random, its expected contribution
to the joint relative entropy $D$, when pinned first, is
\[
    \frac{1}{n}\sum_{i\in V}M_i \leq \frac{A}{n}D,
\]
where the inequality follows from entropic independence~\eqref{eq:ei}.

Let $f$ be the current number of free coordinates.
Given the values of the $n-f$ pinned coordinates, let $D_{\mathrm{rem}}$
denote the relative entropy between the conditional distributions
of the $f$ free coordinates under $\rho$ and $\mu$.

By uniformity, entropic independence~\eqref{eq:ei} holds with the
same constant $A$ after every feasible pinning. We may therefore
replace $n$ by $f$ and $D$ by $D_{\mathrm{rem}}$ in the preceding argument.

Thus, if we pin a uniformly chosen free coordinate, its expected
contribution to $D_{\mathrm{rem}}$ is at most $\frac{A}{f}D_{\mathrm{rem}}$.
An individual coordinate may contribute more. The factor $A/f$ in
this bound on the \emph{average} is the same regardless of which
coordinates we have pinned or what values they take.
Consequently, the expected relative entropy remaining on the other
$f-1$ coordinates is at least
\[
    \left(1-\frac{A}{f}\right)D_{\mathrm{rem}}.
\]

With $f$ coordinates still free, we choose one to pin.
Each has probability $1/f$ of being chosen, regardless of the
values pinned so far. We can therefore apply the bound at every step.
The resulting order $(i_1,\ldots,i_n)$ is uniformly random and
independent of the configuration.

We use the same order for every target size $s$.
We stop when $f=s$, after $n-s$ pinnings. The free block is
$U_s=\{i_{n-s+1},\ldots,i_n\}$. Each coordinate lies in $U_s$
with probability $s/n$.

Let $s$ be such that $\Pr(|U|=s)>0$, and fix a set $T\subseteq V$ of size $s$. For $U_s=T$,
any of the $(n-s)!$ orders of $V\setminus T$ can precede any of the
$s!$ orders of $T$. Thus $\Pr(U_s=T)=(n-s)!\,s!/n!$.

For $U$, all $\binom ns$ sets have probability $p^s(1-p)^{n-s}$. Conditioning on $|U|=s$ cancels this factor.
\[
    \Pr(U=T\mid |U|=s)
    =\frac{\Pr(U=T)}{\Pr(|U|=s)}
    =\frac{p^s(1-p)^{n-s}}{\binom ns\,p^s(1-p)^{n-s}}
    =\frac{1}{\binom ns}
    =\Pr(U_s=T).
\]
Thus, conditional on $|U|=s$, the block $U$ has the same distribution as $U_s$.
\par\endgroup

\begingroup
\setlength{\parskip}{2pt minus 1pt}
\setlength{\abovedisplayskip}{6pt plus 1pt minus 3pt}
\setlength{\belowdisplayskip}{6pt plus 1pt minus 3pt}
\setlength{\belowdisplayshortskip}{4pt plus 1pt minus 2pt}
We first show that $\E_U[D_U]\geq p^2D$ when $\mu$ satisfies
uniform entropic independence~\eqref{eq:ei} with $A=2$. For general
$A\geq1$, the corresponding lower bound is $p^A D$.\par\nobreak

Let $R_f$ denote the expected relative entropy remaining on the free
block $U_f$. Since $U_f$ is uniform over all subsets of $V$ of size $f$,
we have
\[
    R_f=\E[D_{U_f}]
    =\frac{1}{\binom{n}{f}}
      \sum_{\substack{U\subseteq V\\ |U|=f}} D_U.
\]
Initially $f=n$ and $R_n=D$. For $n\geq 2$, fix a target size
$2\leq s\leq n$. We stop pinning when $f=s$.

At each step, we pin one of the $f$ free coordinates uniformly
at random, leaving $f-1$ free. By \emph{uniformity}, entropic independence~\eqref{eq:ei}
holds with $A=2$ after every feasible pinning. Averaging over
the previously pinned coordinates and their values gives
\[
    R_{f-1}\geq\left(1-\frac{2}{f}\right)R_f
    =\frac{f-2}{f}R_f.
\]
If $s=n$, no pinning is needed. Otherwise, the last of the $n-s$
pinnings reduces the number of free coordinates from $s+1$ to $s$.
We therefore apply the bound for $f=n,n-1,\ldots,s+1$, in that order.
Multiplying the resulting factors gives
\[
    R_s\geq D\cdot\frac{n-2}{n}\cdot\frac{n-3}{n-1}
        \cdots\frac{s-1}{s+1}.
\]
Since $(f-2)/f=\binom{f-1}{2}/\binom{f}{2}$, the intermediate
binomial coefficients cancel. Thus
\[
    R_s\geq \frac{\binom{s}{2}}{\binom{n}{2}}D
    =\frac{s(s-1)}{n(n-1)}D,\qquad 2\leq s\leq n.
\]
For $s=2$, jointly updating a uniformly random pair reduces
relative entropy by at least $D/\binom{n}{2}$ in expectation.
Pinning one of the last two coordinates gives only
$R_1\geq(1-2/2)R_2=0$, so this argument gives no positive
contraction rate for single-coordinate \GL.

Now let $S=|U|\sim\operatorname{Bin}(n,p)$, so
$\Pr(S=s)=\binom ns p^s(1-p)^{n-s}$.
We first average over all blocks of a fixed size $s$.
Conditional on $|U|=s$, the block $U$ has the same distribution
as $U_s$, so
\[
    R_s=\E[D_{U_s}]=\E[D_U\mid |U|=s].
\]
We then average over the possible block sizes, weighting each $R_s$
by $\Pr(S=s)$, to obtain
\[
\begin{aligned}
    \E_U[D_U]=\E[R_S]
    &=\sum_{s=0}^n\Pr(S=s)\,R_s
    \geq\sum_{s=0}^n\Pr(S=s)\,\frac{\binom{s}{2}}{\binom{n}{2}}D\\
    &=\frac{D}{\binom{n}{2}}\sum_{s=0}^n\Pr(S=s)\binom{s}{2}
    =\frac{D}{\binom{n}{2}}\,\E\Bigl[\binom{S}{2}\Bigr].
\end{aligned}
\]
The last sum is the expected number of pairs in $U$. Each pair
lies in $U$ with probability $p^2$ because its two coordinates
are left free independently. Hence
$\E[\binom{S}{2}]=\binom{n}{2}p^2$, giving
\begin{align*}
    \E_U[D_U] &\geq p^2 D.
\end{align*}

The next lemma extends this bound to arbitrary $A$, with $p^A$
in place of $p^2$.
\par\endgroup

\begin{lemma}[Relative entropy on the free coordinates]
\label{lem:rr-retention-intro}
Suppose $\mu$ satisfies uniform entropic independence~\eqref{eq:ei} with
constant $A$. If each coordinate remains free independently
with probability $p\in(0,1]$, then
\[
    \mathbb E_U[D_U]\geq p^A D.
\]
\end{lemma}

\noindent
Thus block factorisation of entropy~\eqref{eq:rr-block} holds
with constant $K=p^{-A}$. By the chain rule~\eqref{eq:rr-chain-rule}, jointly
updating a fixed block $U$ in the current configuration reduces
the relative entropy by $D_U$. Lemma~\ref{lem:rr-retention-intro}
therefore guarantees an average decrease of at least $p^A D$
over the choice of $U$. If $\rho'$ is the distribution after one random
block update, convexity of relative entropy in its first argument gives
\[
    \KL{\rho'}{\mu}\leq D-\E_U[D_U]\leq (1-p^A)D.
\]

Our proof averages over the number of free coordinates.
Lemma~\ref{lem:rr-retention-intro} also follows by specialising
the entropy conservation theorem of Chen, Chen, Yin and
Zhang~\cite[Theorem~3.16, full version]{CCYZ25} to a process that
reveals each coordinate at an independent uniform time in $[0,1]$.\footnote{Take
$\phi(u)=u\log u$ and $f=\rho/\mu$ on the support of $\mu$.
At time $t<1$, each free coordinate is revealed at rate $1/(1-t)$.
After any feasible pinning, entropic independence~\eqref{eq:ei} bounds the expected
rate of decrease of the relative entropy by $A/(1-t)$ times
the remaining relative entropy. This gives $C(t)=A$ in their
Definition~3.14.
At time $1-p$, each coordinate is still free with probability $p$,
and their theorem gives $K=\exp\bigl(\int_0^{1-p}A/(1-t)\,dt\bigr)=p^{-A}$.}

\paragraph{Step 2 in proving approximate entropy tensorisation~\eqref{eq:et}. From blocks to coordinates.}

\begingroup
\setlength{\parskip}{2pt minus 1pt}
\setlength{\abovedisplayskip}{6pt plus 1pt minus 3pt}
\setlength{\belowdisplayskip}{6pt plus 1pt minus 3pt}
\setlength{\belowdisplayshortskip}{4pt plus 1pt minus 2pt}
We seek a constant $B$ such that $\E_U[D_U]\leq B\sum_{i\in V}e_i$
for every admissible $\rho$. The sum runs over \emph{all} $i\in V$.
Each $e_i=D_{\{i\}}$ is the decrease from updating $i$ alone,
starting from $\rho$. Together with Lemma~\ref{lem:rr-retention-intro},
this gives approximate entropy tensorisation~\eqref{eq:et} with $C=B/p^A$.
\[
    p^A D
    \;\leq\;
    \mathbb E_U[D_U]
    \;\leq\;
    B\sum_{i\in V}e_i
    \qquad\Longrightarrow\qquad
    D\;\leq\;
    \frac{B}{p^A}\sum_{i\in V}e_i.
\]

Fix a block $U$. If its coordinates are independent under $\mu$
given $X_{-U}$, entropy tensorisation for product distributions gives
$D_U\leq\sum_{i\in U}e_i$. When they are dependent, a joint update
can remove relative entropy even if each individual update removes none.

Recall the two fair bits constrained to agree.
Let $\rho$ be the point mass at $00$. Updating either bit alone leaves
the pair at $00$, so $e_1=e_2=0$. A joint update restores the
uniform distribution on $00$ and $11$. Thus $D_{\{1,2\}}=\log 2$,
which no finite multiple of $e_1+e_2$ can bound.

\paragraph{{\spaceskip=.27em plus .08em minus .05em\relax A common tensorisation constant~$C_0$ for all blocks and pinnings.}}
If $\mu$ satisfies approximate entropy tensorisation~\eqref{eq:et}
uniformly with constant $C_0$, then for every admissible $\rho$,
\[
    \E_U[D_U]\leq pC_0\sum_{i\in V}e_i.
\]
To see this, fix $U$. By uniformity, \eqref{eq:et} holds with the same
$C_0$ after every feasible pinning $X_{-U}=x_{-U}$. For
$\rho_{-U}(x_{-U})>0$, this gives (compare
\href{https://arxiv.org/pdf/2411.03413v3\#page=25}
{Chen, Chen, Yin and Zhang, Lemma~3.13})
\[
 D_{\mathrm{KL}}\bigl(\rho_U(\cdot\mid x_{-U})\Vert\mu_U(\cdot\mid x_{-U})\bigr)
 \leq C_0\sum_{i\in U}\E_\rho\!\left[
 D_{\mathrm{KL}}\bigl(\rho_i(\cdot\mid X_{-i})\Vert\mu_i(\cdot\mid X_{-i})\bigr)
 \,\middle|\, X_{-U}=x_{-U}\right].
\]
\enlargethispage{9pt}%
Recall that $e_i$ is the average conditional relative entropy at $i$
when $X_{-i}\sim\rho_{-i}$. For $i\in U$, we take this average in two
stages, since $X_{-i}=(X_{-U},X_{U\setminus\{i\}})$. The expectation
above is over the other free coordinates $X_{U\setminus\{i\}}$ drawn
from $\rho$ conditional on $X_{-U}=x_{-U}$. Averaging next over
$x_{-U}\sim\rho_{-U}$ gives
\[
 D_U\leq C_0\sum_{i\in U}\underbrace{\E_{x_{-i}\sim\rho_{-i}}\!\left[
 D_{\mathrm{KL}}\bigl(\rho_i(\cdot\mid x_{-i})\Vert\mu_i(\cdot\mid x_{-i})\bigr)
 \right]}_{e_i}
 =C_0\sum_{i\in U}e_i.
\]
Each $e_i$ appears in the sum with probability $\Pr(i\in U)=p$.
Averaging over $U$ therefore gives
\[
    \E_U[D_U]\leq C_0\,\E_U\!\left[\sum_{i\in U}e_i\right]
    =C_0\sum_{i\in V}\Pr(i\in U)e_i
    =pC_0\sum_{i\in V}e_i.
\]
Thus $B=pC_0$ would suffice. But when $U=V$, no coordinates are
pinned, so our hypothesis already includes~\eqref{eq:et} for $\mu$
itself. A proof of~\eqref{eq:et} based on this hypothesis would be circular.

\paragraph{A weighted sum of single-coordinate conditional relative entropies.}
Instead of multiplying every term in $\sum_{i\in U}e_i$ by the same
constant $C_0$, we assign each coordinate $i\in V$ a \emph{weight}
$w_i(U)$ that may depend on both $i$ and the block $U$.
We set the weights outside $U$ to zero so that we can sum over all of $V$.
We seek a bound of the form
\[
    D_U\leq\sum_{i\in V}w_i(U)e_i,
    \qquad w_i(U)\geq 0,\quad w_i(U)=0\ \text{if }i\notin U.
\]
The full block contributes $\Pr(U=V)D_V=p^nD$ to $\E_U[D_U]$.
Even if $w_i(V)$ is large, its contribution to the expected weight
$\E_U[w_i(U)]$ is only $p^n w_i(V)$.

\begingroup
\setlength{\parskip}{1pt minus 1pt}
\setlength{\topsep}{2pt}
\setlength{\abovedisplayskip}{4pt plus 1pt minus 2pt}
\setlength{\belowdisplayskip}{4pt plus 1pt minus 2pt}
\paragraph{Averaging over the random block.}
Fix a coordinate $i\in V$. Since $U$ is a random set and $w_i(U)$ is a
function of $U$, \textbf{$w_i(U)$ is a random variable.}
\begin{itemize}
  \setlength{\itemsep}{0pt}
  \setlength{\parskip}{0pt}
  \item If $i\notin U$, then $w_i(U)=0$.
  \item If $i\in U$, its weight depends on which other coordinates belong to $U$.
\end{itemize}
Our objective is to establish a \textbf{uniform upper bound on the expected
weight of \mbox{every coordinate}}, namely
\[
    \boxed{\max_{i\in V}\mathbb E_U[w_i(U)]\leq B.}
\]
The same constant $B$ must work for every $i\in V$.

The important point is that, for a particular realisation of $U$, we may
have $w_i(U)\gg B$. We can tolerate such large weights provided they
occur sufficiently rarely to keep the expectation bounded.

As $U$ varies, $\rho$ and $\mu$ stay fixed, so each $e_i$ is constant.
By linearity of expectation, the boxed bound gives the estimate in
Step~2 for every admissible $\rho$,
\[
    \E_U[D_U]\leq\E_U\!\left[\sum_{i\in V}w_i(U)e_i\right]
    =\sum_{i\in V}\E_U[w_i(U)]\,e_i
    \leq B\sum_{i\in V}e_i.
\]

A smaller $p$ leaves fewer coordinates free on average but also
weakens the lower bound $p^A D$ in Step~1. We seek $p>0$, $A$ and
$B$ independent of $n$ and $\Delta$.

\par\endgroup

\newcommand{\rrComponentIntro}{%
Let $\mu$ be uniform on proper $q$-colourings of a graph $G=(V,E)$
of maximum degree $\Delta$. Adjacent free vertices $i,j$ must satisfy
$X_i\ne X_j$. Pinning $j$ to colour $c$ removes $c$ from the palette
of $i$ if it is still available.

Let $\mathcal C(U)$ be the set of connected components of $G[U]$.
In Figure~\ref{fig:rr-free}, pinning $a$ and $b$ leaves three components.
Vertices $3$ and $4$ must both avoid the colour of $a$, but the choice
at $3$ no longer restricts the choice at $4$.
}
\newcommand{\rrComponentWeights}{%
\iftechnicalintro
\enlargethispage{9pt}
\par\vspace{-10pt}
\fi
\paragraph{Connected components of the free block.}
\iftechnicalintro
To see how the choice of $p$ affects the expected weights, we first
consider the construction of Chen, Liu and Vigoda~\cite{CLV23} for
proper colourings.
\else
\rrComponentIntro
\fi

\medskip
\noindent
\begin{minipage}[c]{0.515\linewidth}
  \setlength{\intextsep}{0pt}
\begin{figure}[H]
    \centering
    \includegraphics[
        draft=false,
        width=\linewidth, trim=0 4 0 4
    ]{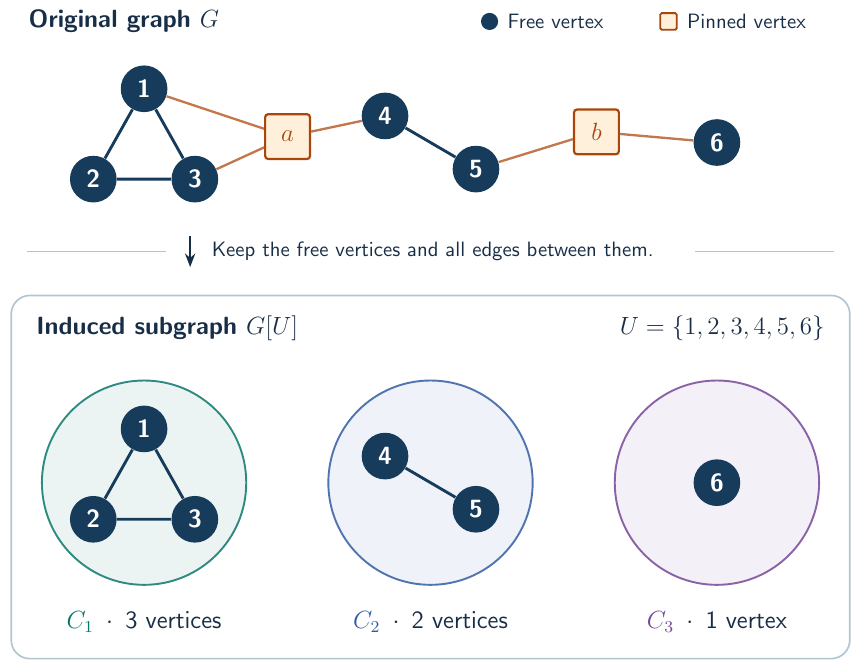}\par
    \setlength{\abovecaptionskip}{4pt}
    \caption{Pinning $a$ forbids its colour at $1$, $3$ and $4$. Pinning $b$ forbids its colour at $5$ and $6$.}
    \label{fig:rr-free}
\end{figure}
\end{minipage}\hfill
\begin{minipage}[c]{0.45\linewidth}
\iftechnicalintro
\setlength{\baselineskip}{11pt}
\rrComponentIntro\par\smallskip
\fi
Given any feasible pinning of $V\setminus U$, the colourings of
distinct components are independent under $\mu$. Treating each
component as one coordinate, we apply entropy tensorisation for
product distributions~\cite[Lemma~4.1]{CLV23} and average over
$X_{-U}\sim\rho_{-U}$ to obtain
\[
    D_U \leq \sum_{C\in\mathcal C(U)} D_C.
\]
\iftechnicalintro
\end{minipage}\par
\fi
Each $D_C$ conditions on all vertices outside $C$. No independence
under $\rho$ is needed. If $G[U]$ is connected, the only term is
$D_U$ itself. This decomposition is most useful when $G[U]$
consists of small connected components, since the factor multiplying
$\sum_{i\in C}e_i$ in the next bound grows rapidly with $|C|$.
\iftechnicalintro\else
\end{minipage}
\fi

\linespread{0.95}\selectfont
\setlength{\abovedisplayskip}{4pt plus 1pt minus 3pt}
\setlength{\belowdisplayskip}{4pt plus 1pt minus 3pt}
\setlength{\belowdisplayshortskip}{3pt plus 1pt minus 2pt}
\iftechnicalintro\par\vspace{-9pt}\fi
\paragraph{Vertex weights from component sizes.}
Suppose that after every feasible pinning, single-vertex updates
connect all feasible colourings and every positive single-vertex
marginal probability is at least $b>0$.
For a component $C$ of size $k$, Chen, Liu and
Vigoda~\cite[Lemma~4.2]{CLV23} prove
\[
    D_C\leq w(k)\sum_{i\in C}e_i,
    \qquad
    w(k)=\frac{3k^2\log(1/b)}{2b^{2k+2}}.
\]
For a free vertex $i$, let $K_i$ be the size of its component in $G[U]$.
Since $i$ belongs to just one component, the weight of $e_i$ is
$w_i(U)=w(K_i)$. If $i$ is pinned, set $K_i=w_i(U)=0$.
Before any pinning, each colour has probability $1/q$ at $i$.
Thus $b\leq 1/q\leq 1/2$ for $q\geq 2$, so $w(k)\geq k$.
This observation tells us that the weight assigned to a free vertex is
at least the size of its connected component. Therefore, if the expected
component size grows with $\Delta$, so does the expected weight under
this particular construction of Chen, Liu and Vigoda~\cite{CLV23}.

Can we use the same weights under the random restriction considered
in this paper? Recall that we leave each vertex free independently
with probability $p$, where $p$ is a constant independent~of~$\Delta$.
Fix $i$ of degree $\Delta$. If $i\in U$, its component contains
$i$ and all its free neighbours $N(i)\cap U$. Thus
\[
\setlength{\jot}{1pt}
\begin{aligned}
 \E_U[w_i(U)]
 &=p\,\E_U[w(K_i)\mid i\in U]+(1-p)\cdot 0
 &&\text{(condition on whether $i$ is free)}\\
 &\geq p\,\E_U[K_i\mid i\in U]
 &&\text{(since $w(K_i)\geq K_i$)}\\
 &\geq p\bigl(1+{\textstyle\sum_{j\in N(i)}}\Pr(j\in U\mid i\in U)\bigr)
 &&\text{(by linearity, since $\textstyle K_i\geq 1+\sum_{j\in N(i)}\1_{\{j\in U\}}$)}\\
 &=p(1+p\Delta)
 &&\text{(by independence, $\Pr(j\in U\mid i\in U)=p$).}
\end{aligned}
\]
For fixed $p>0$, these weights cannot satisfy $\E_U[w_i(U)]\leq B$
with $B$ independent of $\Delta$.

\iftechnicalintro\par\vspace{-9pt}\fi
\paragraph{Making large components rare.}
Chen, Liu and Vigoda reduce the fraction of vertices they leave free
as $\Delta$ grows. They choose $U$ uniformly among all sets of
$\ell=\lceil\theta n\rceil$ vertices, where $\theta$ is the target
fraction of free vertices. For $\Delta\geq3$, they take
$0<\theta\leq b^2/(12\Delta)$~\cite[Lemma~2.3]{CLV23}.

Fix a vertex $i$. For its component to have size $k$, some connected
set of $k$ vertices containing $i$ must be entirely free. Chen, Liu and
Vigoda bound the number of such sets. For each one, they estimate the
probability that all its vertices are free. Summing these probabilities
gives an exponentially decreasing upper bound on
$\Pr(K_i=k)$~\cite[Lemmas~4.3 and~4.4]{CLV23}.

Large components can still occur. The choice of $\theta$ makes them
rare enough to offset the growth of $w(k)$, so the expected weight of
each vertex stays bounded independently of $n$. Together with block
factorisation~\eqref{eq:rr-block}, this gives approximate entropy
tensorisation~\eqref{eq:et}.
}

\iftechnicalintro
\begingroup
\rrComponentWeights
\par\vspace{-9pt}

\paragraph{Keeping $p$ independent of $\Delta$.}
The approach of Chen, Liu and Vigoda makes large connected
components sufficiently unlikely by leaving a progressively
smaller fraction of vertices free as $\Delta$ increases. In our
setting, however, reducing $p$ comes at a price. Recall that
combining Steps~1 and~2 gives a tensorisation constant $C=B/p^A$.
Thus, even if we obtain a uniform upper bound $B$ on the expected
weight of every vertex, letting $p$ tend to zero would introduce
a dependence on $\Delta$ through the denominator.

We therefore wish to leave a constant fraction of vertices free,
allowing large connected components in $G[U]$. A large component can
consist of small groups that interact only weakly with one another.

Informally, we say
that two free coordinates $i,j\in U$ \emph{interact} if, with all
other coordinates fixed, changing the value pinned at $i$ can change
the conditional distribution of $X_j$ under $\mu$, or vice versa.
We call the interaction \emph{strong} if the largest such change in
either direction, measured in total variation distance, exceeds a
fixed threshold, and \emph{weak} otherwise.

The overall interaction of a vertex with the other free vertices
depends on both the number and the strength of its interactions.
The key observation motivating our approach is that, as $\Delta$
increases, the increase in the expected number of free neighbours
of a vertex can be offset by a corresponding decrease in the
strength of its interaction with each of them.

Indeed, suppose that $q\geq(1+\delta)\Delta$ for some fixed
$\delta>0$. A free vertex of degree $\Delta$ has $p\Delta$ free
neighbours on average. However, since it has at least $\delta\Delta$
available colours, changing the colour of any one neighbour has
a limited effect on its conditional distribution. We will show
that the expected total direct influence of its free neighbours
is at most $p/\delta$, independently of $\Delta$.

This observation motivates our approach of controlling the
expected weight of a vertex by examining the strength of its
interactions with the other free vertices in its component.
\par\endgroup

\fi
\begingroup
\setlength{\parskip}{1pt minus 1pt}
\setlength{\topsep}{2pt}
\setlength{\abovedisplayskip}{4pt plus 1pt minus 2pt}
\setlength{\belowdisplayskip}{4pt plus 1pt minus 2pt}
\enlargethispage{9pt}
\setlength{\baselineskip}{11pt}
\par\vspace{-10pt}
\paragraph{Constructing the weights.}
\iftechnicalintro
Consider first a favourable realisation of $U$ in which every
interaction is weak. Suppose further
that, for every free coordinate, the combined strength of its interactions
with all other free coordinates is sufficiently small.
Under the assumptions of our main theorem, we can bound $D_U$ for
every such realisation of $U$ by a constant multiple of
$\sum_{i\in U}e_i$, where the constant is independent of $n$ and
$\Delta$. Thus, even before averaging over the random choice of $U$,
we have the desired bound on every weight $w_i(U)$.

We can, in fact, allow some interactions to be strong. We group
strongly interacting coordinates into small blocks and analyse each
block as a whole. The weights remain bounded provided the total
interaction of each block with the rest of $U$ is sufficiently small.

Adding the edges $3$--$4$ and $5$--$6$ to the free graph in
Figure~\ref{fig:rr-free} joins all six vertices into a single connected
component. Figure~\ref{fig:rr-weak} shows how the three original
components can still serve as blocks.

\begingroup
\setlength{\intextsep}{5pt}
\begin{figure}[H]
    \begin{minipage}[c]{0.595\linewidth}
        \centering
        \includegraphics[width=\linewidth]{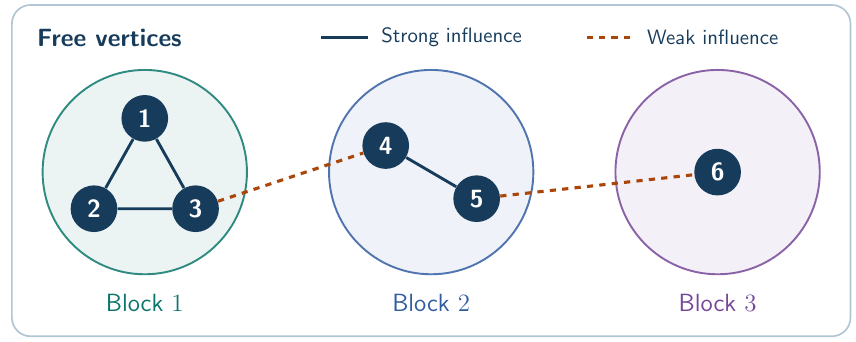}
    \end{minipage}\hfill
    \begin{minipage}[c]{0.375\linewidth}
        \setlength{\abovecaptionskip}{0pt}
        \caption{Solid edges represent strong interactions and dashed
        edges weak ones. The strong edges give three blocks,
        $B_1=\{1,2,3\}$, $B_2=\{4,5\}$ and $B_3=\{6\}$.}
        \label{fig:rr-weak}
    \end{minipage}
\end{figure}
\endgroup

Suppose we allow at most three vertices per block. In
Figure~\ref{fig:rr-weak}, vertices $4$ and $5$ interact strongly, so
we group them together. Only the two dashed edges $3$--$4$ and $5$--$6$
link their block to the rest of $U$. If their combined strength is
sufficiently small, the weights of all six vertices are bounded.

A random choice of $U$, however, need not be so favourable. To keep
the expected weights bounded, we single out certain coordinates as
\emph{exceptional} and estimate their contribution to $D_U$ separately.

To assess how strongly a given free coordinate interacts with the
rest of $U$, we consider both the number of other free coordinates
with which it interacts and the strength of each interaction.
A coordinate may be \emph{exceptional} because many individually weak
interactions have a large combined effect, or because it interacts
strongly with sufficiently many other free coordinates. Setting aside
the exceptional coordinates $\mathcal E$ leaves us with the set
$T=U\setminus\mathcal E$ of \emph{regular} coordinates.

\begin{samepage}
Returning to Figure~\ref{fig:rr-weak}, suppose that the interaction
between $3$ and $4$ becomes strong. Blocks $B_1$ and $B_2$ merge into
a block of five vertices, exceeding our limit of three. We declare
all five vertices exceptional.
The vertices of a small block can also be exceptional if many weak
interactions across its boundary have a large combined effect.
\par\end{samepage}
\else
To keep the expected weights bounded, we single out certain
strongly interacting coordinates as \emph{exceptional} and estimate
their contribution to $D_U$ separately.

Fix $U$ and let $T\subseteq U$ be a carefully chosen subset.
The intuition behind our choice of $T$ is that fixing the value of
one free coordinate of $U$ can change the conditional distribution
of another under $\mu$. We use the term \emph{interaction} informally
to describe this influence in either direction.

To assess how strongly a given free coordinate interacts with the
rest of $U$, we consider both the number of other free coordinates
with which it interacts and the strength of each interaction.
A coordinate may be \emph{exceptional} because many individually weak
interactions have a large combined effect, or because it interacts
strongly with sufficiently many other free coordinates. Setting aside
the exceptional coordinates $\mathcal E$ leaves us with the set
$T=U\setminus\mathcal E$ of \emph{regular} coordinates.
\fi

\iftechnicalintro
We now use the chain rule to separate the contributions of
$\mathcal E$ and $T$ to $D_U$.
\fi
The decomposition below holds for every $T\subseteq U$. Our choice
of $T$ matters when we bound the contribution of the exceptional
coordinates to $D_U$ while $T$ is still free, and the relative entropy
retained on $T$ after the exceptional coordinates have been pinned.
\par\vspace{-10pt}

\paragraph{Pinning the exceptional coordinates first.}
To isolate $D_T$, we must condition on all coordinates outside $T$.
Those outside $U$ are already pinned, so we reveal $X_{\mathcal E}$
before $X_T$ in the chain rule~\eqref{eq:chain-rule}.

\iftechnicalintro\begin{samepage}\fi
The chain rule gives a separate identity for each $x_{-U}$ with
$\rho_{-U}(x_{-U})>0$. To recover $D_U$, we average these identities
over $x_{-U}\sim\rho_{-U}$ as in Definition~\ref{def:rr-conditional-kl}.
With $U$ and $T$ fixed, this gives
\begin{align*}
 D_U
 &=\E_{x_{-U}\sim\rho_{-U}}
 \left[D_{\mathrm{KL}}\bigl(\rho_U(\cdot\mid x_{-U})
   \Vert\mu_U(\cdot\mid x_{-U})\bigr)\right]\\[1pt]
 &=\underbrace{\E_{x_{-U}\sim\rho_{-U}}
 \left[D_{\mathrm{KL}}\bigl(\rho_{\mathcal E}(\cdot\mid x_{-U})
   \Vert\mu_{\mathcal E}(\cdot\mid x_{-U})\bigr)\right]}_{D_U-D_T}\\[1pt]
 &\quad+\underbrace{\E_{x_{-U}\sim\rho_{-U}}\,
 \E_{x_{\mathcal E}\sim\rho_{\mathcal E}(\cdot\mid x_{-U})}
 \left[D_{\mathrm{KL}}\bigl(\rho_T(\cdot\mid x_{-U},x_{\mathcal E})
   \Vert\mu_T(\cdot\mid x_{-U},x_{\mathcal E})\bigr)\right]}_{D_T}.
\end{align*}
\iftechnicalintro
\par\end{samepage}
\setlength{\baselineskip}{11.6pt}
\else
\par\endgroup
\fi
In the second term, the outer expectation is over $x_{-U}$ and the
inner one is over $x_{\mathcal E}$ given $x_{-U}$.
Since $V\setminus T=(V\setminus U)\cup\mathcal E$, we can write
$x_{-T}=(x_{-U},x_{\mathcal E})$.
The joint probability of $x_{-U}$ and $x_{\mathcal E}$ under $\rho$ is
\[
    \rho_{-U}(x_{-U})\,\rho_{\mathcal E}(x_{\mathcal E}\mid x_{-U})
    =\rho_{-T}(x_{-T}).
\]
Hence the second term equals
\[
 \E_{x_{-T}\sim\rho_{-T}}
 \left[D_{\mathrm{KL}}\bigl(\rho_T(\cdot\mid x_{-T})
   \Vert\mu_T(\cdot\mid x_{-T})\bigr)\right]=D_T
 \qquad\text{by Definition~\ref{def:rr-conditional-kl}.}
\]
The first term, $D_U-D_T$, is the contribution of the exceptional
coordinates to $D_U$ while $T$ is still free. In $D_{\mathcal E}$
we would also condition on $X_T$.

\paragraph{The two contributions to each weight.}
Suppose we have non-negative weights such that
\[
 D_T\leq\sum_{i\in T} w_i^{\mathrm{reg}}(U)e_i,
 \qquad
 D_U-D_T\leq\sum_{i\in U} w_i^{\mathrm{exc}}(U)e_i.
\]
For $i\in T$, the term $e_i$ can appear in the bounds on both $D_T$ and
$D_U-D_T$ because $T$ is still free when we reveal $X_{\mathcal E}$.
Set $w_i^{\mathrm{reg}}(U)=0$ for $i\notin T$ and
$w_i^{\mathrm{exc}}(U)=0$ for $i\notin U$. Adding the bounds gives
\[
 D_U\leq\sum_{i\in V}
 \underbrace{\bigl(w_i^{\mathrm{reg}}(U)+w_i^{\mathrm{exc}}(U)\bigr)}_{w_i(U)} e_i.
\]

\iftechnicalintro
\paragraph{Conditional influence between free vertices.}
\fi
We bound the expected weights using \emph{conditional influences}.
Starting from any feasible pinning, we measure how much fixing the value
at one free vertex changes the conditional distribution at another free
vertex. Blanca et~al.~\cite[Definition~1.3]{BCCPSV21} and Chen, Liu
and Vigoda~\cite[Definition~1.10]{CLV23} use such influences to study
spectral independence.

\iftechnicalintro
Fix a feasible pinning $X_{-U}=x_{-U}$ and two distinct free
vertices $i,j\in U$. Compare the probability that $i$ receives
colour $a$ before and after we pin $j$ to a feasible colour $b$,
\[
    \mu(X_i=a\mid X_{-U}=x_{-U})
    \qquad\text{and}\qquad
    \mu(X_i=a\mid X_{-U}=x_{-U},\,X_j=b).
\]
The vertices in $U\setminus\{i,j\}$ remain free, so the effect
of pinning $j$ can reach $i$ through them.

\paragraph{Direct influence in proper colourings.}
For proper colourings, we can bound the \emph{direct influence}
of $j$ on $i$ by counting available colours. Fix the colours of
all vertices except $i$ and $j$. Compare the conditional distributions
at $i$ for two distinct feasible colours at $j$. Define
\[
 d_{i\leftarrow j}
   := \max_{\substack{
        x_{-i},\,y_{-i}\in\operatorname{supp}(\mu_{-i})\\
        x_j\ne y_j,\quad x_k=y_k\ \forall k\notin\{i,j\}}}
      \bigl\|\mu_i(\cdot\mid x_{-i})-
              \mu_i(\cdot\mid y_{-i})\bigr\|_{\mathrm{TV}}.
\]
If no such pair exists, set $d_{i\leftarrow j}=0$.
We define $J_{ij}:=\max\{d_{i\leftarrow j},d_{j\leftarrow i}\}$
before choosing $U$. Thus $J_{ij}$ bounds the direct influence
in either direction under every feasible pinning.

Given $x_{-i}$, the colour at $i$ is uniform over at least
$q-\deg(i)$ available colours. Recolouring a neighbour can remove
at most one colour and add at most one. Thus, for $q>\Delta$,
\[
    J_{ij}=0\quad\text{if }ij\notin E,
    \qquad
    J_{ij}\leq\frac{1}{q-\Delta}\quad\text{if }ij\in E.
\]
The inequality can be strict. Summing over neighbours gives
$\sum_{j\ne i}J_{ij}\leq\Delta/(q-\Delta)$.

\par\endgroup
\endgroup

\begingroup
\setlength{\parskip}{1pt minus 1pt}
\setlength{\baselineskip}{11.2pt}
\setlength{\abovedisplayskip}{4pt plus 1pt minus 2pt}
\setlength{\belowdisplayskip}{4pt plus 1pt minus 2pt}
\setlength{\abovedisplayshortskip}{1pt}
\setlength{\belowdisplayshortskip}{3pt}
\paragraph{Expected direct influence from free neighbours.}
We first estimate the total direct influence on one vertex from its
free neighbours.
The pinned neighbours of $i$ still restrict its available colours.
Their colours are fixed throughout the comparison.
Writing $N(i)$ for the neighbours of $i$, we sum the bounds
on direct influence over its free neighbours,
\[
    S_i(U):=\sum_{j\in U\setminus\{i\}}J_{ij}
           =\sum_{j\in N(i)\cap U}J_{ij}
           =\sum_{j\in N(i)}J_{ij}\1_{\{j\in U\}}.
\]
Here we sum over vertices. The sum over colours appears
in the total variation distance in Definition~\ref{Def:TV-distance}.

A neighbour $j$ contributes $J_{ij}$ if it is free and zero otherwise.
For $\Delta>0$ and $q\geq(1+\delta)\Delta$ with $\delta>0$,
linearity of expectation gives
\begin{align*}
    \mathbb E_U[S_i(U)\mid i\in U]
      &= \sum_{j\in N(i)}J_{ij}\Pr(j\in U\mid i\in U)
       = \sum_{j\in N(i)}J_{ij}\frac{\Pr(i\in U,\,j\in U)}{\Pr(i\in U)} \\
      &= \frac{p^2}{p}\sum_{j\in N(i)}J_{ij}
       = p\sum_{j\in N(i)}J_{ij}
       \leq \frac{p\Delta}{q-\Delta}
       \leq \frac{p}{\delta}.
\end{align*}
The last inequality uses $q-\Delta\geq\delta\Delta$.
A free vertex of degree $\Delta$ has $p\Delta$ free neighbours
in expectation. Their expected total direct influence is at most
$p/\delta$, which we can make small by choosing $p$ as a
function of $\delta$ alone.

\paragraph{Vertices with many free neighbours.}
For a particular choice of $U$, many more neighbours of $i$
may be free than expected. In fact, conditional on $i\in U$,
all its neighbours remain free with probability $p^{\deg(i)}$.
On that event, the total direct influence on $i$ is bounded by
\[
    S_i(U)=\sum_{j\in N(i)}J_{ij}
    \leq \frac{\Delta}{q-\Delta}\leq\frac{1}{\delta}.
\]
Although the upper bound $1/\delta$ is independent of $n$ and $\Delta$,
it need not be sufficiently small for our purposes. Recall that our
objective is to bound $D_U$ in terms of the single-coordinate
contributions $e_i$. As discussed earlier, if the total direct
influence on every free vertex from its free neighbours is sufficiently
small, we can bound $D_U$ by a constant multiple of $\sum_{i\in U}e_i$.

However, for a particular realisation of $U$, the sum $S_i(U)$ may be
large for some free vertices, even when it is small for all the others.

Before declaring such a vertex $i$ exceptional, we can examine why
this sum is large. It may be that $i$ interacts strongly with only a
few other free vertices. This suggests grouping $i$ together with these
vertices and treating them as a single unit, which we call a \emph{block}.
The strong interactions between these vertices are now internal to the
block. The total direct influence across the boundary of the resulting
block may be sufficiently small, even though the corresponding sum
for each of its constituent vertices was large.

\paragraph{Grouping strongly interacting vertices.}
Motivated by this observation, we compare $J_{ij}$ for each pair
of adjacent free vertices with a threshold $\zeta>0$.
Call an edge $ij$ \emph{strong} if $J_{ij}>\zeta$ and
\emph{weak} if $J_{ij}\leq\zeta$.
Form an auxiliary graph $H_U$ on the free vertices by keeping
only the strong edges of $G[U]$.
We first group the free vertices into the connected components
of $H_U$. An isolated vertex forms a component by itself.
In Figure~\ref{fig:rr-weak}, the solid edges form $H_U$ with
components $B_1$, $B_2$ and $B_3$. The dashed edges of $G[U]$
can still make these blocks dependent.

For a component to serve as a \emph{regular block}, both its size
and the total direct influence across its boundary must be small.

Let $T$ be the union of the regular blocks. To bound $D_T$ by a
constant multiple of $\sum_{i\in T}e_i$, we first bound $D_T$ in
terms of the relative entropies $D_B$ retained on individual regular
blocks $B$. It is in this first step that we need to control the
direct influences across block boundaries.

In Figure~\ref{fig:rr-weak}, for instance, $J_{45}$ contributes to
both $S_4(U)$ and $S_5(U)$. Once we group vertices $4$ and $5$ into
a single block $B_2$, only the dashed edges $3$--$4$ and $5$--$6$
cross its boundary. The total direct influence across this boundary
is therefore bounded by $J_{34}+J_{56}$.

\par\vspace{-9pt}
\paragraph{Pairwise dependence and maximal correlation.}
Having controlled the direct influences across block boundaries,
we still need to bound $D_B$ by a constant multiple of $\sum_{i\in B}e_i$
for each regular block $B$. For this, we examine how strongly the
colours within $B$ depend on one another.

Fix a feasible pinning $X_{-U}=\tau$. Under
$\mu^\tau=\mu(\cdot\mid X_{-U}=\tau)$, two distinct free vertices
$i,j\in U$ exhibit \emph{pairwise dependence} if learning the colour
of $j$ can change the probability of some colour at $i$. This dependence
can be transmitted through other free vertices. For instance, in a
uniformly random proper $q$-colouring of the path $i$--$k$--$j$, pinning
$j$ to colour $a$ prevents $k$ from receiving $a$. Whatever colour $k$
receives, $a$ is therefore one of the $q-1$ equally likely choices at $i$.
Thus the probability that $i$ receives $a$ increases from $1/q$ to
$1/(q-1)$, even though $J_{ij}=0$.

To see why strong dependence can be problematic, consider the block
$B_2=\{4,5\}$ in Figure~\ref{fig:rr-weak}. The vertices outside $U$
are already pinned. Imagine that further pinning the vertices in
$U\setminus B_2$ leaves only two feasible colour pairs, (red, blue)
and (blue, red). A joint update can interchange the colours, yet
neither vertex can change colour alone.

To quantify this dependence, we assign numerical scores to the colours
at $i$ and $j$ using two functions $f,g:[q]\to\mathbb R$, respectively. The
\emph{correlation} of the scores $Y=f(X_i)$ and $Z=g(X_j)$ is
\[
    \operatorname{Corr}(Y,Z)
    =\frac{\E[YZ]-\E[Y]\E[Z]}{\sqrt{\Var(Y)\Var(Z)}}.
\]
All expectations are conditional on the current pinning. Each score
must take at least two distinct values with positive probability.
Otherwise the denominator vanishes.

Returning to our example, choose $Y=\1_{\{X_4=\mathrm{red}\}}$ and
$Z=\1_{\{X_5=\mathrm{blue}\}}$. For (red, blue), both scores and
their product equal $1$. For (blue, red), all three equal $0$.
Under the uniform distribution, each pair has probability $1/2$,
so $\E[Y]=\E[Z]=\E[YZ]=1/2$. In either case, each score is $1/2$
away from its mean, so both variances are $(1/2)^2=1/4$. Hence
\[
    \operatorname{Corr}(Y,Z)
    =\frac{1/2-(1/2)\cdot(1/2)}{\sqrt{(1/4)\cdot(1/4)}}
    =\frac{1/2-1/4}{1/4}=\frac{1/4}{1/4}=1.
\]

Different assignments of numerical scores may yield different
correlations. We call the largest absolute correlation obtainable
over all admissible choices of $f$ and $g$ the \emph{maximal correlation}
between the two vertices. If only one colour is feasible at either
vertex, every assignment gives a constant score at that vertex.
In this case, we define maximal correlation to be zero.

We require two bounds after every feasible pinning outside a regular
block $B$ and every further feasible pinning within $B$. First, the
maximal correlation between any two remaining free vertices must be
at most a fixed $r<1$. Second, if a colour has probability $s$ at a
free vertex, then after pinning all the other free vertices its
probability must be at most $K_0s$, for a fixed $K_0$.

Under these two conditions, we show that $D_B\leq C_0\sum_{i\in B}e_i$,
where $C_0$ depends only on $r$, $K_0$ and the maximum block size.

\begingroup
\setlength{\baselineskip}{11pt}
\setlength{\abovedisplayskip}{2pt plus 1pt minus 2pt}
\setlength{\belowdisplayskip}{2pt plus 1pt minus 2pt}
\setlength{\abovedisplayshortskip}{1pt minus 1pt}
\setlength{\belowdisplayshortskip}{2pt minus 2pt}
\par\vspace{-9pt}
\paragraph{Bounding the weight of a regular vertex.}
Let us return to the favourable realisation of $U$ in
Figure~\ref{fig:rr-weak}, where we allow at most three vertices per
block and all three blocks are regular. How do we bound the weight
of, say, vertex $4$?

Since the total direct influence across the boundary of each block
is sufficiently small, we can establish approximate entropy
tensorisation across blocks, giving
\[
    D_U\leq a_1D_{B_1}+a_2D_{B_2}+a_3D_{B_3},
\]
where the coefficients $a_1,a_2,a_3$ account for the dependence
between blocks and are bounded by a constant independent of $n$
and $\Delta$. If the blocks were independent under $\mu$ given
$X_{-U}$, we could take $a_1=a_2=a_3=1$.

Vertex $4$ belongs to the block $B_2=\{4,5\}$. Applying the preceding
bound on relative entropy within a small block gives
\[
    a_2D_{B_2}\leq a_2C_0(e_4+e_5).
\]
Since vertex $4$ belongs to exactly one block, applying the
corresponding bounds within all three blocks gives
\[
    w_4(U)=w_5(U)=a_2C_0.
\]
{\spaceskip=.285em plus .09em minus .11em\relax
\looseness=-1
Thus, the weight of a vertex is determined by the coefficient of
its block in the tensorisation bound across blocks and the
tensorisation constant within that block. Both are bounded
independently of $n$ and $\Delta$.\par}

When exceptional vertices are present, we pin them and apply the
same argument to the remaining regular blocks. This gives the
desired bound on $w_j^{\mathrm{reg}}(U)$ for every regular vertex
$j$. It remains to control $w_j^{\mathrm{exc}}(U)$.
\par\endgroup

\setlength{\baselineskip}{12pt}
\par\vspace{-9pt}
\paragraph{Regular blocks and exceptional vertices.}
Which components of $H_U$ can we retain as regular blocks? To see what
guides this choice, suppose for now that we have fixed the set $T$ of
regular vertices. Write $\mathcal E=U\setminus T$ for the exceptional
vertices. We have seen how to bound $D_T$. For the contribution of
the exceptional vertices, we seek a bound of the form
\[
    D_U-D_T\leq\sum_{j\in U}w_j^{\mathrm{exc}}(U)e_j.
\]
Why does the sum run over all of $U$? When we reveal the exceptional
vertices, the regular vertices are still free. In particular, several
exceptional vertices may contribute to the coefficient of $e_j$ even
when $j$ is regular.

\par\vspace{-9pt}
\paragraph{What remains after updating the regular vertices?}
To isolate $D_U-D_T$, draw $X$ from $\rho$ and resample $X_T$
jointly from $\mu_T(\cdot\mid X_{-T})$. We keep the values of the
exceptional vertices and of all vertices outside $U$ fixed. Write
$\rho'$ for the resulting distribution. By the chain rule~\eqref{eq:chain-rule},
this update reduces the relative entropy on $U$ by exactly $D_T$.

Write $e_i$ and $e_i'$ for the single-coordinate conditional relative
entropies at $i$ before and after the update, respectively. For every
$i\in T$, the conditional distribution of $X_i$ given $X_{-i}$ under
$\rho'$ now agrees with that under $\mu$, so $e_i'=0$. At an
exceptional vertex $i$, the value of $X_i$ has stayed fixed, but the
values of the regular vertices on which we condition may have changed.
Thus $e_i'$ can differ from $e_i$.

\par\vspace{-9pt}
\paragraph{Bounding the remaining relative entropy.}
How can we use the $e_i'$ to bound $D_U-D_T$? Fix the graph. For the
moment, suppose that a single finite constant suffices for approximate
entropy tensorisation~\eqref{eq:et} after every feasible pinning of
$\mu$, including the empty pinning. Let $C_*$ be the smallest such
constant. It may depend on $n$ and $\Delta$. We shall see how to bound
it independently of both and how the proof avoids assuming finiteness.

Apply~\eqref{eq:et} to $\rho'$ and $\mu$ conditional on $X_{-U}$,
then average over $X_{-U}\sim\rho_{-U}$. Since $e_i'=0$ on $T$, we obtain
\[
    D_U-D_T\leq C_*\sum_{i\in U}e_i'
              = C_*\sum_{i\in\mathcal E}e_i'.
\]
The sum on the right involves $\rho'$, whereas our weights multiply
the $e_j$ for the original distribution $\rho$. To relate the two,
we seek coefficients $b_j(U)$ such that
\[
    \sum_{i\in\mathcal E}e_i'\leq\sum_{j\in U}b_j(U)e_j.
\]
Set $b_j(U)=0$ outside $U$. Combining these inequalities with our
bound on $D_T$ gives
\[
    D_U\leq\sum_{j\in U}\Bigl(w_j^{\mathrm{reg}}(U)
    +\underbrace{C_*b_j(U)}_{w_j^{\mathrm{exc}}(U)}\Bigr)e_j.
\]

\par\vspace{-9pt}
\paragraph{Which exceptional vertices can contribute to $b_j(U)$?}
To bound $e_i'$ for $i\in\mathcal E$, we leave $i$ and the regular
vertices free and pin all other exceptional vertices. We then add the
bounds over $i\in\mathcal E$. Consider Figure~\ref{fig:rr-weak} again,
this time allowing at most two vertices per block. The three vertices
of $B_1$ are exceptional. Suppose that $B_2$ and $B_3$ are regular.

Although $e_6'=0$, the original $e_6$ can appear in our bound on $e_3'$.
Indeed, vertex $3$ can influence vertex $6$ through vertices $4$ and $5$.
When we consider vertex $1$ or $2$, vertex $3$ is pinned, cutting off
every path to vertex $6$. Thus only vertex $3$ can contribute to
$b_6(U)$ in this example. In general, many exceptional vertices can
influence the same regular vertex through different sequences of blocks.
How can we bound their combined contribution?

\par\vspace{-9pt}
\paragraph{Choosing regular blocks using boundary scores.}
We assign each free vertex $i$ a \emph{boundary score} $z_i(U)\in[0,1]$
and set $z_i(U)=0$ outside $U$. All vertices in the same component $B$
of $H_U$ receive a common score $z_B$. A score of $1$ makes all its
vertices exceptional. Otherwise, the component forms a regular block
of size at most $m$, the maximum block size we allow.

Fix a sufficiently small constant $\xi>0$ and take
$\zeta=\xi/(1+m^2)$ as the threshold for strong edges in $H_U$.
For each realisation of $U$, we require every regular block $B$ to satisfy
\[
    \sum_{i\in B}\sum_{j\in U\setminus B}J_{ij}\leq\xi,
    \qquad
    \sum_{i\in B}\sum_{j\in U\setminus B}J_{ij}z_j(U)\leq\xi z_B.
\]
The first inequality limits the total direct influence across the
boundary of $B$. This lets us combine the entropy bounds for the
regular blocks and control $w_j^{\mathrm{reg}}(U)$.

The second inequality helps us bound $b_j(U)$. Since only exceptional
vertices contribute to the sum of the $e_i'$, we want to track how
their influence reaches $B$. Each boundary edge is weighted by the
score of its endpoint outside $B$. If that endpoint is exceptional,
its score is $1$ and we count its direct influence in full. If it is
regular, we use the same inequality for its block to account for the
influence reaching it from exceptional vertices.

For instance, in Figure~\ref{fig:rr-weak} the two inequalities for
$B_2=\{4,5\}$ read
\[
    J_{34}+J_{56}\leq\xi,\qquad
    J_{34}z_3+J_{56}z_6\leq\xi z_{B_2}.
\]
The edge $5$--$6$ contributes $J_{56}z_6$ to the weighted sum for
$B_2$, since $6$ lies outside $B_2$. For $B_3=\{6\}$, the same edge
contributes $J_{56}z_5$, since $5$ now lies outside the block.

\par\vspace{-9pt}
\paragraph{How does the boundary score of vertex $6$ help us bound $w_6^{\mathrm{exc}}(U)$?}
For the influence of vertex $3$ to reach vertex $6$, it must cross
both boundary edges $3$--$4$ and $5$--$6$. The strong interaction
between vertices $4$ and $5$ is accounted for within the block $B_2$.
Why do the two boundary influences enter our estimate as a product?

Suppose, for illustration, that $5$ is the only neighbour of $6$ in
$G$. If $5$ is red, $6$ cannot be red. Otherwise, $6$ is red with
probability $1/(q-1)$. Thus if changing the colour pinned at $3$
changes the probability that $5$ is red by $\varepsilon$ in absolute
value, the probability that $6$ is red changes by $\varepsilon/(q-1)$.
Here the factor $1/(q-1)$ measures how sensitive the colour at $6$ is
to the colour at $5$. In the comparison of Section~\ref{sec:score-columns},
each crossing contributes a factor proportional to the direct influence
across that edge. Even after accounting for repeated crossings, we
obtain an upper bound on $b_6(U)$ proportional to $J_{34}J_{56}$.

We can now apply the weighted inequality twice. Since $z_3=1$ and
$z_5=z_{B_2}$, we have
\[
 \underbrace{J_{34}\leq J_{34}+J_{56}z_6\leq\xi z_{B_2}}_{\text{for }B_2},
 \qquad
 \underbrace{J_{56}z_{B_2}\leq\xi z_6}_{\text{for }B_3}.
\]
Multiplying the first bound by $J_{56}$ and the second by $\xi$ gives
\[
    \boxed{J_{34}J_{56}\leq\xi\bigl(J_{56}z_{B_2}\bigr)
    \leq\xi^2z_6.}
\]
Thus the score of vertex $6$ alone suffices to bound $b_6(U)$.
More generally, summing the contributions of all exceptional vertices
as in Section~\ref{sec:score-columns} gives, for every $j$,
\[
    b_j(U)\leq C_1z_j(U),\qquad
    w_j^{\mathrm{exc}}(U)=C_*b_j(U)\leq C_*C_1z_j(U),
\]
where $C_1$ is independent of $p$, $n$ and $\Delta$.

\par\vspace{-9pt}
\paragraph{Why do we need a third property?}
We could satisfy both boundary inequalities simply by declaring every
free vertex exceptional. There would then be no regular blocks.
For each fixed vertex $j$, however, we would have
$\mathbb E_U[z_j(U)]=\Pr(j\in U)=p$. Since $A\geq1$, this is at
least $p^A$. We need the coefficient of $C_*$ in the expected weight
to be small compared with $p^A$, the factor in Step~1. We therefore seek
\[
    \mathbb E_U[z_j(U)]=O(p^{m+1})\qquad\text{for every }j\in V,
\]
with the implied constant independent of $p$, $n$ and $\Delta$.
We can choose $m$ so that $m+1>A$.

Can we meet all three requirements simultaneously? Lemma~\ref{erasure}
constructs the scores directly from $U$ and the direct influences
$J_{ij}$. We need not choose the regular blocks in advance. For each
$U$, the scores determine which components of $H_U$ are regular, and
both boundary inequalities hold on every such component. Averaging
these same scores over the random choice of $U$ gives the third bound.

\par\vspace{-9pt}
\paragraph{Bounding the expected boundary score.}
For illustration, take $m=1$. Each regular block is a single
vertex. The total direct influence from free neighbours gives
\[
 z_i(U)=\min\{1,S_i(U)/\zeta\}\quad(i\in U),
 \qquad
 \mathbb E_U[z_i(U)]\leq\frac{p^2}{\zeta}\sum_{j\ne i}J_{ij}.
\]
The factor $p^2$ appears because both $i$ and $j$ must be free.
For larger $m$, we bound $z_i(U)$ by a weighted sum
over ways of growing a connected set from $i$. Each step adds
a new vertex adjacent to the set. After $m$ steps, all $m+1$
vertices must be free for the term to contribute.
Since the total direct influence on each vertex is bounded,
the sum of the weights of all these choices is bounded
independently of $n$ and $\Delta$. Hence
$\mathbb E_U[z_i(U)]=O(p^{m+1})$.

\par\vspace{-9pt}
\paragraph{Obtaining a uniform constant.}
Recall that the tensorisation bounds across and within regular
blocks give $w_j^{\mathrm{reg}}(U)\leq B_*$ for a constant $B_*$
independent of $p$, $n$ and $\Delta$. The exceptional contribution
$C_*b_j(U)$ still contains the unknown $C_*$. This is where the
small expected score matters. Since $m+1>A$, we can choose $p>0$
sufficiently small that, for every $j$,
\[
   \mathbb E_U[b_j(U)]\leq C_1\mathbb E_U[z_j(U)]
     \leq C_2p^{m+1}\leq\tfrac12 p^A.
\]
Here $B_*,C_1,C_2$ are fixed before we choose $p$. Thus, for
$w_j(U)=w_j^{\mathrm{reg}}(U)+C_*b_j(U)$, the expected weight is
at most $B_*+\tfrac12 p^A C_*$.

The same argument applies after any feasible initial pinning. Write
$V'$ for the vertices it leaves free. Averaging over $U\subseteq V'$
and using Step~1 yields
\[
 p^A D\leq\mathbb E_U[D_U]
 \leq\left(B_*+\tfrac12 p^A C_*\right)\sum_{j\in V'}e_j.
\]
Since this holds for every pinning and every admissible $\rho$, the
minimality of $C_*$ gives
\[
 C_*\leq \frac{B_*}{p^A}+\frac{C_*}{2}
 \qquad\Longrightarrow\qquad
 C_*\leq \frac{2B_*}{p^A}.
\]
Thus we can take $B=2B_*$ in Step~2.
For uniform proper colourings with
$q\geq\max\{\Delta+2,(1+\delta)\Delta\}$ and fixed $\delta>0$,
we can choose $A$, $B_*$ and $p$ as functions of $\delta$ alone.
The resulting tensorisation bound is independent of both $n$ and
$\Delta$.

\par\vspace{-9pt}
\paragraph{Why is the argument not circular?}
In this calculation we assumed that $C_*$ was finite for a fixed
graph so that we could subtract $C_*/2$ in the last step. The proof in
Section~\ref{sec:exceptional} avoids even this assumption by induction
on the number of free vertices. If $U\subsetneq V'$, pinning
$V'\setminus U$ lets us apply the induction hypothesis. If $U=V'$,
the proof shows that any positive excess of $D$ over the proposed
bound would have to increase each time we resample the regular
vertices. This is impossible, since resampling the same set twice
gives the same distribution as resampling it once.

\par\endgroup
\else
\rrComponentWeights

\paragraph{Why keep $p$ fixed?}
In the construction of Chen, Liu and Vigoda, the fraction of vertices
left free tends to zero as $\Delta$ grows. In our setting, that would
make the fraction $p^A$ of relative entropy guaranteed by Step~1
vanish. We keep $p$ fixed and allow large components. To assign a
weight to a vertex, we ask how strongly the other free vertices can
influence it.

\paragraph{What can one neighbour change?}
Fix $\delta>0$ and consider uniform proper colourings with
\mbox{$q\geq\max\{\Delta+2,(1+\delta)\Delta\}$}.
To update $i$, we choose uniformly among at least $q-\Delta$
available colours. Changing the colour of one neighbour $j$ can
remove at most one colour from this palette and restore at most one.

Compare two feasible colours at $j$ with all colours outside
$\{i,j\}$ fixed. The largest total variation distance we can obtain
between the two update distributions at $i$ is the \emph{direct
influence} $d_{i\leftarrow j}$. It is at most $1/(q-\Delta)$.
A pinned neighbour restricts the palette but cannot change colour.

Take a vertex $i$ of degree $\Delta$. Given that $i$ is free, it has
$p\Delta$ free neighbours on average. Each has influence at most
$1/(\delta\Delta)$.
The two factors of $\Delta$ cancel. The expected total direct influence
is at most $p/\delta$, which we can make small by choosing $p$ as a
function of $\delta$ alone.
\par\endgroup

\begin{figure}[H]
\centering
\begin{tikzpicture}[x=1pt,y=1pt,font=\small,
  free/.style={circle,fill=link,draw=link,inner sep=0pt,minimum size=8pt},
  pinned/.style={rectangle,fill=white,draw=ink!60,inner sep=0pt,minimum size=7pt,line width=.8pt}]
  \foreach \x/\d/\q/\h/\w in {0/4/8/2/2.1,225/12/24/6/.85}{
    \begin{scope}[shift={(\x,0)}]
      \node[font=\small\bfseries,text=ink] at (0,60) {Degree $\d$, \q\ colours};
      \foreach \z in {1,...,\d}{
        \pgfmathsetmacro{\ang}{90+360*(\z-1)/\d}
        \ifodd\z
          \draw[link,line width=\w pt] (0,0) -- (\ang:39pt) node[free] {};
        \else
          \draw[ink!36,line width=.65pt] (0,0) -- (\ang:39pt) node[pinned] {};
        \fi
      }
      \node[circle,fill=ink,minimum size=17pt,inner sep=0pt,text=white] at (0,0) {$i$};
      \node at (0,-59) {$\h$ free neighbours, at most $1/\d$ each};
    \end{scope}
  }
  \draw[ink!20] (112.5,-43)--(112.5,43);
\end{tikzpicture}
\caption{With $q=2\Delta$ and $p=1/2$, each star shows the average
number of free neighbours (circles). Squares are pinned. Tripling
the degree leaves the same bound of $1/2$ on total direct influence.}
\label{fig:rr-stars}
\end{figure}

\paragraph{Why look at one vertex at a time?}
Even with a small average, every neighbour of a vertex can be free.
Take many disjoint copies of a star. The chance that any particular
star is entirely free can be tiny. With enough copies, this happens
somewhere with probability close to one. To avoid it everywhere we
would have to shrink $p$ as $n$ grows.

But a fully free star elsewhere contributes nothing to the weight of
$e_j$ at a fixed vertex $j$. In a connected graph we ask how much
influence can reach $j$ through the intervening free vertices.

\paragraph{One component can contain many small blocks.}
Keep only edges of $G[U]$ with direct influence above a fixed threshold
in either direction. Each resulting component is a candidate block.
For a \emph{regular block} we limit both its size and the total
influence across its boundary. We set aside the remaining vertices
as \emph{exceptional}. Even a small group can have too many weak
interactions with its neighbours.

\begin{figure}[H]
\centering
\begin{tikzpicture}[x=1pt,y=1pt,font=\small,
  point/.style={circle,minimum size=18pt,inner sep=0pt,fill=ink,text=white},
  group/.style={rounded corners=13pt,fill=link!5,draw=link!46,line width=.7pt},
  strong/.style={line width=1.45pt,draw=ink},
  weak/.style={line width=1.15pt,draw=link,dash pattern=on 4pt off 3pt}]
  \draw[group] (1,-32) rectangle (113,32);
  \draw[group] (171,-32) rectangle (267,32);
  \draw[group] (325,-32) rectangle (381,32);
  \foreach \i/\x/\y in {1/26/16,2/26/-16,3/87/0,4/193/0,5/245/0,6/353/0}{
    \coordinate (v\i) at (\x,\y);
  }
  \draw[strong] (v1)--(v2)--(v3)--cycle (v4)--(v5);
  \draw[weak] (v3)--(v4) (v5)--(v6);
  \foreach \i in {1,...,6} \node[point] at (v\i) {$\i$};
  \foreach \x/\i in {57/1,219/2,353/3}
     \node[text=ink] at (\x,-45) {$B_{\i}$};
\end{tikzpicture}
\caption{The strong edges (solid) form three blocks. The weak edges
(dashed) still transmit influence. A change at $3$ can affect $6$
through $4$ and $5$.}
\label{fig:rr-weak}
\end{figure}

\paragraph{What can go wrong inside a small block?}
Consider a three-vertex path with only two colours. There are two
proper colourings, yet no vertex can change colour on its own.

The endpoints always agree. This is an extreme case of \emph{pairwise
dependence}, where learning one colour changes the probabilities at
another vertex. Give the colours at each endpoint numerical scores.
The largest absolute correlation over choices for which both scores
vary is the \emph{maximal correlation}. On this path it is one.

In our setting we bound this correlation away from one after every
feasible pinning. We also bound the factor by which pinning can
increase a colour's probability. Together these bounds let us compare
a joint update with single-vertex updates at a cost that depends on
the block size.

\paragraph{Following the weight of $e_j$.}
Fix $j$ before choosing $U$. Resample the regular vertices jointly,
holding the exceptional ones fixed. Write $w_j^{\mathrm{reg}}(U)$ for the coefficient
of $e_j$ in our bound on the relative entropy removed. Within each
block the comparison costs a constant since we limit the block size.
We make the influence across each boundary small enough that the
total effect decreases geometrically with the number of boundaries
crossed. Summing over all distances gives a constant bound $B_*$
on $w_j^{\mathrm{reg}}(U)$.

After this update, the single-vertex conditional relative entropies
at regular vertices vanish. We bound the sum over exceptional
vertices in terms of the original $e_j$'s. Call the coefficient
of $e_j$ in this bound $b_j(U)$. Even when $j$ is regular, several
exceptional vertices can contribute to $b_j(U)$.

\paragraph{Why allowing larger blocks helps.}
Take $j=4$ in Figure~\ref{fig:rr-weak}. With singleton blocks the
strong edge from $4$ to $5$ crosses a block boundary. If we allow
pairs, this edge lies inside $\{4,5\}$. Only the weak edges to $3$
and $6$ cross its boundary. The triangle is too large for one
block, so its vertices are exceptional.

How much can vertex $3$ contribute to the weight at $4$? If $4$
and $3$ were the only free vertices, both would fit in a pair.
For $3$ to be exceptional we need at least one more free vertex.
We can therefore bound its contribution by considering all the
ways to extend $\{4,3\}$ to a third vertex.

\begin{figure}[H]
\centering
\begin{tikzpicture}[x=1pt,y=1pt,font=\small,
  active/.style={circle,draw=link,fill=link,text=white,minimum size=16pt,inner sep=0pt},
  pending/.style={circle,draw=ink!36,fill=white,text=ink!70,minimum size=16pt,inner sep=0pt},
  origin/.style={active,draw=ink,fill=ink}]
  \foreach \shiftx/\step in {0/1,148/2,296/3}{
    \begin{scope}[shift={(\shiftx,0)}]
       \draw[ink!26,line width=.8pt] (0,0) -- (40,0) -- (80,0);
       \ifnum\step>1 \draw[link,dashed,line width=1.1pt] (0,0)--(40,0);\fi
       \ifnum\step>2 \draw[ink,line width=1.4pt] (40,0)--(80,0);\fi
       \node[origin] at (0,0) {$4$};
       \ifnum\step>1 \node[active] at (40,0) {$3$};
       \else \node[pending] at (40,0) {$3$};\fi
       \ifnum\step>2 \node[active] at (80,0) {$2$};
       \else \node[pending] at (80,0) {$2$};\fi
    \end{scope}
  }
  \foreach \x in {114,262} \draw[->,ink!68,line width=.8pt] (\x-12,0) -- (\x+12,0);
  \node at (40,-24) {$4$ is free};
  \node at (188,-24) {$4,3$ are free};
  \node at (336,-24) {$4,3,2$ are free};
  \node[text=link] at (40,-41) {$p$};
  \node[text=link] at (188,-41) {$p^2$};
  \node[text=link] at (336,-41) {$p^3$};
\end{tikzpicture}
\caption{Growing a set from vertex $4$. Each filled vertex must
be free. We have yet to check the outlined vertices. Independence
gives one factor of $p$ for each new vertex.}
\label{fig:rr-growth}
\end{figure}

In general, let $m$ be the largest block size we allow. We assign
each vertex a \emph{boundary score}. Exceptional vertices have
score one. At a regular vertex $j$ the score accounts for influence
from all exceptional vertices, including influence transmitted
through other blocks. A constant times the score at $j$ bounds
$b_j(U)$.

As long as the set we have reached from $j$ fits in a single block,
we can still include its internal interactions in the block comparison.
So we bound the score by summing over ways to grow a connected set
from $j$ to $m+1$ distinct vertices. We weight each new vertex by the
total direct influence linking it to the current set, up to a fixed
factor. Each sequence contributes only when all $m+1$ vertices are
free, an event of probability $p^{m+1}$.

The number of choices at each step can grow with the graph. Their
\emph{total weight} stays bounded. Each of at most $m$ vertices has
total direct influence at most $1/\delta$ on all possible next
vertices combined. After $m$ steps we obtain
$\E_U[b_j(U)]\leq H p^{m+1}$, with $H$ independent of $p$, $n$
and $\Delta$.

\paragraph{Choosing $p$ once.}
For example, take $A=2$ and allow pairs. Halving $p$ divides the
fraction $p^2$ guaranteed by Step~1 by four. It divides our bound
on the exceptional contribution by \emph{eight}.

This is why we first choose $m$ with $m+1>A$. Then $H p^{m+1}$
decreases faster than $p^A$ as $p$ decreases. We can fix a positive
$p$ small enough that $H p^{m+1}\leq p^A/2$. For proper colourings
this choice depends only on $\delta$.

\paragraph{How the two contributions fit together.}
Step~1 guarantees a drop of at least $p^A D$ on average.
For tensorisation with constant $C$, we aim for an expected
weight of at most $Cp^A$ per vertex.

For $U\subsetneq V$, pinning the vertices outside $U$ lets us
use induction on the number of free vertices. This bounds $D_U-D_T$ by $C$ times the sum of the
single-vertex contributions at exceptional vertices after the regular
update. Thus $e_j$ has weight $w_j^{\mathrm{reg}}(U)+C b_j(U)$.
\begin{center}
\begin{tikzpicture}[x=1pt,y=1pt,font=\small]
  \fill[ink!8] (0,0) rectangle (205,43);
  \fill[link!9] (205,0) rectangle (410,43);
  \fill[ink] (0,41) rectangle (205,43);
  \fill[link] (205,41) rectangle (410,43);
  \node[text=ink,font=\small\bfseries] at (102.5,29) {Regular update};
  \node[text=link,font=\small\bfseries] at (307.5,29) {Remaining contribution};
  \node at (102.5,12) {$\E_U[w_j^{\mathrm{reg}}(U)]\leq B_*$};
  \node at (307.5,12) {$C\,\E_U[b_j(U)]\leq Cp^A/2$};
  \draw[ink!70] (0,-3)--(0,-8)--(410,-8)--(410,-3) (205,-8)--(205,-12);
  \node at (205,-22) {Expected weight of $e_j$ at most $Cp^A$ when $C=2B_*/p^A$};
\end{tikzpicture}
\end{center}
What if every vertex stays free? If all are regular, the update
is complete. Otherwise fix a vertex $i$ that is exceptional when
$U=V$. Its own contribution gives $b_i(V)\geq1$, so
$\Pr(U=V)\leq\E_U[b_i(U)]\leq p^A/2$.

Any excess of $D$ over $C\sum_j e_j$ enters the lower bound with
factor $p^A$. Only the full block can contribute an excess on the
other side, with at most half that factor. Thus a positive excess
would have to at least double after the regular update. This cannot
happen twice, since resampling the same set twice gives the same
distribution as resampling it once.

Thus $B=2B_*$ bounds every expected weight in Step~2. For proper
colourings, $B$ and $p$ depend only on $\delta$ and are independent
of $n$ and $\Delta$.

\paragraph{Mutual preferences.}
On the complete graph, each person chooses one other person or
abstains. If $j$ chooses $i$, only $i$ can form a rewarded pair
with $j$. Maximising the effect on each possible partner separately
would count incompatible choices together. We fix the choice of
$j$, sum its effects, and only then maximise over the choices.
For rewards $1\leq R\leq n^{1-\delta}$ with fixed $0<\delta<1$,
this lets us take $p=1/2$ and use singleton blocks throughout.
\fi

\iftechnicalintro
\subsection{Distribution testing via entropy
tensorisation}

Blanca, Chen, \v{S}tefankovi\v{c} and Vigoda~\cite{BCSV23}
study \emph{identity testing} in the coordinate conditional
sampling model. Given a known distribution $\mu$ and sampling
access to an unknown distribution $\rho$, the objective is to
distinguish, with probability at least $2/3$, between
$\rho=\mu$ and $\|\rho-\mu\|_{\mathrm{TV}}\geq\varepsilon$
for a given $0<\varepsilon<1$.

The algorithm has access to two sampling oracles.
\begin{itemize}
    \item A \emph{general sampling oracle} returns independent
    samples from $\rho$.
    \item A \emph{coordinate conditional sampling oracle}
    takes a coordinate $i$ and values $x_{-i}$ with
    $\rho_{-i}(x_{-i})>0$ and returns a sample from
    $\rho_i(\cdot\mid x_{-i})$.
\end{itemize}

Suppose that $\mu$ satisfies approximate entropy tensorisation~\eqref{eq:et} with constant $C$
and $\operatorname{supp}(\rho)\subseteq\operatorname{supp}(\mu)$.
If $\|\rho-\mu\|_{\mathrm{TV}}\geq\varepsilon$, then
tensorisation and Pinsker's inequality~\eqref{eq:pinsker} give
\begin{equation}
    \label{eq:testing-tensorisation}
    \frac{1}{n}\sum_{i\in V} e_i
    \geq \frac{D}{Cn}
    \geq \frac{2\varepsilon^2}{Cn}.
\end{equation}
The left-hand side is the same average that controls entropy
contraction for \GL. To test for a discrepancy, the algorithm
draws $X\sim\rho$ and independently chooses $i$ uniformly
from $V$. It then compares $\rho_i(\cdot\mid X_{-i})$ with
$\mu_i(\cdot\mid X_{-i})$, reducing the problem to
one-dimensional tests.

\paragraph{Application to proper graph colourings.}
Let $G$ have maximum degree $\Delta$, fix $\delta>0$, and
suppose $q\geq\max\{\Delta+2,(1+\delta)\Delta\}$.
For the uniform distribution $\mu$ on proper $q$-colourings
of $G$, each available colour has conditional probability at
least $1/q$. By Corollary~\ref{pottscor}, the tensorisation
constant depends only on $\delta$.

Suppose $\rho$ is supported on proper $q$-colourings and $q$
is polynomially bounded in $n$. Applying the testing algorithm
of Blanca et al.~\cite[Theorem~4.1 and Lemma~4.3]{BCSVfull}
with the support condition in~\cite[Remark~3]{BCSV23}
gives a query complexity of
\[
    \widetilde{O}\!\left(
        \frac{Cn\sqrt{q}}{\varepsilon^2}
    \right)
    = \widetilde{O}_{\delta}\!\left(
        \frac{n\sqrt{q}}{\varepsilon^2}
    \right).
\]
\else
\subsection{Distribution testing via entropy tensorisation}

Can we detect a discrepancy by looking at one vertex at a time?
We want to test whether an unknown distribution $\rho$ equals a known
$\mu$ or is at total variation distance at least $\varepsilon$ from it.
Assume every configuration possible under $\rho$ is possible under $\mu$.

In the sampling model of Blanca et~al.~\cite{BCSV23}, we draw a
configuration from $\rho$ and independently choose a vertex uniformly.
Holding the other values fixed, we can sample this vertex repeatedly
under $\rho$ and compare the samples with its conditional distribution
under $\mu$.

If the distributions are far apart, tensorisation and Pinsker's
inequality give
\begin{equation}
    \label{eq:testing-tensorisation}
    \frac1n\sum_{i\in V}e_i\geq \frac{D}{Cn}
                       \geq\frac{2\varepsilon^2}{Cn}.
\end{equation}
The left-hand side is the average conditional relative entropy in
this experiment. The same quantity gives a lower bound on the
relative entropy removed by one step of \GL.

For uniform proper colourings with $q\geq\max\{\Delta+2,(1+\delta)\Delta\}$,
each available colour has probability at least $1/q$ and $C$ depends
only on $\delta$. Under our support
assumption~\cite[Remark~3]{BCSV23}, the test of Blanca
et~al.~\cite[Theorem~4.1 and Lemma~4.3]{BCSVfull} uses
$\widetilde O_\delta(n\sqrt q/\varepsilon^2)$ queries and succeeds
with probability at least $2/3$ for $q$ polynomially bounded in $n$.
\fi

\iftechnicalintro
\paragraph{Reading guide.}
Section~\ref{sec:criterion} states and proves the general criterion
and gives sufficient conditions in terms of direct influences and
spectral independence. Section~\ref{sec:potts} applies these results
to colourings and Potts models. Section~\ref{sec:preferences} treats
mutual preferences, derives the sharp asymptotic constant for uniform
choices and compares it with the bounds obtained by vertex deletion.

\fi

\section{The general criterion}
\label{sec:criterion}

\begingroup
\setlength{\baselineskip}{12.8pt}
\setlength{\parskip}{2pt}
\setlength{\abovedisplayskip}{5pt}
\setlength{\belowdisplayskip}{5pt}
\setlength{\belowdisplayshortskip}{4pt}
\setlength{\abovedisplayshortskip}{2pt}
\clubpenalty=10000
\widowpenalty=10000
Our aim is to prove approximate entropy tensorisation~\eqref{eq:et},
$D\leq C\sum_{i\in V}e_i$, with $C$ independent of $n$ and $\Delta$. In
Section~\ref{sec:our-approach} we reduced this task to obtaining
two bounds on $\E_U[D_U]$. Block factorisation gives the lower
bound. For the upper bound, we seek non-negative weights $w_i(U)$
such that, for each realisation of $U$,
\[
    D_U\leq\sum_{i\in U}w_i(U)e_i,
\]
with $\E_U[w_i(U)]$ bounded independently of $n$ and $\Delta$
for every $i$. Theorem~\ref{master} gives sufficient conditions for this bound.
Here $D_U$ is the decrease in relative entropy
from updating all the coordinates of $U$ jointly, whereas $e_i$
is the decrease from updating coordinate $i$ alone. Each update
starts from the same distribution $\rho$.

How do we obtain these weights? As we saw in
Section~\ref{sec:our-approach}, we can sometimes group strongly
interacting coordinates into small blocks that interact only
weakly with one another. This suggests proving the upper bound in two steps. We first compare
the decrease in relative entropy from updating all of $U$ with
the decreases from updating its blocks separately. We then
compare the decrease from updating each block with the decreases
from updating its individual coordinates.

Fix the set $U$ of free coordinates and partition it into
non-empty, pairwise disjoint blocks $B_1,\ldots,B_r$. For the
moment, suppose that all the blocks are regular.

\par\vspace{-5pt}
\paragraph{Step 1. Tensorisation across blocks.}
We treat $B_j$ as a single coordinate $Y_j=X_{B_j}$,
the vector of values taken by the coordinates in $B_j$.
We seek a bound of the form
\[
    D_U\leq\sum_{j=1}^r a_jD_{B_j},
\]
where $D_{B_j}$ is the decrease in relative entropy from updating
all the coordinates of $B_j$ jointly, keeping every coordinate
outside $B_j$ fixed.

If the blocks were independent under $\mu$ conditional on $X_{-U}$,
entropy tensorisation for product distributions would allow us to
take $a_j=1$ for every $j$~\cite[Lemma~4.1]{CLV23}. For dependent
blocks, we must account for how strongly the blocks influence
one another to bound the $a_j$.

\par\vspace{-5pt}
\paragraph{Step 2. Tensorisation within blocks.}
We now consider each block $B_j$ separately, keeping all
coordinates outside it fixed. Since the blocks are small, under
the conditional probability and maximal correlation assumptions
discussed in Section~\ref{sec:which}, we can establish
\[
    D_{B_j}\leq C_0\sum_{i\in B_j}e_i,
\]
where $C_0$ is independent of $n$ and $\Delta$. We prove the
required bound for small blocks in Section~\ref{small}.

Combining the two steps gives
\[
    D_U\leq\sum_{j=1}^r a_jD_{B_j}
    \leq\sum_{j=1}^r a_jC_0\sum_{i\in B_j}e_i.
\]
Thus, for each $i\in B_j$, we can take $\boxed{w_i(U)=a_jC_0}$.
The coefficient $a_j$ accounts for the dependence between blocks,
while $C_0$ accounts for the dependence between coordinates
within a block.

\par\vspace{-5pt}
\paragraph{How do we obtain the coefficients $a_j$?}
Let us return to the favourable realisation of $U$ in
Figure~\ref{fig:rr-weak}, reproduced below for convenience.

\par\smallskip
\noindent\begin{minipage}[c]{0.53\linewidth}
    \centering
    \includegraphics[width=\linewidth]{weak-influences.pdf}
\end{minipage}\hfill
\begin{minipage}[c]{0.445\linewidth}
    The strong interactions give rise to three blocks,
    \[
        B_1=\{1,2,3\},\; B_2=\{4,5\},\; B_3=\{6\}.
    \]
    In the first step, we wish to establish
    \[
        D_U\leq a_1D_{B_1}+a_2D_{B_2}+a_3D_{B_3}.
    \]
\end{minipage}
\par\smallskip
How do we use what we know about the interactions between
individual vertices to obtain such a bound? For proper
colourings, we proceed as follows.

\par\vspace{-5pt}
\paragraph{From vertices to blocks.}
Recall the matrix $J$ introduced in Section~\ref{sec:our-approach}.
The entry $J_{uv}$ bounds the direct influence of vertex $u$ on
vertex $v$ and vice versa.

Summing the direct influences between each pair of distinct
blocks gives the matrix $S$ of Section~\ref{paths}. In
Figure~\ref{fig:rr-weak} only the edges $3$--$4$ and $5$--$6$
join distinct blocks, so we obtain
\[
    S_{CC}=0,\qquad S_{CF}=\sum_{u\in C,\,v\in F}J_{uv}\quad(C\ne F),
    \qquad
    S=\begin{pmatrix}
        0&J_{34}&0\\
        J_{34}&0&J_{56}\\
        0&J_{56}&0
    \end{pmatrix}.
\]
The strong interaction $J_{45}$ is absent from $S$ because
both vertices belong to $B_2$. We account for it when we
tensorise entropy within $B_2$ in Step~2.

\par\vspace{-5pt}
\paragraph{From direct influences to conditional influences between blocks.}
Since $S_{B_3B_1}=0$, can we conclude that revealing the colours
in $B_1$ has no effect on the colour distribution at vertex $6$?

Recall that vertices $4$ and $5$ are still free. Revealing the
colours of the vertices in $B_1$ fixes, in particular, the colour
of vertex $3$. This may change the conditional distribution of
the colour of vertex $4$, which in turn may affect the distribution
at vertex $5$ and subsequently at vertex $6$. Thus, $B_1$ may
influence $B_3$ through $B_2$, even though no edge directly
connects $B_1$ to $B_3$.

To account for influence transmitted through other free blocks,
we introduce a matrix $L$ in Section~\ref{sec:test}. For proper
colourings, $L_{ij}$ bounds the change in the conditional
distribution of $B_i$ upon revealing $B_j$. The row identifies the block
whose distribution may change and the column identifies the block
we reveal. Thus $L_{31}$ bounds the change at vertex $6$ when
we reveal $B_1$. Section~\ref{paths} shows how to bound these
changes using $S$.

\par\vspace{-5pt}
\paragraph{From conditional influences to relative entropy.}
How do these bounds on probabilities help us bound relative
entropy? In Section~\ref{sec:matrix-motivation} we introduce the
\emph{entropy comparison matrix} $\Gamma$. Fix the values outside $U$.
The chain rule splits the relative entropy into one term
for each block $B_i$. We bound each term by a weighted sum of
the decreases in relative entropy from updating the blocks
separately. For proper colourings, row $i$ of $\Gamma$ lists
the weights in the bound for $B_i$. In particular, $\Gamma_{ij}$
is the weight given to the update of $B_j$. When we add the
bounds for all $i$, the total weight given to $B_j$ is therefore
the sum of column $j$ of $\Gamma$. To obtain $a_j$ in Step~1,
we bound this sum uniformly over all feasible pinnings outside $U$.

For instance, in Figure~\ref{fig:rr-weak}, suppose that for every such pinning
\[
    \Gamma_{12}+\Gamma_{22}+\Gamma_{32}\leq a_2.
\]
Then $B_2$ contributes at most $a_2D_{B_2}$ to our upper bound
on $D_U$. Tensorising within $B_2$ gives
\[
    a_2D_{B_2}\leq a_2C_0(e_4+e_5),
\]
recovering the weights of vertices $4$ and $5$ discussed in
Section~\ref{sec:our-approach}.

Section~\ref{sec:test} constructs $\Gamma$ using $L$ and bounds
on conditional probabilities. In particular, we bound how much
revealing the remaining blocks can increase the probability of a
given value of $B_i$. We prove the entropy comparison in
Section~\ref{sec:local}.

To summarise, for proper colourings, the successive steps in
obtaining the block weights are
\[
    \underbrace{J}_{\substack{\text{Direct influences}\\\text{between vertices}}}
    \ \longrightarrow\
    \underbrace{S}_{\substack{\text{Direct influences}\\\text{between blocks}}}
    \ \longrightarrow\
    \underbrace{L}_{\substack{\text{Conditional influences}\\\text{between blocks}}}
    \ \longrightarrow\
    \underbrace{\Gamma}_{\substack{\text{Entropy}\\\text{comparison}}}
    \ \longrightarrow\
    \underbrace{a_j}_{\substack{\text{Weight of}\\\text{block }B_j}}.
\]

For some distributions, we can bound conditional influences
directly, without first estimating $J$ and $S$. The model of
mutual preferences in Section~\ref{sec:preferences} is one such
example.

We therefore begin with the general entropy comparison and the
construction of $\Gamma$. Section~\ref{sec:which} explains how to
use this comparison when exceptional coordinates are present.
We return in Section~\ref{sec:tv} to the question of how to verify
the required bounds using direct influences.
\par\endgroup

\subsection{How much weight should each block receive?}
\label{sec:matrix-motivation}

To carry out Step~1, fix a feasible pinning $X_{-U}=\tau$ and
write $\mu^\tau$ for the conditional distribution of $X_U$
under $\mu$ given this pinning. The chain rule gives one term
per block. For the block revealed last, this term is precisely
the decrease in relative entropy from updating that block.
How do we bound the terms for the blocks revealed earlier?

\begingroup
\setlength{\baselineskip}{12.8pt}
\setlength{\parskip}{2pt}
\setlength{\abovedisplayskip}{5pt}
\setlength{\belowdisplayskip}{5pt}
\setlength{\abovedisplayshortskip}{2pt}
\setlength{\belowdisplayshortskip}{4pt}
\paragraph{Revealing the blocks in order.}
Start each update from the same distribution $\nu$ on $U$, with
$\operatorname{supp}(\nu)\subseteq\operatorname{supp}(\mu^\tau)$.
A joint update replaces $\nu$ by $\mu^\tau$, removing all of
$D=D_{\mathrm{KL}}(\nu\Vert\mu^\tau)$.

Reveal $B_1,\ldots,B_r$ in turn. Use subscripts $<i$ and $B_i$
for the distributions of $Y_{<i}=(Y_1,\ldots,Y_{i-1})$ and $Y_i$,
respectively. By the chain rule~\eqref{eq:chain-rule}, the term for $B_i$ is
\begin{equation}\label{eq:block-contribution}
 A_i:=\E_{y_{<i}\sim\nu_{<i}}\!
 \left[D_{\mathrm{KL}}\bigl(
 \nu_{B_i}(\cdot\mid y_{<i})\Vert
 \mu^\tau_{B_i}(\cdot\mid y_{<i})\bigr)\right].
\end{equation}
Thus $A_1=D_{\mathrm{KL}}(\nu_{B_1}\Vert\mu^\tau_{B_1})$
compares the marginals on $B_1$. Summing over all blocks gives
\begin{equation}\label{eq:block-chain-rule}
 D=\sum_{i=1}^r A_i.
\end{equation}

\par\vspace{-6pt}
\paragraph{Revealing a given block last.}
Now reveal all blocks except $B_i$. Write $Y_{-i}=(Y_j)_{j\ne i}$
for their values and $\nu_{-B_i}$ for their joint distribution
under $\nu$. The last term is
\begin{equation}\label{eq:block-conditional-entropy}
 E_i:=\E_{y_{-i}\sim\nu_{-B_i}}\!
 \left[D_{\mathrm{KL}}\bigl(
 \nu_{B_i}(\cdot\mid y_{-i})\Vert
 \mu^\tau_{B_i}(\cdot\mid y_{-i})\bigr)\right].
\end{equation}
Updating $B_i$ resamples $Y_i$ from $\mu^\tau_{B_i}(\cdot\mid Y_{-i})$
without changing $Y_{-i}$. Hence the last term vanishes while the
earlier terms stay the same. The decrease in $D$ is exactly $E_i$.

\par\vspace{-6pt}
\paragraph{Comparing $A_i$ and $E_i$.}
Recall that our objective is to establish approximate entropy
tensorisation across blocks,
\begin{equation}\label{eq:block-at}
 D\leq C\sum_{i=1}^r E_i.
\end{equation}
On the other hand, the chain rule gives $D=\sum_{i=1}^r A_i$.
Can we therefore obtain~\eqref{eq:block-at} by bounding each
$A_i$ by a constant multiple of $E_i$?

To see where the difficulty lies, let us return to the three
blocks in Figure~\ref{fig:rr-weak}. Notice that both $A_i$ and
$E_i$ measure conditional relative entropy on $B_i$. They differ,
however, in which other blocks have already been revealed. In
computing $A_i$, we reveal only the blocks preceding $B_i$ in
our chosen order. In computing $E_i$, we reveal every block
except $B_i$.

\smallskip
{\centering
\setlength{\tabcolsep}{10pt}
\renewcommand{\arraystretch}{1.12}
\begin{tabular}{@{}l|ccc@{}}
 Blocks already revealed & $B_1$ & $B_2$ & $B_3$ \\ \hline
 When computing $A_i$ & None & $B_1$ & $B_1,B_2$ \\
 When computing $E_i$ & $B_2,B_3$ & $B_1,B_3$ & $B_1,B_2$
\end{tabular}
\par}
\smallskip
Observe that $A_3=E_3$, since both condition on the values of
$B_1$ and $B_2$. For $B_2$, however, we condition only on $B_1$
when computing $A_2$, leaving $B_3$ free. When computing $E_2$,
we additionally condition on $B_3$. If $B_3$ influences $B_2$,
revealing its value may change the conditional distribution of
$B_2$ under $\mu^\tau$. A similar difficulty arises for $B_1$.

\par\vspace{-6pt}
\paragraph{Can we bound $A_i$ by $E_i$ alone?}
If the blocks are independent under $\mu^\tau$, revealing the
remaining blocks leaves the reference distribution of $Y_i$
unchanged. Convexity of relative entropy then gives $A_i\leq E_i$.

For dependent blocks we can have $A_1>0$ even when $E_1=0$.
Suppose that learning $Y_j=b$ changes the distribution of $Y_1$
under $\mu^\tau$ for some $j>1$. Take $\nu=\mu^\tau(\cdot\mid Y_j=b)$.
The marginals on $B_1$ differ, so $A_1>0$. Yet for $i\ne j$,
$Y_{-i}$ includes $Y_j$. Once we know $Y_{-i}$, conditioning
also on $Y_j=b$ adds no information. Thus the two distributions
in~\eqref{eq:block-conditional-entropy} coincide and $E_i=0$.
Only $E_j$ can account for $A_1$.

\par\vspace{-6pt}
\paragraph{The entropy comparison matrix.}
This example suggests that, to bound the contribution $A_i$ of
a block $B_i$ to the chain rule decomposition of $D$, we may need
to account for the decreases in relative entropy from updating
other blocks as well.

We therefore seek non-negative coefficients $\Gamma_{ij}$ such
that, for every admissible $\nu$,
\begin{equation}\label{eq:entropy-comparison}
 A_i\leq\sum_{j=1}^r\Gamma_{ij}E_j,\qquad i\in[r].
\end{equation}
These coefficients form the \emph{entropy comparison matrix} $\Gamma$.
In row $i$, $\Gamma_{ij}$ is the weight assigned to $E_j$ in
our upper bound on $A_i$. For the $\nu$ above, the first row reduces to
$A_1\leq\Gamma_{1j}E_j$. In Section~\ref{sec:which} we will use a
single row to bound the contribution of one exceptional coordinate.

When we add the rows to bound $D$, the weight of $E_j$ is
the sum of column $j$. Thus
\begin{equation}\label{eq:column-sum-comparison}
 D=\sum_i A_i
 \leq\sum_j\Bigl(\sum_i\Gamma_{ij}\Bigr)E_j
 \leq\Bigl(\max_j\sum_i\Gamma_{ij}\Bigr)\sum_j E_j.
\end{equation}
The largest column sum gives a valid $C$ in~\eqref{eq:block-at}.
For independent blocks, $\Gamma=\Id_r$ gives $C=1$.

\par\smallskip
To recover the weights in Section~\ref{sec:our-approach}, suppose
that each column sum $\sum_i\Gamma_{ij}$ is at most $a_j$ for
every feasible $\tau$. Take $\nu=\rho_U(\cdot\mid X_{-U}=\tau)$.
Averaging the first inequality in~\eqref{eq:column-sum-comparison}
over $\tau\sim\rho_{-U}$ gives $D_U\leq\sum_j a_jD_{B_j}$, since
$\tau$ and $Y_{-j}$ together fix all values outside $B_j$.
In Figure~\ref{fig:rr-weak}, $a_2$ bounds
$\Gamma_{12}+\Gamma_{22}+\Gamma_{32}$. The bound within
$B_2=\{4,5\}$ gives $a_2D_{B_2}\leq a_2C_0(e_4+e_5)$.

\par\vspace{-6pt}
\paragraph{When the value of a block matters.}
For colourings and Potts models, one column per block suffices.
In mutual preferences each block is one person. If $j$ chooses $k$,
only $k$ can reciprocate. Taking the worst choice for $j$ in each
row would allow $j$ to choose a different partner in every row.

Instead, group the values of $Y_j$ and give each group $d$ a column.
Write $\ell_{jd}\geq 0$ for its contribution to $E_j$, so that
$E_j=\sum_d\ell_{jd}$ (Section~\ref{sec:local}). We seek the refined comparison
\begin{equation}\label{eq:refined-comparison}
 A_i\leq\sum_{j,d}\Gamma_{i;jd}\ell_{jd}.
\end{equation}
We add the rows for a fixed group $d$ before maximising over the groups of $B_j$. This gives
\[
 D\leq\sum_{j,d}\Bigl(\sum_i\Gamma_{i;jd}\Bigr)\ell_{jd}
 \leq\sum_j\Bigl(\max_d\sum_i\Gamma_{i;jd}\Bigr)E_j.
\]
With one group per block we recover~\eqref{eq:entropy-comparison}.
How can we choose these coefficients using only $\mu^\tau$?
\par\endgroup

\subsection{How revealing one block affects another}
\label{sec:test}
\begingroup
\setlength{\baselineskip}{13.2pt}
\setlength{\parskip}{2pt}
\setlength{\abovedisplayskip}{8pt}
\setlength{\belowdisplayskip}{8pt}
\setlength{\belowdisplayshortskip}{5pt}
\clubpenalty=10000
\widowpenalty=10000

We now turn to the construction of the entropy comparison matrix
$\Gamma$. Recall that $\Gamma_{ij}$ is the coefficient of $E_j$
in our bound on $A_i$. How large should this coefficient be?
Intuitively, this depends on how strongly the values taken by
block $B_j$ influence the distribution of $B_i$. We would
therefore like to construct $\Gamma$ using the conditional
probabilities under $\mu^\tau$ alone, so that our comparison holds
for every admissible distribution $\nu$.

\paragraph{Measuring the influence of one block on another.}
Suppose we have already revealed the blocks in $F\subseteq[r]$
and $i\notin F$. For feasible values $y_F$, write
\[
 \pi_i^F(a)=\mu^\tau(Y_i=a\mid Y_F=y_F).
\]

We wish to understand how this probability changes as we reveal
the remaining blocks. Choose an order in which to reveal the
blocks outside $F\cup\{i\}$. Immediately before revealing $B_j$,
let $J$ consist of $F$ and the blocks already revealed in this
order.

If we learn that $Y_j=b$, the probability of $Y_i=a$ changes from
\[
 \pi_i^J(a)
 \qquad\text{to}\qquad
 \pi_i^J(a\mid Y_j=b).
\]
Notice that the blocks outside $J\cup\{i,j\}$ are still free.
Thus, this change also accounts for dependence transmitted
through these blocks.

For the moment, put
\[
 \Delta_{a;jb}
 =
 \left|\pi_i^J(a\mid Y_j=b)-\pi_i^J(a)\right|.
\]

To measure the effect of revealing $Y_j=b$ on the entire
distribution of $Y_i$, we sum these changes over all possible
values $a$ of $Y_i$. We seek a non-negative matrix $L$, with
one row and one column per block, such that
\[
 \sum_a\Delta_{a;jb}\leq L_{ij}
\]
for every feasible $b$, every $F$ and every feasible sequence of
revealed values.

The entry $L_{ij}$ thus bounds the change in the distribution
of $B_i$ caused by revealing $B_j$. These bounds will also allow
us to account for successive influences. For instance, if our
bound on the discrepancy at $B_i$ involves the discrepancy at
$B_k$, which in turn involves that at $B_j$, the resulting bound
involves the product $L_{ik}L_{kj}$. Summing over the intermediate
block $B_k$ gives $(L^2)_{ij}$. We shall see shortly how these
successive contributions enter $\Gamma$.

For proper colourings and Potts models, it suffices to treat all
possible values of a block together in this manner.

\paragraph{Why distinguish between the possible values of a block?}
Recall from Section~\ref{sec:matrix-motivation} that we are
ultimately interested in bounding the column sums of $\Gamma$.
In constructing $L$ above, we allow ourselves to choose the value
of $B_j$ that has the largest effect on $B_i$, separately for
each $i$. However, different values of $B_j$ may have their
largest effects on different blocks.

Consider, for instance, mutual preferences, where each block
consists of a single person. Suppose that person $j$ can choose
any of $n-1$ other people or abstain. If $j$ chooses $k$, only
$k$ can form a rewarded pair with $j$. Maximising the direct
effect of $j$'s choice separately for each of the other $n-1$
people would allow $j$ to choose each of them in turn. Adding
these bounds could therefore considerably overestimate the total
influence of any one choice by $j$.

We would like to keep the choice of $j$ fixed while summing its
effects on the other people, and only then maximise over its
possible choices.

To this end, we partition the possible values of each $Y_j$ into
groups, which we call \emph{cells}. As discussed at the end of
Section~\ref{sec:matrix-motivation}, we can now give each cell
its own column in the entropy comparison matrix. The resulting
weight of $B_j$ is bounded by
\[
 \max_d\sum_i\Gamma_{i;jd},
\]
where $d$ ranges over the cells of $B_j$.

For proper colourings, we use a single cell containing all
feasible colour assignments to a block. For mutual preferences,
we use a separate cell for each possible choice of a person,
including abstention.

\paragraph{Which cells can still transmit influence?}
As we reveal more blocks, some of the possible values of a free
block may cease to have any effect on the distribution of the
other free blocks.

Consider mutual preferences again. Suppose that $j$ and $k$ are
both free. Learning that $j$ chooses $k$ may increase the
probability that $k$ chooses $j$. Now suppose that we have
already revealed $k$'s choice. Person $j$ can still choose $k$.
Indeed, if $k$ has chosen $j$, this option may have become
considerably more likely. However, whether $j$ chooses $k$ or
abstains makes no difference to the conditional distribution of
the remaining free people.

We must therefore still account for the probability of $j$
choosing $k$ when bounding the relative entropy at $j$. We no
longer need to account for the transmission of influence from
this choice to other free people.

This motivates the following distinction. For each revealed set
$F$, we mark some cells of each free block as \emph{active} and
combine the remaining values into one \emph{residual group}.
The choice of active cells may depend on which blocks we have
revealed, but must be independent of their values.

For mutual preferences, the cell corresponding to $j$ choosing
$k$ is active precisely when both $j$ and $k$ are still free.
Abstention is always inactive. For proper colourings, the single
cell of each free block remains active throughout.

Let $\mathcal I$ contain the pairs $c=(i,Q)$ for which cell $Q$
of $B_i$ is active for at least one $F$.

\paragraph{Measuring changes relative to a baseline.}
In our initial discussion, we measured the change in the
probability of $Y_i=a$ relative to its value immediately before
revealing $B_j$. In the mutual preferences example, however, it
was useful to compare the effect of each choice of $j$ with that
of abstention.

We therefore allow a more general choice of baseline. Before
seeing $Y_j$, choose a number $c_{ja}$ using only information
already revealed. For each $b$ with $\pi_j^J(b)>0$, put
\[
 \Delta_{a;jb}
 :=
 \left|\pi_i^J(a\mid Y_j=b)-c_{ja}\right|.
\]
Taking $c_{ja}=\pi_i^J(a)$ recovers our earlier definition.
For mutual preferences, we take
\[
 c_{ja}=\pi_i^J(a\mid Y_j=0),
\]
where $0$ denotes abstention.

For every feasible $b$ belonging to a cell of $B_j$ that is
inactive at $J$, we require $\Delta_{a;jb}=0$. This is the
condition that allows us to exclude inactive cells when
accounting for the transmission of influence.

Set $\Delta_{a;jb}=0$ when $\pi_j^J(b)=0$. If $\pi_i^F(a)=0$,
choose $c_{ja}=0$ so that all differences for $a$ vanish.

We also allow a separate reveal order for each active cell of
$B_i$ and one common order for its residual group. The order may
depend on $i$, the group and $F$, but must be independent of the
revealed values.

\paragraph{Two bounds on these changes.}
We first ask how much the probability of a particular value $a$
of $B_i$ can change as we reveal the other blocks. At each step,
we average over the possible values of the block being revealed
and then sum over the steps. Choose $w\geq0$ such that, for every
feasible sequence of revealed values,
\begin{equation}\label{rowtest}
 \sum_{j,b}\pi_j^J(b)\Delta_{a;jb}
 \leq w\,\pi_i^F(a).
\end{equation}
Here $J$ changes with $j$. Thus, we bound the cumulative changes
relative to the probability of $a$ at the start of the reveal
order.

We next ask how much revealing a particular value $b$ of $B_j$
can change the distribution of $B_i$. As before, we keep $b$
fixed and sum over the possible values $a$ of $B_i$. We now
distinguish between the changes in the probabilities of its
active cells and those of its residual group.

Let $L$ be a non-negative matrix indexed by $\mathcal I$ in both
dimensions. Let $H$ have non-negative entries, one row per block
and one column per index in $\mathcal I$. For every cell
$d=(j,Q')$ active at $J$ and every $b\in Q'$, require
\begin{equation}\label{coltest}
 \begin{aligned}
  \sum_{a\in Q}\Delta_{a;jb}
  &\leq L_{cd}
  &&\bigl(c=(i,Q)\text{ active at }F\bigr),\\
  \sum_{a\,\mathrm{residual}}\Delta_{a;jb}
  &\leq H_{id}.
 \end{aligned}
\end{equation}
Each sum uses its own group's order and the same $b$ throughout.
The entries of $L$ and $H$ must work for all $F$ and all feasible
revealed values.

Why do we keep these two bounds separate? Both active and
residual values contribute to the relative entropy at $B_i$.
However, only discrepancies associated with active cells need
to be carried forward when bounding successive influences on
other blocks.

\paragraph{Constructing the comparison matrix.}
We need one further bound to translate these changes in
conditional probabilities into a bound on relative entropy. Let
\[
 P_i(y,a)=\mu^\tau(Y_i=a\mid Y_{-i}=y_{-i}).
\]
We require
\[
 P_i(y,a)\leq K\pi_i^F(a)
\]
for every feasible $y_{-i}$ extending $y_F$. Thus, revealing all
the remaining blocks can increase the probability of any value
$a$ by a factor of at most $K$.

We can now construct $\Gamma$. Let $(J_0)_{ic}$ be $1$ if cell
$c$ belongs to $B_i$ and $0$ otherwise. Multiplying $L$ by $J_0$
on the left adds the rows corresponding to cells of the same
block. Adding $H$ then accounts for the residual group.

Choose $s>0$ and set
\begin{equation}\label{matrix}
 \begin{gathered}
  c_0=2+16w,\qquad T=c_0L,\\
  U_0=c_0(J_0L+H),\qquad
  \Lambda(s,K)=\frac{(1+s)(1+2s)}sK^s.
 \end{gathered}
\end{equation}

The matrix $T$ controls the transmission of discrepancies between
active cells. The matrix $U_0$ bounds their effect on the entire
distribution of each block, including its residual group.

To account for successive influences, we require the spectral
radius of $2T$ to be less than $1$. We can then sum the
resulting series,
\[
 U_0(\Id-2T)^{-1}
 =U_0+U_0(2T)+U_0(2T)^2+\cdots.
\]
Each successive term accounts for one additional step through
active cells before we bound the effect on the entire block.

We define
\begin{equation}\label{Gformula}
 \Gamma_{i;jd}
 =
 (1+1/s)\1_{\{i=j\}}
 +
 2\Lambda(s,K)
 \left[U_0(\Id-2T)^{-1}\right]_{id}.
\end{equation}

The first term accounts for the relative entropy removed by
updating $B_i$ itself. The second accounts for the dependence
between blocks, including its transmission through other blocks.

For $B_j$, we include one column for each $d=(j,Q')\in\mathcal I$
and one extra column for all values that are never active.
In this extra column, called the \emph{dummy column}, the second
term is zero. A cell active for some $F$ retains its own column
even when it is inactive at another step.

Returning to the simpler setting of proper colourings, we have
one active cell per block and no residual values. Consequently,
\[
 J_0=\Id,\qquad H=0,\qquad T=U_0=c_0L.
\]
Thus, in this case, the construction reduces to a comparison
involving a single matrix of influences between blocks.

Proposition~\ref{localbound} proves the refined entropy
comparison~\eqref{eq:refined-comparison} with this $\Gamma$.
Any entrywise upper bound on $\Gamma$ also suffices.
The parameters may vary with the collection of blocks.
In particular, $K$ may grow with $n$ if the resulting column
bounds remain small enough.
\par\endgroup

\subsection{Choosing the blocks for comparison}
\label{sec:which}

We now return to the random choice of $U$. Fix an initial feasible
pinning $\tau$ and let $V'$ be the coordinates it leaves free.
Choose $U\subseteq V'$ independently of the configuration and
of the distribution $\nu$ being compared with $\mu^\tau$.
Pin the coordinates in $V'\setminus U$.

For each $U$, partition the free coordinates in $U$ into a
regular set $T_0$ and an exceptional set $B_0$. Partition $T_0$
further into regular blocks of size at most $m$. Both partitions
must be determined by $\mu^\tau$ and $U$ alone. We apply
Section~\ref{sec:test} to two types of collections, fixing all
coordinates outside the collection in each case.
\begin{enumerate}
 \item \emph{Regular blocks.} Pin all exceptional coordinates.
 The matrix $\Gamma^0$ for the regular blocks bounds the decrease
 in relative entropy when we update $T_0$ jointly.
 \item \emph{One exceptional coordinate at a time.} For each
 $i\in B_0$, leave $i$ free along with $T_0$ and pin all other
 exceptional coordinates. Add the singleton block $\{i\}$ to
 the regular blocks. We use just the row of $\Gamma^i$ for
 $\{i\}$ to bound the contribution of $i$ after the update.
\end{enumerate}

\paragraph{Within each block.}
For a regular block of size at least $2$, fix the coordinates
outside it. After every further feasible pinning inside the block,
require that each full conditional probability at a free coordinate
is at most $K_0$ times its marginal probability, and that any two
distinct free coordinates have maximal correlation at most $r_0<1$.
Here a full conditional probability conditions on all other free
coordinates. Maximal correlation is the largest absolute correlation
between functions of the two coordinates with positive variances.
We take it to be $0$ if either coordinate is constant.
By Section~\ref{small}, the tensorisation constant within a block
is at most $C_0=m\bigl(2+K_0^2(2/(1-r_0))^{m-1}\bigr)$.
If every block is a singleton, take $C_0=1$.

\paragraph{The two coefficients of $e_j$.}
Recall the joint update of the regular coordinates in
Section~\ref{sec:our-approach}. Here $T_0$ is the set of regular
coordinates and $B_0$ the set of exceptional ones. Write $e_i$ and
$e_i'$ for the single-coordinate conditional relative entropies
before and after the update, respectively. We now write $g_j(U)$
for the regular weight $w_j^{\mathrm{reg}}(U)$. The two bounds we
need are
\[
    D_{T_0}\leq\sum_{j\in U}g_j(U)e_j,\qquad
    \sum_{i\in B_0}e_i'\leq\sum_{j\in U}b_j(U)e_j.
\]
The first bounds the relative entropy removed by the update.
For the second, we bound each $e_i'$ separately and then sum over
$i\in B_0$. Thus $b_j(U)$ collects the coefficients of the original
$e_j$ in all these bounds, even when $j$ is regular.

For $j\in U$, let $D(j)$ be its regular block or $\{j\}$ if $j$
is exceptional. The supremum is over feasible values $x$ outside
the collection, and the maximum is over all columns $d$ for $D(j)$,
including the dummy column. We define
\begin{align}
 g_j(U)&:=C_0\1_{\{j\in T_0\}}\sup_x\max_d
           \sum_{C\text{ regular}}\Gamma^0_{C;D(j)d},\label{good}\\
 b_j(U)&:=C_0\sum_{\substack{i\in B_0\\j\in T_0\cup\{i\}}}
           \sup_x\max_d\Gamma^i_{\{i\};D(j)d}.\label{bad}
\end{align}
Both coefficients vanish outside $U$. For regular $j$, the weight
$g_j(U)$ in~\eqref{good} is $C_0$ times the largest column sum for
its block. For exceptional $j$, we have $g_j(U)=0$, and only the
term $i=j$ appears in~\eqref{bad} because every other comparison
pins $j$. We interpret absent entries as zero.

\subsection{Statement of the general criterion}\label{sec:statement}

\begin{theorem}[Random restrictions and conditional influences]\label{master}
Let $\mu$ be a distribution on a product of $n$ finite sets.
After every feasible pinning $\tau$, including the empty pinning,
let $V'$ be the set of free coordinates. Suppose we can choose
$U\subseteq V'$ as in Section~\ref{sec:which} so that the following
conditions hold with common constants $0<\theta\leq1$,
$B_*<\infty$ and $0\leq\gamma<1$.
\begin{enumerate}
 \item \emph{Block factorisation.}
 For every distribution $\nu$ on the free coordinates with
 $\operatorname{supp}(\nu)\subseteq\operatorname{supp}(\mu^\tau)$,
 write $D=D_{\mathrm{KL}}(\nu\Vert\mu^\tau)$ and $-U=V'\setminus U$.
 As in Definition~\ref{def:rr-conditional-kl}, require
 \begin{equation}\label{retainhyp}
 D_U:=\E_{x_{-U}\sim\nu_{-U}}\!
 \left[D_{\mathrm{KL}}\bigl(
 \nu_U(\cdot\mid x_{-U})\Vert
 \mu^\tau_U(\cdot\mid x_{-U})\bigr)\right],
 \qquad \E_U[D_U]\geq\theta D.
 \end{equation}
 \item \emph{Bounds on conditional influences.}
 The tests in Sections~\ref{sec:test} and~\ref{sec:which} hold
 and, for every $j\in V'$,
 \begin{equation}\label{columnbudget}
 \E_U[g_j(U)]\leq B_*,
 \qquad \E_U[b_j(U)]\leq\gamma\theta.
 \end{equation}
\end{enumerate}
Then approximate entropy tensorisation~\eqref{eq:et} holds after every feasible
pinning. For every such $\nu$, with $e_i=D_{\{i\}}$,
\[
 \boxed{D\leq C\sum_{i\in V'}e_i,\qquad
 C=\max\left\{1,\frac{B_*}{(1-\gamma)\theta}\right\}.}
\]
Suppose also that, after every feasible pinning, each full
conditional probability at a free coordinate is at most $K_*$
times its marginal probability, with $\log K_*\leq c n^d$ for
fixed $c,d\geq0$. Then, from any feasible initial configuration,
\GL mixes to $\mu$ within total variation distance $\varepsilon$
in
\[
 t_{\mathrm{mix}}(\varepsilon)
 =O_{C,c,d}\bigl(n\log(n/\varepsilon)\bigr)
 \qquad(0<\varepsilon\leq1/2)
\]
updates, each resampling one uniformly chosen coordinate.
For a pinned distribution the same bound holds with the number
of free coordinates in place of $n$ if the growth condition
holds with that number.
\end{theorem}

\paragraph{Applying Theorem~\ref{master}.}
In all four applications, we include each coordinate of $V'$
in $U$ independently with probability $p\in(0,1)$.
Uniform entropic independence~\eqref{eq:ei} gives
$\theta=p^A$ by Section~\ref{retained}. We take $\gamma=1/2$,
so $C=\max\{1,2B_*p^{-A}\}$. The theorem also allows dependent
choices of the coordinates in $U$ whenever both conditions hold.

The bounds on expected weights~\eqref{columnbudget} apply to each coordinate
separately. They allow many exceptional coordinates, provided
their total expected contribution to each $b_j$ is small enough.
When every block is a singleton and there are no exceptions,
$b_j(U)=0$ and a uniform bound on the column sums of $\Gamma$
suffices for the bounds on expected weights~\eqref{columnbudget}.

\subsection{Proof of the local comparison}\label{sec:local}
Fix a collection of blocks as in Section~\ref{sec:test}.
We keep the notation of Section~\ref{sec:matrix-motivation}.
Under the feasible pinning $\tau$, the reference distribution is
$\mu^\tau$. Let $\nu$ be any distribution with
$\operatorname{supp}(\nu)\subseteq\operatorname{supp}(\mu^\tau)$.
Here $i$ indexes a block $B_i$ and $Y_i=X_{B_i}$. Define
\[
 \dd(u,v)=u\log(u/v)-u+v,\qquad h(u,v)=(\sqrt u-\sqrt v)^2.
\]
Use continuity at $u=0$ and set $\dd(u,0)=+\infty$ for $u>0$ and $\dd(0,0)=0$. The sum of $\dd$ over all possible values is relative entropy. Also $h\le\dd$, by $z\log z-z+1\ge0$ applied at $z=\sqrt{u/v}$. Denote the expected conditional relative entropy of block $B_i$ by $E_i$, with contributions
\[
 e_{ia}=\E_\nu\dd(\nu_{B_i}(a\mid Y_{-i}),P_i(Y,a)),\qquad E_i=\sum_a e_{ia}.
\]
Fix $F\subseteq[r]\setminus\{i\}$ and let $\nu_F$ denote the distribution of $Y_F$ under $\nu$. For each $y_F$ with $\nu_F(y_F)>0$,
write $\nu^F$ for the distribution under $\nu$ given $Y_F=y_F$ and
$\nu_i^F(a)$ for the conditional probability of $Y_i=a$. As in Section~\ref{sec:test},
$\pi_i^F(a)$ is the corresponding probability under $\mu^\tau$ given the same $y_F$.
After resampling $B_i$ with the other blocks fixed, the conditional
marginal at $B_i$ is $q_i^F(a)=\E_{\nu^F}P_i(Y,a)$. Joint convexity gives
\begin{equation}\label{dp}
 \E_{\nu_F}\dd(\nu_i^F(a),q_i^F(a))\le e_{ia}.
\end{equation}
\begin{lemma}[A scalar comparison]\label{lem:scalar}
For $s>0$, $K\ge1$, and $q\le Kv$ we have
\begin{equation}\label{scalar}
 \dd(u,v)\le(1+1/s)\dd(u,q)+\Lambda(s,K)h(q,v),
 \qquad \Lambda(s,K)=\frac{(1+s)(1+2s)}s K^s.
\end{equation}
\end{lemma}
\begin{proof}
The inequality $u z\le\dd(u,q)+q(\exp z-1)$ follows by maximising over $u$. Use $z=s\log(q/v)$ and expand the terms. The remainder after $(1+1/s)\dd(u,q)$ is at most
\[
 \frac{v}{s}\left[y^{2+2s}-1-(1+s)(y^2-1)\right],\qquad y=\sqrt{q/v}.
\]
The bracket and its first derivative vanish at one. On $[0,\sqrt K]$ its second derivative is at most $2(1+s)(1+2s)K^s$. Taylor's formula gives the result. The zero cases follow by limits or directly.
\end{proof}

\paragraph{Tracking the error in a group of values.}
For each active index $c=(i,Q)$ put
\[
 m_c=\max_{F:\,c\ {\rm active}}\E_{\nu_F}
 \sum_{a\in Q}h(\nu_i^F(a),\pi_i^F(a)),
 \qquad \ell_c=\sum_{a\in Q} e_{ia}.
\]
The maximum is over sets, after averaging their values. Also put $r_{ia}(F)=\E_{\nu_F}h(q_i^F(a),\pi_i^F(a))$.

\begin{lemma}[Conditional probability comparison]\label{lem:response}
For each $F$ we have
\begin{equation}\label{transfer}
 \sum_{a\in Q}r_{ia}(F)\le (Tm)_c \quad(c\text{ active at }F),
 \qquad \sum_a r_{ia}(F)\le (U_0m)_i.
\end{equation}
\end{lemma}
\begin{proof}
Fix the values of $Y_F$. Reveal the other blocks in the order
chosen for the group containing $a$. Under $\mu^\tau$, the
conditional probability of $Y_i=a$ starts at $\pi_i^F(a)$ and
ends at $P_i(Y,a)$. Sum the successive changes and average
under $\nu^F$. Since $\sum_b(\nu_j^J(b)-\pi_j^J(b))=0$, we can
subtract $c_{ja}$ at each step to obtain
\[
 q_i^F(a)-\pi_i^F(a)=
 \sum_{j,b}\E_{\nu^F}
 \left[(\nu_j^J(b)-\pi_j^J(b))
       (\pi_i^J(a\mid Y_j=b)-c_{ja})\right].
\]
Let $d_a$ be the absolute value of this difference and set
\[
 W_a=\sum_{j,b}\E_{\nu^F}
   \big[\Delta_{a;jb}\,h(\nu_j^J(b),\pi_j^J(b))\big].
\]
Combining $|u-v|\le2\sqrt{v h(u,v)}+h(u,v)$ with the row bound~\eqref{rowtest}
and applying Cauchy--Schwarz over the inputs and prefixes gives
\[
 d_a\le 2\sqrt{w\pi_i^F(a)W_a}+W_a .
\]
For $\pi_i^F(a)>0$ the squared difference of the two square roots is at most $\min(d_a,d_a^2/\pi_i^F(a))$. Use the first bound for $d_a\le2W_a$, and otherwise use $d_a\le4\sqrt{w\pi_i^F(a)W_a}$ in the second. The result is at most $c_0W_a$. When $\pi_i^F(a)=0$, both probabilities vanish.

Sum $W_a$ over the group before maximising anything. The input probabilities at a given step are the same throughout this sum. By the column bounds~\eqref{coltest}, the sum of the absolute changes at a given $b$ is bounded by the entry of $L$ or $H$ for its input cell. We can therefore sum the input discrepancies over that cell. For each $j$ the set $J$ is fixed by the indices. After averaging over $Y_F$ the resulting expected sum of input discrepancies is at most $m_d$. This proves both bounds, including the residual group. The same argument holds if the telescope stops at a prefix length fixed independently of the values, with the final probability replaced by the reference conditional marginal at the stopping set and the sum restricted to the preceding inputs.
\end{proof}

\begin{proposition}\label{localbound}
Write $\ell_{jd}$ for the cell costs $\ell_c$ at $j$, assigning to the dummy index the sum of costs of values that never belong to an active cell. Then $\sum_d \ell_{jd}=E_j$. For any predetermined $F$ excluding block $i$,
\[
 \E_{\nu_F}\KL{\nu_i^F}{\pi_i^F}\le\sum_{j,d}\Gamma_{i;jd} \ell_{jd} .
\]
In particular $\KL{\nu}{\mu^\tau}\le\sum_j(\max_d\sum_i \Gamma_{i;jd})E_j$.
\end{proposition}
\begin{proof}
Insert $\sqrt{q_i^F(a)}$ between the two square roots in $m_c$. Bound the squared difference by twice the sum of the resulting squares. By $h\le\dd$, the convexity bound~\eqref{dp} and the conditional probability comparison~\eqref{transfer},
\[
 m\le2\ell+2Tm,\qquad m\le2(\Id-2T)^{-1}\ell
\]
entrywise, since the inverse is a convergent series of non-negative matrices. Apply the scalar comparison~\eqref{scalar} to each $(\nu_i^F(a),q_i^F(a),\pi_i^F(a))$ and average. The first term costs at most $(1+1/s)E_i$, the remainder at most $\Lambda(s,K)(U_0m)_i$. The sum of the $\ell_c$ for one input block is at most $E_j$, giving the formula for $\Gamma$~\eqref{Gformula}. The joint bound follows by the chain rule~\eqref{eq:chain-rule} in any fixed order.
\end{proof}

\paragraph{A refinement used for sharp constants.}
When applying the chain rule~\eqref{eq:chain-rule} in a random order, let $F_i$ be the indices of the blocks revealed before $B_i$ and allow $s_{ia},K_{ia}$ in the scalar comparison~\eqref{scalar} to depend on the indices $i,a,F_i$ only. The same proof before summing over the values of $Y_i$ gives
\begin{equation}\label{mainbound}
 \KL{\nu}{\mu^\tau}\le \sum_{i,a}(1+\E_{\rm ord}[1/s_{ia}])e_{ia}
 +\E_{\rm ord}\sum_{i,a}\Lambda(s_{ia},K_{ia})r_{ia}(F_i).
\end{equation}

\subsection{Proof of the general criterion}\label{sec:global}

We first bound the tensorisation constant within a regular block
and prove the block factorisation bound of Lemma~\ref{lem:rr-retention-intro}.
We then use the local comparison to prove Theorem~\ref{master}.

\subsubsection{A uniform estimate on a fixed number of coordinates}\label{small}
Fix the coordinates outside a regular block of size at least $2$.
Let $\tau$ be any feasible pinning that fixes these values and
possibly some coordinates inside the block. Write $\mu^\tau$
for the distribution on the free coordinates and let $\nu$ be
any distribution supported on $\operatorname{supp}(\mu^\tau)$.
In this estimate we write $r,K$ for $r_0,K_0$. The argument
applies to any distribution satisfying these two bounds under
all further feasible pinnings.

\paragraph{Variance and connectivity.}
If $k\geq1$ coordinates are free, we first prove
\begin{equation}\label{smallgap}
 \Var_{\mu^\tau} f\le B_k\sum_i\E_{\mu^\tau}\Var_{\mu^\tau}(f\mid X_{-i}),
 \qquad B_k=\left(\frac{2}{1-r}\right)^{k-1}.
\end{equation}
This is immediate for $k=1$. Take $f$ centred. For any two distinct free coordinates $i,j$, let $F_i=\E_{\mu^\tau}[f\mid X_i]$ and define $F_j$ similarly. With $H=\E_{\mu^\tau} F_i^2+\E_{\mu^\tau} F_j^2$, the bound on maximal correlation gives
\[
 H=\E_{\mu^\tau}[f(F_i+F_j)]\le \sqrt{\Var_{\mu^\tau}(f)\,(1+r)H}.
\]
Thus $(1-r)\Var_{\mu^\tau} f\le \E_{\mu^\tau}\Var_{\mu^\tau}(f\mid X_i)+\E_{\mu^\tau}\Var_{\mu^\tau}(f\mid X_j)$. Apply induction under the two pinnings and average. Each local variance is counted at most twice. This proves the variance bound~\eqref{smallgap}. Thus any two feasible configurations under $\mu^\tau$ can be joined by changing one coordinate at a time. Otherwise the indicator of a connected component would have positive variance and all its conditional variances would vanish.

\paragraph{From variance to a finite entropy constant.}
Put $f=\nu/\mu^\tau$ on the support. By Cauchy--Schwarz applied to $(\sqrt f-1)(\sqrt f+1)$,
\[
 \|\nu-\mu^\tau\|_{\TV}^2\le 1-(\E_{\mu^\tau}\sqrt f)^2=\Var_{\mu^\tau}\sqrt f\le B_k\sum_i e_i .
\]
For the last inequality apply the variance bound~\eqref{smallgap} to $\sqrt f$. The expected local variance is at most the local cost, since for two probability vectors $u,v$,
$1-(\sum_z\sqrt{u(z)v(z)})^2\le\KL{u}{v}$ by Jensen and $1-t\le-\log t$. For fixed $x_{-i}$, the corresponding factor in the variance bound is $\nu_{-i}(x_{-i})/\mu^\tau_{-i}(x_{-i})$.

Write $q_i=(\nu P_i)_i$ for the marginal after updating coordinate $i$. Data processing gives $\KL{\nu_i}{q_i}\le\KL{\nu}{\nu P_i}=e_i$. Testing the entropy variational inequality for $\nu_i,q_i$ at $\log(q_i/\mu^\tau_i)$ gives
\[
 M_i\le 2e_i+\log\sum_z q_i(z)^2/\mu^\tau_i(z)
 \le 2e_i+\sum_z (q_i(z)-\mu^\tau_i(z))^2/\mu^\tau_i(z).
\]
Ratios are taken on the appropriate supports. By the conditional probability bound,
$|q_i(z)-\mu^\tau_i(z)|\le K\mu^\tau_i(z)\|\nu-\mu^\tau\|_{\TV}$.
Thus $M_i\le (2+K^2 B_k)\sum_j e_j$. Reveal the coordinates in a fixed order and apply this estimate conditional on each prefix. Each remaining conditional cost averages back to the original one. The chain rule~\eqref{eq:chain-rule} therefore gives, for any $k\le m$,
\begin{equation}\label{smallat}
 D\le C_m\sum_i e_i,\qquad C_m=m(2+K^2 B_m).
\end{equation}
This is finite for every $m$, but grows with $m$. The induction below uses it only on blocks of fixed size.

\subsubsection{Relative entropy retained on the free coordinates}\label{retained}
\begin{proof}[Proof of Lemma~\ref{lem:rr-retention-intro}]
Assume uniform entropic independence~\eqref{eq:ei} with constant $A\geq 1$.
Fix a feasible pinning $\tau$ and let $V'$ be the set of coordinates
it leaves free. Write $N=|V'|$. For any distribution $\nu$ with
$\operatorname{supp}(\nu)\subseteq\operatorname{supp}(\mu^\tau)$,
define $D$ and $D_U$ as in the block factorisation condition~\eqref{retainhyp}.
Include each coordinate of $V'$ in $U$ independently with probability $p$.
We will show that $\E_U[D_U]\geq p^A D$.

If $p=1$, then $D_U=D$. If $A\geq N$, the event $U=V'$ alone gives
$\E_U[D_U]\geq p^N D\geq p^A D$. We may therefore assume that
$0<p<1$ and $A<N$.

We first fix the number of additional pinnings and then average over it.
For $0\leq f\leq N$, let $R_f$ be the average of $D_B$ over all subsets
$B\subseteq V'$ of size $f$. Initially $R_N=D$.

\paragraph{Pinning one coordinate.}
Fix $B\subseteq V'$ with $|B|=f\geq 1$. By the chain
rule~\eqref{eq:chain-rule}, for each $i\in B$ the difference
$D_B-D_{B\setminus\{i\}}$ is the marginal relative entropy at $i$
given $X_{-B}$, averaged over $X_{-B}\sim\nu_{-B}$.
Applying entropic independence~\eqref{eq:ei} under each such pinning and averaging gives
\[
    \sum_{i\in B}\bigl(D_B-D_{B\setminus\{i\}}\bigr)\leq A D_B.
\]
Choose $B$ uniformly among the sets of size $f$ and then choose $i$
uniformly from $B$. By symmetry, $B\setminus\{i\}$ is uniform among
the sets of size $f-1$. Dividing by $f$ and averaging over $B$ gives
\[
    R_f-R_{f-1}\leq\frac{A}{f}R_f,
    \qquad\text{so}\qquad
    R_{f-1}\geq\left(1-\frac{A}{f}\right)R_f.
\]

\paragraph{Pinning $k$ coordinates.}
After $j$ additional pinnings, $f=N-j$ coordinates remain free.
Write $b=N-A$. The factor for the next pinning is
$(b-j)/(N-j)$, which is positive precisely when $j<b$.
Thus the first $m=\lceil b\rceil$ factors are positive.
For $0\leq k\leq m$, iterating the bound $k$ times gives
\[
    R_{N-k}\geq D\prod_{j=0}^{k-1}\frac{b-j}{N-j}
    =D\,\frac{\binom{b}{k}}{\binom{N}{k}}.
\]
Here $\binom{b}{k}=b(b-1)\cdots(b-k+1)/k!$ even when $b$ is not
an integer, and $\binom{b}{0}=1$.

\paragraph{Averaging over the number of pinnings.}
Let $K=N-|U|$ be the number of additional pinnings.
Then $K\sim\operatorname{Bin}(N,1-p)$. Given $K=k$, the free block
$U$ is uniform among the sets of size $N-k$. We discard the
nonnegative terms with $k>m$ and apply the preceding bound to the
remaining terms. The factor $\binom{N}{k}$ cancels, giving
\[
\begin{aligned}
    \E_U[D_U]
    &=\sum_{k=0}^N\binom Nk(1-p)^k p^{N-k} R_{N-k}\\
    &\geq p^N D\sum_{k=0}^m\binom bk
             \left(\frac{1-p}{p}\right)^k.
\end{aligned}
\]

Set $x=(1-p)/p$. If $b$ is an integer, the last sum equals
$(1+x)^b$ by the binomial theorem. Otherwise, Taylor's theorem
applied to $t\mapsto(1+t)^b$ at zero gives, for some $\xi\in(0,x)$,
\[
    (1+x)^b-\sum_{k=0}^m\binom bk x^k
    =\binom{b}{m+1}(1+\xi)^{b-m-1}x^{m+1}<0.
\]
Indeed, $m-1<b<m$, so $b-m$ is the only negative factor in the
numerator of $\binom{b}{m+1}$. Thus in both cases the sum is at
least $(1+x)^b$. Since $1+x=1/p$, we conclude that
\begin{equation}\label{potts:retain}
    \E_U[D_U]\geq p^N(1+x)^b D=p^{N-b}D=p^A D.
\end{equation}
Thus the block factorisation condition~\eqref{retainhyp} holds with $\theta=p^A$.
\end{proof}
We return to the general selection rule in Theorem~\ref{master} for the rest of the proof.

\subsubsection{Bounding the contribution of exceptional coordinates}\label{sec:exceptional}

Fix $C=\max\{1,B_*/((1-\gamma)\theta)\}$. We prove approximate entropy tensorisation~\eqref{eq:et} by induction
on the number of free coordinates. The claim is immediate if none are free.
Fix a feasible pinning $\tau$ with a nonempty set $S$ of free coordinates.
For any distribution $\nu$ with
$\operatorname{supp}(\nu)\subseteq\operatorname{supp}(\mu^\tau)$, put
\[
 F(\nu)=\KL{\nu}{\mu^\tau}-C\sum_{j\in S}e_j(\nu).
\]
We want to show $F(\nu)\le0$. When $U\subsetneq S$, pinning
the coordinates in $S\setminus U$ lets us apply the induction hypothesis.
When $U=S$, we will apply the same estimate twice.

\paragraph{Resampling the regular coordinates.}
Given $U$, put $T=T_0(U)$. Keep the values outside $T$ fixed and
resample $X_T$ from its conditional distribution under $\mu^\tau$.
The resulting distribution
\[
 L_U\nu=\nu_{S\setminus T}\,\mu^\tau_{T\mid S\setminus T}
 \qquad\text{satisfies}\qquad L_U(L_U\nu)=L_U\nu.
\]
Write $D_A(\nu)$ as in the block factorisation condition~\eqref{retainhyp}. Resampling $X_T$ preserves
the joint distribution of all coordinates outside $T$, including the
exceptional coordinates. By the chain rule~\eqref{eq:chain-rule},
$D_U(\nu)=D_T(\nu)+D_U(L_U\nu)$. For $j\in T$ we have
$e_j(L_U\nu)=0$. For $i\in U\setminus T$, the same identity on
$T\cup\{i\}$ gives
\[
 e_i(L_U\nu)\le D_{T\cup\{i\}}(L_U\nu)
 =D_{T\cup\{i\}}(\nu)-D_T(\nu).
\]
This difference is the expected marginal divergence at $i$ after fixing
the coordinates outside $T\cup\{i\}$.

Apply Proposition~\ref{localbound} to the regular blocks for $D_T(\nu)$,
and use its row for $\{i\}$ in each enlarged collection for the differences
above. In the regular estimate sum the output rows before maximising over
input cells. Apply the tensorisation bound for small blocks~\eqref{smallat} within each non-singleton block and
average over the values outside the collection under $\nu$. By the definitions of the weights $g_j(U)$ and $b_j(U)$ in~\eqref{good} and~\eqref{bad},
\[
 D_T(\nu)\le\sum_{j\in S}g_j(U)e_j(\nu),\qquad
 \sum_{i\in U}e_i(L_U\nu)\le\sum_{j\in S}b_j(U)e_j(\nu).
\]

\paragraph{Closing the induction.}
For $U\subsetneq S$, apply induction to $L_U\nu$ conditional on the
values outside $U$ and average over those values. This gives
$D_U(L_U\nu)\le C\sum_{i\in U}e_i(L_U\nu)$.
For $U=S$ the difference between the two sides is exactly $F(L_S\nu)$.
Write $q=\Pr(U=S)$. Block factorisation~\eqref{retainhyp} and the bounds
on expected weights~\eqref{columnbudget} give
\[
 \theta\KL{\nu}{\mu^\tau}\le\E_U D_U(\nu)
 \le (B_*+C\gamma\theta)\sum_{j\in S}e_j(\nu)+qF(L_S\nu).
\]
Since $B_*+C\gamma\theta\le C\theta$, we have
$\theta F(\nu)\le qF(L_S\nu)$, with the right side taken as zero if $q=0$.

Suppose $q>0$ and put $\nu'=L_S\nu$. If every coordinate is regular when $U=S$,
then $\nu'=\mu^\tau$ and $F(\nu')=0$. Otherwise fix an exceptional coordinate $i$.
Its diagonal entry in the formula for $\Gamma$~\eqref{Gformula} gives $b_i(S)\ge1$, so
$q\le\E_U b_i(U)\le\gamma\theta<\theta$.
Applying the estimate again, now to $\nu'$, gives
\[
 \theta F(\nu')\le qF(L_S\nu')=qF(\nu').
\]
Thus $F(\nu')\le0$ in either case, and hence $F(\nu)\le0$ as required.

\subsubsection{Mixing after every coordinate has been updated}\label{sec:mixing}
Write $K=K_*$ for the bound on the increase in conditional
probabilities in Theorem~\ref{master}. Suppose approximate entropy tensorisation~\eqref{eq:et} holds
with constant $C\ge1$ on $k\ge1$ free coordinates.
For $P=k^{-1}\sum_i P_i$, convexity and the chain rule~\eqref{eq:chain-rule} give
\[
 \KL{\nu P}{\mu^\tau}\le D-k^{-1}\sum_i e_i\le(1-1/(Ck))D.
\]
Start from any feasible configuration and run \GL for
$\lceil k\log(2k/\varepsilon)\rceil$ updates. By the union bound,
the probability that some coordinate has never been chosen is at most
$\varepsilon/2$.

Fix a sequence of updates that visits every coordinate and a feasible
configuration $y$. Consider the last update of each coordinate, in
chronological order. For the chain to end at $y$, each such update
must set $X_i=y_i$. Given the history up to this update, the probability
of doing so is at most $K$ times the probability of $X_i=y_i$ under
$\mu^\tau$ conditional on the final values already fixed. Multiplying
these bounds gives an upper bound of $K^k\mu^\tau(y)$ on the probability
of ending at $y$. Infeasible configurations have probability zero.
Averaging over all sequences that visit every coordinate gives a
distribution with relative entropy at most $k\log K$ with respect to $\mu^\tau$.

With $t$ more independent updates, the total variation error is at most
\[
 \varepsilon/2+\sqrt{\tfrac12 k\log K\,\exp(-t/(Ck))}
\]
by Pinsker's inequality~\eqref{eq:pinsker}. Taking $t=\lceil Ck\log(2k(1+\log K)/\varepsilon^2)\rceil$ suffices. For blocks with $k\le m$ and fixed $K_0,C_0$, we can thus fix a common integer $t_m\ge1$ at which every start is within $1/8$ of the reference distribution. The $t_m$-step kernel contracts total variation by a factor at most $1/4$, since any two rows are that close. Any two feasible configurations can therefore be joined by at most $2t_m$ single-coordinate changes. Indeed, the two rows have a common reachable configuration and the updates are reversible.

As $\log K_*\le c n^d$, these two stages cost $O(n\log(n/\varepsilon))$ updates on the original system. This completes the proof of Theorem~\ref{master}.

\subsubsection{The role of the partition}\label{sec:partition}
The theorem permits $U=V'$ with probability one. In that case $\theta=1$ and no entropy estimate for a random subset is needed. If all blocks are singletons and there are no exceptions, the proof reduces to Proposition~\ref{localbound}. Mutual preferences admit this shorter proof. We also check entropic independence~\eqref{eq:ei} and the independent selection argument to exhibit the common hypotheses explicitly. For colourings, leaving a small fraction of the coordinates free allows us to control the sizes of strongly interacting groups and the total cost of the exceptional coordinates.

\paragraph{Why the choice of $U$ must determine the partition.}
When $U=S$, applying the estimate twice requires the same regular
set both times, so that $L_S\nu'=\nu'$. To see why this matters,
consider $n$ fair binary variables that are all equal. Leave all
coordinates free and choose a uniformly random pair as exceptions.
Each tested collection has at least one coordinate pinned outside it,
so the conditional distribution is concentrated on one configuration.
Singleton blocks with $\Gamma=2\Id$ give $\E b_j=4/n$ and $\E g_j\le2$.
Every nonempty feasible pinning also determines the configuration.
Yet the unpinned distribution has two feasible configurations, and
the point mass at either has $D=\log 2$ and $e_i=0$ for every $i$.

If every pinned support is known separately to be connected by single-coordinate
changes, random partitions independent of the configuration and of $\nu$
are allowed, with the expected weights in~\eqref{columnbudget} averaged over the partition as well.
Indeed, then the maximum $C_*$ of the optimal tensorisation constants over
pinnings is finite by Section~\ref{small}. On this fixed finite instance
the probability ratios are bounded, and maximal correlation one would give
two nonconstant functions of distinct coordinates equal almost surely after rescaling.
Their common value cannot change along a path of single-coordinate changes, contradicting
connectivity. Now apply $C_*$ to $L_U\nu$ conditional on the values outside $U$ for
every $U$, including the full set. Averaging the local estimates gives
$\theta D\le(B_*+C_*\gamma\theta)\sum_j e_j$.
Optimality gives $C_*\le B_*/((1-\gamma)\theta)$, taking the optimal
constant on a singleton support to be zero.

\subsection{A criterion based on direct influences}\label{sec:tv}
We now give sufficient conditions for passing from uniform entropic
independence to approximate entropy tensorisation. Fix any feasible
pinning $\tau$ and let $V'$ denote the free coordinates.
For each $i\in V'$, write $P_i(x,\cdot)=\mu^\tau_i(\cdot\mid x_{-i})$
for the distribution used to update coordinate $i$. We require the
same bounds after every feasible pinning.

\paragraph{1. Bounded total direct influence.}
Recall that $d_{i\leftarrow j}$ is the largest total variation
distance between $P_i(x,\cdot)$ and $P_i(y,\cdot)$ over feasible
$x_{-i},y_{-i}$ that agree at every coordinate except possibly $j$. Put
\begin{equation}\label{row}
 J_{ii}=0,\qquad J_{ij}=\max\{d_{i\leftarrow j},d_{j\leftarrow i}\},
 \qquad \max_i\sum_j J_{ij}\le L .
\end{equation}
We may take $L\geq1$. Further pinning only restricts the pairs
$x_{-i},y_{-i}$ in the maximum, so the same matrix $J$ bounds
the influences among the remaining free coordinates.

\paragraph{2. Bounded increase in probability.}
For every free coordinate $i$, every value $z$ and every feasible $x_{-i}$,
assume that
\begin{equation}\label{dom}
 P_i(x,z)\le K\mu^\tau_i(z)\qquad(K\geq 1).
\end{equation}
This permits $P_i(x,z)=0$ even when $\mu^\tau_i(z)>0$. By averaging,
the same bound holds when we pin only some of the other coordinates.

\paragraph{3. A bound on pairwise dependence.}
Let $\mc_{\mu^\tau}(i,j)$ be the largest absolute correlation between
a function of $X_i$ and a function of $X_j$, each with positive
variance. Set it to zero if either variable is constant. Assume
\begin{equation}\label{pair}
 \mc_{\mu^\tau}(i,j)\le r<1\qquad(i\ne j).
\end{equation}
This bound includes dependence transmitted through other free
coordinates.

\begin{corollary}[Bounded direct influence]\label{main}
Assume the bound on total direct influence~\eqref{row}, the conditional probability bound~\eqref{dom}, the maximal correlation bound~\eqref{pair} and uniform entropic independence~\eqref{eq:ei}. Then approximate entropy tensorisation~\eqref{eq:et} holds with $C=C(A,L,K,r)$, independent of $n$, the number of neighbours, the alphabet sizes and the smallest positive probability. From any feasible initial configuration, \GL reaches total variation error $0<\varepsilon\le1/2$ in
\[
 O_{A,L,K,r}\big(n\log(n/\varepsilon)\big)
\]
updates. The same conclusions apply after pinning, with the number of free coordinates in place of $n$ when nonzero.
\end{corollary}

\noindent
To prove Corollary~\ref{main}, leave each coordinate of $V'$ free
independently with probability $p$. By the entropy bound for a random block~\eqref{potts:retain}, the
first condition of Theorem~\ref{master} holds with $\theta=p^A$.
For the second, we must bound the two coefficients $g_j(U)$ and
$b_j(U)$ in~\eqref{good} and~\eqref{bad}. The difficulty is to
bound the sum in $b_j(U)$ over \emph{all} exceptional coordinates
that can influence $j$.

\subsubsection{Selecting regular blocks using boundary scores}\label{sec:erase}

Choose $m=\max\{1,\lfloor A\rfloor\}$, so $m+1>A$. We fix a small
constant $\xi>0$ depending only on $m,K,r,L$, and then choose $p$.
Set $\zeta=\xi/(1+m^2)$. For $F\subseteq U$ and $j\in U\setminus F$,
write $d_F(j)=\sum_{u\in F}J_{uj}$. The sum of these weights over
$j$ measures the total direct influence across the boundary of $F$.

\begin{lemma}[Boundary scores]\label{erasure}
For each $U$ there are scores $z_i=z_i(U)\in[0,1]$, zero outside
$U$, with the following properties. The coordinates of score $1$
are exceptional. The other coordinates in $U$ partition into
regular blocks $C$ of size at most $m$. All coordinates in $C$
have the same score $z_C$, and
\begin{equation}\label{scorecuts}
 \sum_{j\in U\setminus C}d_C(j)\leq\xi,\qquad
 \sum_{j\in U\setminus C}d_C(j)z_j\leq\xi z_C .
\end{equation}
For every $i\in V'$, $\E_U z_i\leq(mL/\zeta)^m p^{m+1}$.
\end{lemma}

The first bound controls the interaction of $C$ with all other
free coordinates. The second gives a stronger bound when $z_C$
is small. In particular, the total influence on $C$ from
exceptional coordinates is at most $\xi z_C$, since each has
score $1$.

\begin{proof}
For nonempty $F\subseteq U$, define $s_U(F)$ recursively,
starting with the largest sets, by
\[
 s_U(F)=
 \begin{cases}
  1, & |F|>m,\\[2pt]
  \displaystyle\frac{1}{\zeta}
     \sum_{j\in U\setminus F}d_F(j)\,s_U(F\cup\{j\}),& |F|\leq m.
 \end{cases}
 \qquad
 z_i=\min\Bigl\{1,\min_{i\in F\subseteq U}s_U(F)\Bigr\}
 \quad(i\in U).
\]
An empty sum is zero. The minimum allows us to group $i$ with
coordinates that interact strongly with it.

\paragraph{A minimising set.}
For $z_i<1$ with $i\in U$, choose a set $D$ of largest cardinality
among the minimisers containing $i$. Then $|D|\leq m$. For each
$j\in U\setminus D$, the set $D\cup\{j\}$ contains both $i$ and
$j$, so its score is at least $z_i$ and at least $z_j$.
Using these bounds separately in the recursion gives
\[
 z_i\sum_{j\in U\setminus D}d_D(j)\leq\zeta z_i,\qquad
 \sum_{j\in U\setminus D}d_D(j)z_j\leq\zeta z_i.
\]
If $z_i>0$, the first inequality gives $\sum_{j\in U\setminus D}d_D(j)
\leq\zeta$. If $z_i=0$, every extension $D\cup\{j\}$ has strictly
positive score by the choice of $D$. The recursion then forces
$d_D(j)=0$ for every $j\in U\setminus D$.

\paragraph{Disjoint blocks.}
The minimising sets may overlap. To obtain a partition, join
$u,v\in U$ whenever $J_{uv}>\zeta$. No such edge leaves $D$,
so the component $C$ containing $i$ lies in $D$. Each $u\in C$
has $z_u\leq s_U(D)=z_i<1$. Repeating the argument from $u$
gives $z_i\leq z_u$. Thus every component containing a coordinate
of score less than $1$ is a regular block with a common score
$z_C$ and size at most $m$.

Passing from $D$ to $C$ adds at most $m^2$ boundary pairs
between $C$ and $D\setminus C$. Each has weight at most $\zeta$,
and its endpoint in $D\setminus C$ has score at most $z_C$.
The two estimates for $D$ therefore imply the boundary score bounds~\eqref{scorecuts}, since
$(1+m^2)\zeta=\xi$.

\paragraph{Expected score.}
On $i\in U$, expand $s_U(\{i\})$. Each nonzero term adds $m$
distinct coordinates to $\{i\}$, one at a time. At each step
the total weight of the possible extensions in $V'$ is at most
\[
 \frac{1}{\zeta}\sum_{j\in V'\setminus F}d_F(j)
 \leq \frac{|F|L}{\zeta}\leq\frac{mL}{\zeta}.
\]
Each sequence contributes only when all $m+1$ coordinates,
including $i$, are free. This occurs with probability $p^{m+1}$.
Summing over the sequences and using $z_i\leq s_U(\{i\})$ on
$i\in U$ proves the expectation bound.
\end{proof}

\subsubsection{From direct influences to conditional marginals}\label{paths}

The entries of $J$ compare two choices of $x_{-i}$ that differ in one coordinate.
In Section~\ref{sec:test} we reveal a whole block while other
blocks may still be free. To relate the two comparisons, partition
the free coordinates into blocks of size at most $m$ and set
\[
 S_{CC}=0,\qquad S_{CF}=\sum_{u\in C,\,v\in F}J_{uv}
 \quad(C\ne F),\qquad K_b=K^m.
\]
A full conditional probability of a block is at most $K_b$ times
its marginal probability after any prior pinning outside the block.
Indeed, expose the coordinates of the block in the same order
in both probabilities and apply the conditional probability bound~\eqref{dom} to each factor.

\begin{lemma}[Influence between blocks]\label{pathlemma}
There is $a=a(m,K,r)$ such that, if $aS$ has spectral radius
less than $1$, then for any distinct free blocks $C,F$ and
any feasible values $y,y'$ of $X_F$,
\[
 \bigl\|\mu^\tau_C(\cdot\mid X_F=y)-\mu^\tau_C(\cdot\mid X_F=y')\bigr\|_{\TV}
 \leq\mathcal D_{CF},\qquad
 \mathcal D=(\Id-aS)^{-1}-\Id .
\]
The same bound holds after any further feasible pinning of
whole blocks other than $C,F$.
\end{lemma}

\begin{proof}
First fix all coordinates outside $F$. By Section~\ref{sec:mixing},
there is a common time $t_m$ at
which the single-coordinate heat bath on any pinned block of
size at most $m$ contracts total variation distance by a factor
of at most $1/4$. Any two feasible configurations on that block
that agree outside the block can be joined by at most $2t_m$ feasible
single-coordinate changes.

Take two feasible configurations agreeing outside $F$ and join
them by such a path inside $F$. At a step changing $v\in F$,
let $\lambda,\lambda'$ be the two full conditional distributions on $C$
and let $d=\|\lambda-\lambda'\|_{\TV}$. They share the current value of
$X_C$, so $d<1$. Their normalised pointwise minimum is within
distance $d$ of each, since the common mass is $1-d$.

Start the two chains on $C$ from the same draw from this common
distribution. Until they disagree, choose the same coordinate
and couple the new values maximally. The probability of a first
disagreement at each step, conditional on agreement so far, is
at most $\sum_{u\in C}J_{uv}$. After $t_m$ steps each chain is
within $d/4$ of its own equilibrium. The triangle inequality gives
\[
 d\leq d/2+t_m\sum_{u\in C}J_{uv}.
\]
Summing along the path bounds the change in the full conditional
distribution on $C$ by $bS_{CF}$, where $b=4t_m^2$.

\paragraph{Leaving the other blocks free.}
For a function $f$ on the support, let $\delta_B f$ be the
largest absolute difference of $f$ between configurations
agreeing outside $B$. Write $\delta f=(\delta_B f)_B$ and
$Q_C f(x)=\E_{\mu^\tau}[f(X)\mid X_{-C}=x_{-C}]$.
With $\mathbf e_C$ the coordinate vector at $C$, we claim
\[
 \delta(Q_C f)\leq\delta f-(\Id-2bS)\mathbf e_C\,\delta_C f
 \quad\text{entrywise}.
\]
Indeed, $\delta_C(Q_C f)=0$. For $B\ne C$, start with two
configurations differing only on $B$ and couple their updates
of $C$ maximally. On agreement, the change in $f$ is at most
$\delta_B f$. On disagreement, undo the first update, pass
between the original configurations and perform the second
update. This gives a feasible path changing $C,B,C$ in turn.
Its two extra changes cost at most $2\delta_C f$ and are needed
with probability at most $bS_{BC}$.

Set $h=\lceil3K_b\rceil$, $a=2bh$ and $R=(\Id-2bS)^{-1}$.
The spectral hypothesis gives $R\geq\Id$ entrywise by the power
series. Multiplication by $R$ yields
\[
 R\delta(Q_C f)\leq R\delta f-\mathbf e_C\,\delta_C f .
\]
Freeze $F$ and let $Q$ be the uniform average of the updates of
all other blocks. By convexity of each oscillation,
$R\delta(Qf)\leq R\delta f$. For an event indicator $f$ on $C$,
we have $\delta f\leq\mathbf e_C$. Thus for every $k\geq 0$,
\[
 \delta_F(Q^k f)\leq [R\delta(Q^k f)]_F
 \leq [R\delta f]_F\leq R_{FC}.
\]
For each fixed value of
$X_F$, the iterates converge to the conditional probability of
the event. Indeed, every feasible single-coordinate move is
possible in a block update, the support is connected
by the variance bound~\eqref{smallgap}, and there are positive holding probabilities.
Thus two values of $X_F$ compatible with the same values outside $F$ give
probabilities differing by at most $R_{FC}$.

\paragraph{Comparing arbitrary feasible values.}
Form a graph on the feasible values of $X_F$. Join two values
if both are compatible with the same configuration outside $F$.
The resulting graph is connected by projecting feasible paths.
Each closed neighbourhood has marginal probability at least
$1/K_b$. Indeed, fix values outside $F$ that are compatible with
the centre of the neighbourhood.
The conditional distribution on $F$ is supported in that
neighbourhood and is bounded by $K_b$ times its marginal.
Along a shortest path, the closed neighbourhoods of every
third vertex are disjoint. Thus the path has at most $h$ edges.
Taking the supremum over events on $C$ gives the bound
$hR_{FC}\leq\mathcal D_{CF}$ by symmetry and
$h(2b)^k\leq a^k$ for $k\geq1$. Pinning further blocks
restricts $S$ to a principal submatrix, which only removes
nonnegative terms from the power series.
\end{proof}

\subsubsection{Summing the influences of exceptional coordinates}\label{sec:score-columns}

We apply Lemma~\ref{pathlemma} to the two collections in
Section~\ref{sec:which}. Let $M$ be the matrix $S$ for the regular
blocks alone. For each exceptional coordinate $i$, include
$\{i\}$ as one additional block and write
\[
 S_i=\begin{pmatrix}M&v_i\\v_i^{\mathsf T}&0\end{pmatrix},
 \qquad v_i(C)=d_C(i).
\]
In either collection we pin all coordinates outside the collection.
The matrices depend only on $J$ and $U$, so the estimates below
hold for every feasible choice of the pinned values.

\paragraph{Controlling the inverses.}
Let $S$ be $M$ or any $S_i$. By the boundary score bounds~\eqref{scorecuts}, each regular
row sums to at most $\xi$. The extra row sums to at most $L$.
For $t>0$ put $w_t=1+2tL$. Let $u$ equal $1$ on regular blocks
and $w_t$ on the extra block, if present. If $t\xi w_t\leq1/2$,
then $tSu\leq u/2$. Indeed, a regular entry is at most $t\xi w_t$
and the extra entry is at most $tL$. Consequently $tS$ has spectral
radius at most $1/2$, and summing powers gives
\[
 (\Id-tS)^{-1}\mathbf 1\leq 2u .
\]

\paragraph{Verifying the local tests.}
Apply this estimate with $t=a$ from Lemma~\ref{pathlemma}.
The row sums of $\mathcal D$ are at most $W=2w_a$.
Use one active group containing all values of each block.
Let $P_0$ be the blocks revealed initially and let $P$ be the
blocks revealed so far. As in Section~\ref{sec:test}, write
$\pi_C^P(x)$ for the probability of $X_C=x$ under $\mu^\tau$
given the revealed values. Use this probability as the baseline
before revealing $F$. Lemma~\ref{pathlemma} and averaging over
the values of $X_F$ give
\[
 \sum_x\big|\pi_C^P(x\mid X_F=y)-\pi_C^P(x)\big|
 \leq 2\mathcal D_{CF}.
\]
For $x$ with $\pi_C^P(x)>0$, Bayes' rule gives
\begin{align*}
 \sum_y\pi_F^P(y)\big|\pi_C^P(x\mid X_F=y)-\pi_C^P(x)\big|
 &=\pi_C^P(x)\sum_y\big|\pi_F^P(y\mid X_C=x)-\pi_F^P(y)\big|\\
 &\leq 2K_b\pi_C^{P_0}(x)\mathcal D_{FC}.
\end{align*}
If $\pi_C^P(x)=0$, the left side vanishes directly. Summing over
$F$ and using symmetry gives the row bound~\eqref{rowtest} with $w=2K_bW$.
In the column bounds~\eqref{coltest} the active matrix is $2\mathcal D$ and the
residual matrix is zero. Thus the matrix definitions~\eqref{matrix} give
$T=U_0=c\mathcal D$ with $c=4+64K_bW$.

Set $\lambda=a(1+2c)$. We can now fix $\xi>0$ so that
$t\xi w_t\leq1/2$ for both $t=a$ and $t=\lambda$, as neither
depends on $\xi$ or $p$. If $\sigma$ is the spectral radius of
$S$, then $\lambda\sigma\leq1/2$, so the spectral radius of
$2T$ is at most $2ca\sigma/(1-a\sigma)<1$. Hence
\[
 (\Id-2T)^{-1}=(\Id-aS)(\Id-\lambda S)^{-1}
 \leq H(S),\qquad H(S):=(\Id-\lambda S)^{-1},
\]
entrywise. Using $2T(\Id-2T)^{-1}=(\Id-2T)^{-1}-\Id$
in the formula for $\Gamma$~\eqref{Gformula} with $s=1$ gives $\Gamma\leq C'H(S)$, where
$C'=2+\Lambda(1,K_b)=2+6K_b$. This bound also covers the
dummy column of each block.

\paragraph{Summing before taking expectations.}
By symmetry, the column sums of $H(M)$ are at most $2$.
For a regular block $C$ we must also sum its contributions
from the separate matrices $H(S_i)$. Write $B_0$ for the
exceptional coordinates and put
\[
 Z=(z_C)_{C\text{ regular}},\qquad
 x_C=\sum_{i\in B_0}H(S_i)_{Ci}.
\]
Since exceptional coordinates have score $1$, the weighted
boundary score bound~\eqref{scorecuts} says precisely that
\[
 MZ+\sum_{i\in B_0}v_i\leq \xi Z.
\]
Taking the regular entries of column $i$ in
$(\Id-\lambda S_i)H(S_i)=\Id$ and summing over $i$ gives
\[
 x=\lambda Mx+\lambda\sum_{i\in B_0}v_i H(S_i)_{ii}.
\]
Each diagonal entry here is at most $2w_\lambda$. Therefore
\[
 (\Id-\lambda M)x
 \leq 2w_\lambda\lambda\sum_{i\in B_0}v_i
 \leq 2w_\lambda(\Id-\lambda M)Z ,
\]
where the last step uses $\lambda\xi\leq1$.
Multiplying by the nonnegative inverse $H(M)$ gives
$x\leq 2w_\lambda Z$. This accounts for the entire sum,
including influences transmitted through regular blocks.

\paragraph{Completing the proof of Corollary~\ref{main}.}
The conditional probability bound~\eqref{dom} and the maximal correlation bound~\eqref{pair} supply the small-block
constant $C_0$ of Section~\ref{sec:which}, uniformly over all
pinnings. For regular $j\in C$, symmetry of $H(S_i)$ gives
$b_j(U)\leq C_0C'x_C$. For exceptional $j$, only its own
diagonal contributes to the weight $b_j(U)$ in~\eqref{bad} and $z_j=1$. Thus
\[
 g_j(U)\leq 2C_0C',\qquad
 b_j(U)\leq 2C_0C'w_\lambda z_j(U)
 \qquad(j\in V').
\]
All constants are fixed before we choose $p$. By
Lemma~\ref{erasure} and $m+1>A$, we can choose $p\in(0,1)$
depending only on $A,L,K,r$ so that
\[
 \E_U b_j(U)\leq 2C_0C'w_\lambda(mL/\zeta)^m p^{m+1}
 \leq \tfrac12 p^A .
\]
This proves the bounds on expected weights~\eqref{columnbudget} with $\gamma=1/2$ and
$B_*=2C_0C'$. Theorem~\ref{master} gives tensorisation and,
by the conditional probability bound~\eqref{dom} with $K_*=K$, the asserted mixing bound.
\hfill$\square$

\subsection{From spectral independence to entropic independence}\label{sec:si-direct}

We now give a sufficient condition for the entropic independence
assumption in Corollary~\ref{main}. Suppose that, under every
feasible pinning $\tau$, the following form of spectral independence
holds for all real-valued functions $f_i$ of individual free coordinates,
\begin{equation}\label{si}
 \Var_{\mu^\tau}\Big(\sum_i f_i(X_i)\Big)
 \le(1+s)\sum_i\Var_{\mu^\tau}(f_i(X_i)).
\end{equation}
The argument below allows arbitrarily small marginal probabilities. We first
control the exponential moments of sums of bounded functions of individual coordinates. This
will account for moderate changes in the marginal probabilities. A separate
estimate handles large increases in a marginal probability.

\begin{proposition}\label{prop:si-direct}
Let $\mu$ be a distribution on a finite product space with arbitrary
support. Assume spectral independence~\eqref{si} under every feasible pinning $\tau$.
Suppose also that for each such pinning, each free coordinate $i$,
each feasible $x_{-i}$ and each value $z$,
\begin{equation}\label{dominate}
 \mu^\tau(X_i=z\mid X_{-i}=x_{-i})\le K\mu^\tau_i(z)
\end{equation}
for a common $K\ge 1$. Set
\[
 T=1+s,\qquad c=2e^2K^2T^2,\qquad A=1+(1+K/2)c.
\]
Then for every feasible pinning $\tau$ and every distribution $\nu$
with $\operatorname{supp}(\nu)\subseteq\operatorname{supp}(\mu^\tau)$,
\begin{equation}\label{eq:si-ei}
 \sum_i\KL{\nu_i}{\mu^\tau_i}\le A\KL{\nu}{\mu^\tau}.
\end{equation}
\end{proposition}

\begin{proof}
Fix a feasible pinning $\tau$ with $N\ge1$ free coordinates.
Write $\mu^{\tau,\sigma}$ for the distribution after a further
feasible pinning $\sigma$. We take ratios only at values with
positive probability under the relevant reference distribution.
Averaging the conditional probability bound~\eqref{dominate} given $\sigma$ and then applying
the hypothesis under the combined pinning gives, for each free $i$,
\begin{equation}\label{eq:si-comparison}
 \mu^{\tau,\sigma}_i(z)\le K\mu^\tau_i(z),\qquad
 \mu^{\tau,\sigma}(X_i=z\mid X_{-i})\le K\mu^{\tau,\sigma}_i(z).
\end{equation}

\paragraph{Bounded functions of individual coordinates.}
Let $H=\sum_i h_i(X_i)$ with $|h_i|\le1$, and put
$B_0=\sum_i\E_{\mu^\tau_i}h_i^2$. We claim that for $0\le t\le1$,
\begin{equation}\label{eq:si-mgf}
 \log\E_{\mu^\tau} e^{t(H-\E_{\mu^\tau} H)}\le ct^2 B_0/4 .
\end{equation}
Define the tilted distribution $\lambda(x)=\mu^\tau(x)e^{tH(x)}/\E_{\mu^\tau} e^{tH}$.
It has the same support as $\mu^\tau$. Write $\lambda^\sigma$ for
its conditional distribution given $\sigma$.
Given all coordinates except $i$, the tilt multiplies the conditional
probabilities by $e^{t h_i}$ followed by normalisation. The resulting
ratio is at most $e^2$. By the probability bounds after pinning~\eqref{eq:si-comparison}, averaging under
$\lambda^\sigma$ gives $\lambda_i^\sigma(z)\le e^2K\mu^{\tau,\sigma}_i(z)$. Thus
\begin{equation}\label{eq:si-chi}
 \E_{\mu^{\tau,\sigma}_i}\left(\frac{\lambda_i^\sigma}{\mu^{\tau,\sigma}_i}-1\right)^2
 \le 2e^2 K\KL{\lambda_i^\sigma}{\mu^{\tau,\sigma}_i}.
\end{equation}
Indeed $x\log x-x+1$ has second derivative at least $1/(e^2K)$
on $(0,e^2K]$ and vanishes to first order at $1$.

\paragraph{Revealing the coordinates.}
Draw $X$ from $\lambda$ and independently choose a uniform random ordering
of the $N$ coordinates. Just before step $k$, let $\sigma$ record the values
already revealed and let $i$ be the next coordinate. For each remaining coordinate $j$
put
\[
 u_j^\sigma(z)=\E_{\mu^{\tau,\sigma}}[H\mid X_j=z]-\E_{\mu^{\tau,\sigma}}H,\qquad
 v_j^\sigma=\E_{\mu^{\tau,\sigma}_j}(u_j^\sigma)^2 .
\]
The change in the reference conditional expectation of $H$ at this step
is $u_i^\sigma(X_i)$. Its expected value given the history and $i$ is
$\E_{\lambda_i^\sigma}u_i^\sigma$. Since $\E_{\mu^{\tau,\sigma}_i}u_i^\sigma=0$,
Cauchy--Schwarz and the $\chi^2$ estimate~\eqref{eq:si-chi} bound its absolute value by
$\sqrt{2e^2K\KL{\lambda_i^\sigma}{\mu^{\tau,\sigma}_i}\,v_i^\sigma}$.
Telescope the changes from $\E_{\mu^\tau} H$ to $H(X)$ and apply
Cauchy--Schwarz over all steps and histories. The chain rule~\eqref{eq:chain-rule} sums the
expected conditional divergences to $\KL{\lambda}{\mu^\tau}$ for every order. Hence
\begin{equation}\label{eq:si-telescope}
 |\E_\lambda H-\E_{\mu^\tau} H|^2
 \le 2e^2K\KL{\lambda}{\mu^\tau}\sum_{k=1}^N\E[v_i^\sigma],
\end{equation}
where $i$ and $\sigma$ in the summand refer to step $k$.

For a fixed history with remaining set $S$, the definition of $u_j^\sigma$
and spectral independence~\eqref{si} give
\[
 \sum_{j\in S}v_j^\sigma
 =\operatorname{Cov}_{\mu^{\tau,\sigma}}
 \left(H,\sum_{j\in S}u_j^\sigma(X_j)\right)
 \le\sqrt{\Var_{\mu^{\tau,\sigma}}(H)\,T\sum_{j\in S}v_j^\sigma}.
\]
Another application of spectral independence~\eqref{si}, followed by the probability bounds after pinning~\eqref{eq:si-comparison},
therefore gives
\[
 \sum_{j\in S}v_j^\sigma
 \le T\Var_{\mu^{\tau,\sigma}}(H)
 \le T^2\sum_{j\in S}\E_{\mu^{\tau,\sigma}_j}h_j^2
 \le KT^2\sum_{j\in S}\E_{\mu^\tau_j}h_j^2 .
\]
Given the history, $i$ is uniform in $S$. Before the history is sampled,
$S$ is a uniform subset of size $N-k+1$. Consequently
$\E[v_i^\sigma]\le KT^2 B_0/N$ at each step.
Substitution into the telescoping bound~\eqref{eq:si-telescope} gives
$|\E_\lambda H-\E_{\mu^\tau} H|^2\le c B_0\KL{\lambda}{\mu^\tau}$.
Writing $d=\KL{\lambda}{\mu^\tau}$, the defining identity for the tilt now yields
\[
 \log\E_{\mu^\tau} e^{t(H-\E_{\mu^\tau} H)}
 =t(\E_\lambda H-\E_{\mu^\tau} H)-d\le t\sqrt{cB_0 d}-d\le ct^2 B_0/4 .
\]
This proves the exponential moment bound~\eqref{eq:si-mgf}. Both uses of spectral independence
concern only the pinned reference distributions $\mu^{\tau,\sigma}$.

\paragraph{Clipping the marginal ratios.}
Return to the arbitrary comparison distribution $\nu$ and write $D=\KL{\nu}{\mu^\tau}$.
For each value $z$ put $r_i(z)=\nu_i(z)/\mu^\tau_i(z)$ and take
$h_i(z)=\min\{r_i(z)-1,1\}$. Then $|h_i|\le1$ and
\[
 B=\E_\nu H-\E_{\mu^\tau} H
 =\sum_i\E_{\mu^\tau_i}[(r_i-1)h_i]\ge B_0 .
\]
The entropy variational inequality and the exponential moment bound~\eqref{eq:si-mgf} give
$D\ge tB-ct^2B_0/4$. Taking $t=2/c\le1$ yields $B\le cD$.

\paragraph{Large marginal ratios.}
Set $\psi_i(z)=\log\max\{1,r_i(z)/2\}$. Since
$e^{\psi_i}-1=(r_i/2-1)_+\ge0$, conditioning on $X_{-i}$
and applying the probability bounds after pinning~\eqref{eq:si-comparison} gives
$\E_{\mu^\tau}[e^{\psi_i(X_i)}\mid X_{-i}]\leq
1+K\E_{\mu^\tau_i}(r_i/2-1)_+$. Iterating over the coordinates gives
\[
 \log\E_{\mu^\tau}\exp\Big(\sum_i\psi_i(X_i)\Big)
 \le K\sum_i\E_{\mu^\tau_i}(r_i/2-1)_+\le KB/2 .
\]
Thus $\sum_i\E_{\nu_i}\psi_i\le D+KB/2$ by the entropy variational
inequality. Finally, for $x\ge0$ with $0\log0=0$,
\[
 x\log x-x+1
 \le (x-1)\min\{x-1,1\}+x\log\max\{1,x/2\}.
\]
For $0<x\le2$ this follows from $\log x\le x-1$. For $x>2$
it reduces to $x\log 2\le 2(x-1)$. Applying this inequality to $r_i$
and summing gives
\[
 \sum_i\KL{\nu_i}{\mu^\tau_i}
 \le B+\sum_i\E_{\nu_i}\psi_i
 \le D+(1+K/2)B\le A D .
\]
\end{proof}

\section{Applications to colourings and Potts models}\label{sec:potts}

We apply the direct influence criterion of Section~\ref{sec:tv}
to weighted lists with edge penalties. Section~\ref{sec:si-direct}
lets us verify entropic independence using a variance bound.

\subsection{Weighted list Potts models}\label{sec:weighted-potts}

Let $G=(V,E)$ be a finite simple graph. Each vertex $i$ has
a finite list $\mathcal L_i$ of colours. A colour $a\in\mathcal L_i$
has weight $w_i(a)>0$, normalised so that $\max_a w_i(a)=1$.
For each edge $ij$ choose a penalty $t_{ij}=t_{ji}\in[0,1]$
and set $t_{ij}=0$ for non-edges. The reference distribution is
\[
 \mu(x)\ \propto\ \prod_i w_i(x_i)\prod_{ij\in E}
 (1-t_{ij}\1_{\{x_i=x_j\}}).
\]
A penalty of one forbids agreement. Write $d_i=\sum_j t_{ij}$, $d_*=\max_i d_i$ and $W_i=\sum_a w_i(a)$.
\begin{corollary}[Weighted lists and mixtures of hard and soft edges]\label{pottscor}
Fix $\delta>0$ and $0<\eta<1$. Suppose that, for some $S>0$,
\[
 W_i\ge d_i+S,\qquad S\ge\delta d_*,\qquad
 t_{ij}\le(1-\eta)\max\{1,S\}.
\]
Uniform entropy tensorisation holds with a constant depending only on $\delta,\eta$. From any feasible initial configuration, \GL mixes to $\mu$ within total variation distance $\varepsilon$ in $O_{\delta,\eta}(n\log(n/\varepsilon))$ updates.
\end{corollary}
\begin{proof}
Fix a feasible pinning $\tau$. In $\mu^\tau$, the weight $w_i(a)$
is multiplied by the agreement factor for each pinned neighbour
of $i$ with colour $a$. Remove colours of weight zero and leave
the other weights on the same scale. Each removed edge $ij$
reduces the total weight at $i$ by at most $t_{ij}$, so the updated
weights and degrees still satisfy $W_i\ge d_i+S$.
A greedy colouring is feasible because each list contains more
colours than the vertex has neighbours along hard edges.

Put $\kappa=\min\{1/2,\delta/(1+\delta)\}$, $S_*=\max\{1,S\}$, $p_i(a)=w_i(a)/W_i$ and $b=\exp(-1/(\eta\kappa))$. For each feasible $x_{-i}$,
\[
 \Phi_i(x,a)=\prod_{j\ne i}(1-t_{ij}\1_{\{x_j=a\}}),\qquad
 P_i(x,a)=\frac{w_i(a)\Phi_i(x,a)}{\sum_c w_i(c)\Phi_i(x,c)} .
\]
The denominator is between $W_i-d_i\ge\max\{S,\kappa W_i\}$ and $W_i$. Thus
\[
 p_i(a)\Phi_i(x,a)\le P_i(x,a)\le\min\{1/S_*,p_i(a)/\kappa\}.
\]

\paragraph{Direct influence.}
Changing the colour at $j$ increases at most one unnormalised entry and decreases at most one other, each by at most $t_{ij}$. On the side with larger normaliser only the increased entry can have excess probability. It has excess at most $t_{ij}/S$. Hence $J_{ij}\le t_{ij}/S$ and the bound on total direct influence~\eqref{row} holds with $L=\max\{1,1/\delta\}$.

\paragraph{Probability increase and pairwise dependence.}
The conditional probability of any one colour at a neighbour is at most $1/S_*$ even when only some of the other coordinates are pinned, by averaging. Exposing the neighbours successively, and using $\log(1-z)\ge-z/\eta$ for $0\le z\le1-\eta$, gives
\[
 \E_{\mu^\tau} \Phi_i(X,a)\ge\prod_{j\ne i}(1-t_{ij}/S_*)\ge b.
\]
This lower bound holds also conditional on $X_i=c$ for any supported $c$, since every exposure still has the same upper bound. Thus $\mu^\tau_i\ge bp_i$ and the conditional probability bound~\eqref{dom} holds with $K=1/(\kappa b)$.

The kernel $Q_i(c,a)=\E_{\mu^\tau}[P_i(X,a)\mid X_i=c]$ dominates $bp_i(a)$, so contracts the range of functions by the factor $1-b$. This kernel draws $X_{-i}$ conditional on $X_i$, then resamples $X_i$ conditional on $X_{-i}$. On centred functions this operator is the composition of conditional expectation and its adjoint. Hence its largest eigenvalue is the squared maximal correlation between $X_i$ and $X_{-i}$. Test a centred eigenfunction using the range contraction. This gives the maximal correlation bound~\eqref{pair} with $r=\sqrt{1-b}$ for every other vertex $j$. These arguments apply under all feasible pinnings.

\paragraph{External variance input.}
We use \href{\ssroot/optimal-coloring/Optimal/Field/Projected.lean}{Shao and Shi, \texttt{Optimal.Field.projected}}, commit \texttt{1d16bbf} of 14 December 2026. For each supported colour $a$ on the current list at $i$, attach a new leaf with singleton list $\{a\}$ and agreement factor $w_i(a)$. The product of these new edge factors is exactly the vertex weight. The effective spare at $i$ becomes $W_i-d_i$ and at the leaf it is $w_i(a)>0$. In their notation take $r_i=\kappa$ and auxiliary $w_i^{\rm aux}=\kappa W_i$ at the original vertex. At each leaf take $r=1$, auxiliary weight equal to its effective spare and zero observable. The attached leaves give their \texttt{HasLeaves} hypothesis. The auxiliary weights are positive and bounded by the effective spares. All lists embed in a common finite palette.

Dividing their inequality by the partition function and using centred functions on the original vertices gives spectral independence~\eqref{si} with $1+s=1/\kappa$. Proposition~\ref{prop:si-direct} supplies entropic independence~\eqref{eq:ei}, and Corollary~\ref{main} completes the proof.
\end{proof}

\subsection{Proper colourings and mixtures of hard and soft constraints}\label{sec:proper-colourings}
Taking $t_{ij}=1$ on edges and $S\ge\max\{2,\delta\Delta\}$ gives the weighted proper list-colouring bound. With all weights one and full lists it suffices that $q\ge\Delta+2$ and $q\ge(1+\delta)\Delta$. The direct bound is then $J_{ij}\le1/(q-\Delta)$ on an edge. Agreement with a neighbour is forbidden, yet the row sum is at most $\Delta/(q-\Delta)\le1/\delta$. This illustrates the gain over a finite log-odds hypothesis.

\paragraph{Scope and related work.}
Shao and Shi's \href{\ssroot/paper/v3.pdf}{v3 announcement, Theorems B and E}, already gives the ordinary-colouring result. Their Theorem F(ii) gives polynomial mixing at the effective-degree threshold for fixed palette size and agreement factors bounded below by a positive constant. The proposed extension here requires surplus, and allows weighted lists and mixed hard and soft edges. It gives no degree-independent bound at additive surplus two alone.

\paragraph{A mixture of hard and soft constraints.}
Make the edges of a cubic graph hard and give every remaining pair penalty $1/n$. The effective degree is below four despite the complete interaction graph. Six unit-weight colours suffice with $S=2$ and $\delta=\eta=1/2$.

\section{Mutual preferences}\label{sec:preferences}

We first allow the choice probabilities and rewards to vary across
the graph. For uniform choices and a common reward, we determine
the sharp asymptotic tensorisation constant in Section~\ref{sec:sharp}.
Section~\ref{sec:delete} examines which bounds vertex deletion can prove.

\subsection{Unequal choice probabilities and rewards}\label{sec:model}

Let $G=(V,E)$ be a finite simple graph. Person $i$ chooses a neighbour or abstains, denoted by $0$. Let $p_i$ be the distribution of the choice at $i$ before rewards are applied, with $p_i(a)>0$ for every option $a$. A pair $ij\in E$ receives a reward $R_{ij}=R_{ji}\ge1$ if they choose each other. The reference distribution is
\[
 \mu(x)\ \propto\ \prod_i p_i(x_i)
       \prod_{ij\in E} R_{ij}^{\1_{\{x_i=j,\ x_j=i\}}}.
\]
Write $R=\max(\{1\}\cup\{R_{ij}:ij\in E\})$, $t_{ij}=R_{ij}-1$ on edges and zero elsewhere. An absent option has probability zero throughout. Entries of $\mathsf A$ and $\beta$ indexed by $0$ or a non-edge are zero. Put
\[
 \beta_{ij}=t_{ij}p_i(j),\qquad
 \mathsf A_{ij}=\beta_{ij}p_j(i)=\mathsf A_{ji}.
\]
Choose numbers $a_i>0$ such that $\beta_{ij}\le a_i$ for every $j$. For Sections~\ref{sec:model}--\ref{choiceei} we assume
\begin{equation}\label{smallalpha}
 \alpha=\max_i a_i\le1/128 .
\end{equation}
For example, with $d_i$ neighbours and uniform probabilities we may take $a_i=R/(d_i+1)$. The bound concerns the bonus multiplied by the probability of selecting its particular recipient.

\paragraph{What pinning does.}
If $j$ is pinned to choose $i$, multiply the weight of option $j$
at $i$ by $R_{ij}$. Renormalise the weights at each free coordinate.
A person who has been pinned remains a possible choice, but only
pairs of free people can still interact. The updated probability
$p_i(a)$ of choosing any free neighbour $a$ can only decrease.
Thus the entries of $\beta$ and $\mathsf A$ on the remaining pairs cannot
increase, and the same bounds $a_i$ apply.

Fix any feasible pinning $\tau$, including the empty pinning.
Let $V'$ be the set of free coordinates, with distribution $\mu^\tau$.
Use $p_i$ for the updated probabilities. In the next calculations
we sum only over free neighbours. To compare matrices before and
after pinning, we set entries at removed indices to zero. We have
\begin{equation}\label{anorm}
 \sum_j \mathsf A_{ij}\le\alpha,\qquad
 \sum_j\frac{\mathsf A_{ij}}{a_j}\le 1,\qquad
 B=(\Id-2\mathsf A)^{-1}=\sum_{k\ge0}(2\mathsf A)^k .
\end{equation}
Indeed $\mathsf A_{ij}=p_i(j)\beta_{ji}$. Both row and column sums of $B$ are at most $1/(1-2\alpha)$.

\paragraph{Probabilities of individual choices.}
For $a$ any option at $i$, define the bonus term to be zero when $a$ is not a free neighbour. The conditional probability is
\[
 P_i(x,a)=\frac{p_i(a)+\beta_{ia}\1_{\{a\in V',\ x_a=i\}}}{Z_i(x)},\qquad
 Z_i(x)=1+\sum_{j\in V'}\beta_{ij}\1_{\{x_j=i\}} .
\]
For free $i,j$, averaging the numerator gives
$\mu^\tau_i(j)\le p_i(j)+\beta_{ij}\mu^\tau_j(i)$.
Apply the same upper bound with $i,j$ exchanged to get
\[
 \mu^\tau_i(j)\le\frac{p_i(j)(1+\beta_{ji})}{1-\beta_{ij}\beta_{ji}}\le 2p_i(j).
\]
Consequently $\E_{\mu^\tau} Z_i\le1+2\sum_j \mathsf A_{ij}\le1+2\alpha$. By convexity of $z\mapsto 1/z$,
\begin{equation}\label{prior}
 \mu^\tau_i(a)\ge\frac{p_i(a)}{1+2\alpha},\qquad
 \frac{P_i(x,a)}{\mu^\tau_i(a)}
 \le\begin{cases}
 2R & \text{if $a$ is a free neighbour},\\
 1+2\alpha & \text{otherwise}.
 \end{cases}
\end{equation}
Here and below the same estimates apply after any pinning with the updated probabilities.

\subsection{The effect of revealing one choice}\label{sec:choice-influences}
Fix a free coordinate $i$ and an option $a$ at $i$. We want to
bound the change in the probability of $X_i=a$ as we reveal the
other free coordinates. Choose a fixed order, placing $a$ last if
it is a free neighbour. Until that step the weight of option $a$
cannot increase, so neither can its normalised probability $p_i(a)$.
The same holds throughout if $a$ is already pinned or denotes abstention.

For each coordinate $j$ about to be revealed, write $\varphi_j(b)$ for the reference probability of $X_i=a$ given the prefix and $X_j=b$. Use $\varphi_j(0)$ as the baseline. If $b$ is already pinned there is no effect outside $j$. We need bounds on the other differences, including effects mediated by free people. In the next lemma $p,\beta,\mathsf A,B$ are taken at the start of this calculation, before exposing the prefix.

\begin{lemma}[Effect of a specified choice]\label{lem:tilt}
For each such pair $(i,a)$ define a vector $v^{ia}$ and bounds $L_{ia;jb}$ by
\begin{align}
 v^{ia}_k&=\mathsf A_{ki}(\1_{\{k=a\}}+2p_i(a)),\notag\\
 L_{ia;jb}
 &=\beta_{bj}\left[\1_{\{b=i\}}(\1_{\{j=a\}}+2p_i(a))
                       +2(Bv^{ia})_b\right].\label{Lmat}
\end{align}
If $b$ is free at the reveal of $j$, then $|\varphi_j(b)-\varphi_j(0)|\le L_{ia;jb}$. In addition,
\begin{align}
 \sum_{j,b} L_{ia;jb}p_j(b)&\le4\alpha p_i(a),\label{rowL}\\
 \sum_a L_{ia;jb}&\le D_{i;jb}:=3\beta_{bj}\big[\1_{\{b=i\}}+2(BA)_{bi}\big],
 &\sum_i D_{i;jb}/a_i&\le4 .\label{colL}
\end{align}
The sum over $a$ includes every option, including abstention.
\end{lemma}
\begin{proof}
Compare $X_j=0$ with $X_j=b$. Relative to the first distribution on the remaining people, the second multiplies the weight by $1+t_{bj}\1_{\{X_b=j\}}$ and renormalises. For any event involving the other free coordinates the resulting difference is
\[
 \frac{t_{bj}z}{1+t_{bj}z}
 \left(\Pr(\text{event}\mid X_j=0,X_b=j)-\Pr(\text{event}\mid X_j=0)\right),
 \qquad z=\Pr(X_b=j\mid X_j=0),
\]
where the common prefix is suppressed. Since $j$ abstains, option $j$ at $b$ has no bonus and $z\le p_b(j)$. The multiplier is at most $\beta_{bj}$.

For $b=i$ the first probability in parentheses is $\1_{\{j=a\}}$ and the second is at most $2p_i(a)$ by the preceding estimates. This accounts for the direct term in the formula for $L_{ia;jb}$~\eqref{Lmat}.

For $b\ne i$, conditioning on $X_b=j$ when $j$ abstains has the same effect on the other people as conditioning on $X_b=0$. Thus we need a bound on the change in the probability of $X_i=a$ when $b$ is required to abstain.

Let $U_k$, $k\ne i$, be the supremum of this change in absolute value over further pinnings leaving $i,k$ free, with $a$ either still free or pinned to abstain if it was initially free. This family contains all the prefixes just used, including additional abstentions. Put $U_i=0$. Average over the value at $k$ to compare the probability before pinning with that given $X_k=0$. Only choices of a free neighbour $b$ contribute, each with probability at most $2p_k(b)$. The direct and indirect bounds give
\[
 U_k\le 2\mathsf A_{ki}(\1_{\{k=a\}}+2p_i(a))+2\sum_b \mathsf A_{kb}U_b .
\]
This also holds at $i$ by non-negativity. Hence $U\le2Bv^{ia}$. This proves the influence bound with $L_{ia;jb}$ from~\eqref{Lmat}.

Since $\mathsf A_{ai}\le\alpha p_i(a)$ and $\sum_k \mathsf A_{ki}\le\alpha$, we have $\|v^{ia}\|_1\le3\alpha p_i(a)$. Sum the expression for $L_{ia;jb}$ in~\eqref{Lmat} against $p_j(b)$. The result is at most
$\|v^{ia}\|_1+2\alpha\|Bv^{ia}\|_1\le 3\alpha p_i(a)/(1-2\alpha)$.
Summing the expression for $L_{ia;jb}$ in~\eqref{Lmat} over $a$ uses $\sum_a v^{ia}_k\le3 \mathsf A_{ki}$ and gives the first column bound in~\eqref{colL}. Finally the row bounds in~\eqref{anorm} give
\[
 \sum_i D_{i;jb}/a_i
 \le 3\beta_{bj}\left(\frac{1}{a_b}+\frac{2}{1-2\alpha}\right)
 \le \frac{3}{1-2\alpha}\le 4 .
\]
\end{proof}

\subsection{Controlling the error after resampling}\label{sec:choice-resampling}
Use singleton cells. For an additional revealed set $F$, the cell $(i,a)$ is active precisely when $i$ and its neighbour $a$ are both still free. Write $m_{ia}$ for the maximum in Section~\ref{sec:local} for such cells. The following estimate is uniform even when a different initial set is chosen for each pair $(i,a)$.

\begin{proposition}\label{prop:comparison}
Put $r_i(F)=\sum_a r_{ia}(F)$. Under the bound on $\alpha$~\eqref{smallalpha}, for
every distribution $\nu$ with
$\operatorname{supp}(\nu)\subseteq\operatorname{supp}(\mu^\tau)$,
\begin{equation}\label{smallm}
 \sum_{i,a\ {\rm active\ initially}}m_{ia}\le 3\sum_i e_i .
\end{equation}
For any $F$ excluding $i$,
\begin{equation}\label{output}
 r_{ia}(F)\le 4\sum_{j,b}L_{ia;jb}m_{jb}\quad\text{if $a$ is active},\qquad
 r_i(F)\le8\sum_{j,b}D_{i;jb}m_{jb}.
\end{equation}
The matrices on the right are those before revealing $F$. Only pairs $j,b$ still free at $F$ need be summed.
\end{proposition}
\begin{proof}
Choose the inner orders from $i,a,F$ independently of the values, using one common order for all inactive options at $i$. Fix the values at $F$ and use primes for the updated probabilities and matrices. For each option $a$, run the inner reveal order of Lemma~\ref{lem:tilt} in this conditional problem. Every nonzero input compares a still-free $j$ choosing a still-free $b$. Its current reference probability is at most $2p'_j(b)$. Also $\pi_i^F(a)\ge p'_i(a)/2$. Thus the test of Lemma~\ref{lem:response} uses
\[
 W\le2\sum_{j,b}L'_{ia;jb}p'_j(b)\le 8\alpha p'_i(a),
 \qquad w=16\alpha.
\]
In particular $2+16w\le4$.

For an active output, $p'_i(a)\le p_i(a)$ and $\beta',\mathsf A',B'$ are entrywise bounded by the original matrices on the remaining indices. Hence $L'_{ia;jb}\le L_{ia;jb}$. Averaging gives the bound on $r_{ia}(F)$ in~\eqref{output}.

For inactive outputs use the \emph{same} inner order for every such option. In the proof of the conditional probability comparison~\eqref{transfer} the input discrepancies at a given $j,b$ then use precisely the same revealed set $J$ and values. Thus before averaging over $X_F$ their common coefficient is at most
\[
 \sum_{a\ {\rm inactive}} L'_{ia;jb}\le D'_{i;jb}\le D_{i;jb}.
\]
This step matters because the weight of choosing a person can increase when that person is pinned. Averaging now bounds the inactive part by $4\sum_{j,b}D_{i;jb}m_{jb}$. Summing the active bounds separately gives at most the same quantity. This proves the bound on $r_i(F)$ in~\eqref{output}, with a factor of eight.

Thus we may take $H_{i;(j,b)}=D_{i;jb}$ in the column bounds~\eqref{coltest}. Using the common upper bound $w=1/8\ge16\alpha$, the transfer matrix in Section~\ref{sec:test} is $T=4L$ on initially active indices. Each column sums to at most $16\alpha$ by the column bounds~\eqref{colL}. Thus $2T$ has column sums at most $1/4$, and $\sum m_{ia}\le 2(1-32\alpha)^{-1}\sum e_i\le3\sum e_i$. This proves the bound on the total error for active options~\eqref{smallm}.
\end{proof}

\subsection{Entropic independence and verification of the criterion}\label{choiceei}
We verify the same hypotheses of Theorem~\ref{master} for mutual preferences as for colourings. We begin with entropic independence.

\begin{lemma}\label{choiceEI}
For $\alpha\le1/128$, entropic independence \eqref{eq:ei} holds under every feasible pinning with $A=4+288\alpha$.
\end{lemma}
\begin{proof}
Fix a feasible pinning $\tau$ and an admissible distribution $\nu$.
Choose a uniformly random order of the free coordinates. Write $F_i$
for the coordinates preceding $i$ and put
\[
 u_{ia}=\E_{\nu_{F_i}}\dd(\nu_i^{F_i}(a),\pi_i^{F_i}(a)),
 \qquad q_i(a)=\E_{\nu_{F_i}}\pi_i^{F_i}(a).
\]
Here $q_i$ averages the reference marginal given the preceding coordinates only. At any fixed order $\sum_{i,a}u_{ia}=D$, and $\dd(\nu_i(a),q_i(a))\le u_{ia}$ by convexity.

For this order count an option $a$ at $i$ if $a$ is initially inactive or if $i$ precedes the free neighbour $a$. For counted options, $q_i(a)\le2p_i(a)\le4\mu^\tau_i(a)$. Telescope only up to $i$ along this common order, starting with no additional pinning. The inputs are exactly the terms at $j$ preceding $i$. The bounds of Lemma~\ref{lem:tilt} apply since $a$ has not been revealed when initially free. We can extend this inner prefix by placing $a$ last when necessary. The proof of Lemma~\ref{lem:response} gives
\[
 h(q_i(a),\mu^\tau_i(a))\le4\sum_{j,b}L_{ia;jb}u_{jb}
\]
because $h\le\dd$ and the same prefix precedes $j$ in every counted comparison that uses it. By the proof of the scalar comparison~\eqref{scalar} at $s=1$, the remainder is bounded by $(q_i(a)-\mu^\tau_i(a))^2/\mu^\tau_i(a)\le9h(q_i(a),\mu^\tau_i(a))$. Thus the sum of $\dd(\nu_i(a),\mu^\tau_i(a))$ over counted options is at most $(2+144\alpha)D$ by the column bounds~\eqref{colL}. Each option is counted with probability at least half, proving the assertion.
\end{proof}

\begin{corollary}[Mutual preferences]\label{choiceapp}
Under the bound on $\alpha$~\eqref{smallalpha}, suppose $\alpha R^s$ is bounded for some fixed $s>0$ and $\log(2R)$ grows at most polynomially in $n$. Then approximate entropy tensorisation~\eqref{eq:et} holds uniformly over all pinnings and the original chain mixes in $O(n\log(n/\varepsilon))$ updates. In particular this holds on the complete graph with uniform priors for $1\le R\le n^{1-\delta}$ with any fixed $0<\delta<1$ and all sufficiently large $n$.
\end{corollary}
\begin{proof}
Leave each coordinate free independently with probability $p=1/2$. Use singleton blocks and no exceptional coordinates. Set $\theta=p^A$ and $\gamma=1/2$. For every feasible pinning outside $U$, use the bounds $L$ and $D_{i;jb}$ computed before choosing $U$, restricted to pairs in $U$. Indeed, the entries of $\beta,\mathsf A,B$ cannot increase under pinning and the probabilities of active choices before rewards can only decrease. The residual sum is bounded as in Proposition~\ref{prop:comparison}. Thus the same bounds work when taking the suprema defining the weights $g_j(U)$ and $b_j(U)$ in~\eqref{good} and~\eqref{bad}. We may use $w=1/8$, $T$ with column sums at most $16\alpha$, and $U_0$ with column sums at most $32\alpha$. In the formula for $\Gamma$~\eqref{Gformula} use $K=2R$. Summing rows for any fixed input cell, the resulting column is at most
\[
 1+1/s+\frac{64\alpha\,\Lambda(s,2R)}{1-32\alpha}.
\]
This is bounded by hypothesis and establishes the expected weight bounds~\eqref{columnbudget}, since every $b_j$ vanishes. The support is a product, the choice probability bounds~\eqref{prior} give the growth bound, and Lemma~\ref{choiceEI} supplies entropic independence~\eqref{eq:ei}. Apply Theorem~\ref{master}. For the complete graph take $\alpha=R/n$ and $s=\delta/2$.
\end{proof}

\paragraph{Why individual choices matter.}
Even if everybody else abstains, switching $j$ from abstention to $i$ raises the probability that $i$ chooses $j$ from $1/n$ to $R/(n+R-1)$. When $R\to\infty$ and $R=o(n)$, the sum of the direct worst-case total variation bounds at $i$ grows at least on the order of $R$. The ratio to the initial marginal can also grow on that scale. In the common test, tracking which option was chosen keeps each column sum of the transfer matrix $T$ of order at most $R/n$. This compensates for the factor $K^s$ in the definition of $\Lambda$ in~\eqref{matrix}.
\begin{corollary}[A bound for any order]\label{cor:weighted}
Choose an arbitrary fixed reveal order with predecessor sets $F_i$. Then
\begin{equation}\label{rweight}
 \sum_i\frac{r_i(F_i)}{a_i}\le 96\sum_i e_i.
\end{equation}
In a uniformly random order, for any $s,S>0$,
\begin{equation}\label{weighted}
 \KL{\nu}{\mu^\tau}\le
 \left[1+\frac1{2s}+\frac1S+
 96\alpha\max\{\Lambda(s,2R),\Lambda(S,1+2\alpha)\}\right]\sum_i e_i .
\end{equation}
This holds also after any initial pinning. In particular, as $\alpha\to0$ a uniform bound follows whenever $\log R=O(\log(1/\alpha))$.
\end{corollary}
\begin{proof}
Weight the bound on $r_i(F_i)$ in~\eqref{output} by $1/a_i$ and sum over $i$. Apply the column bounds~\eqref{colL} and the bound on the total error for active options~\eqref{smallm}. Use $s$ for an active choice and $S$ otherwise in the entropy bound for a random order~\eqref{mainbound}, with the choice probability bounds~\eqref{prior}. Each initially active ordered pair is still active at its first coordinate's reveal with probability $1/2$. This yields the weighted entropy bound~\eqref{weighted}. For the last assertion choose a sufficiently small fixed $s>0$ and take $S=1$.
\end{proof}

\subsection{The sharp asymptotic constant for uniform choices}\label{sec:sharp}

For the original distribution $\mu$, let $\Co$ be the least $C$
such that $\KL{\rho}{\mu}\le C\sum_i e_i$ for every distribution
$\rho$ with $\operatorname{supp}(\rho)\subseteq\operatorname{supp}(\mu)$.
Write $\Ct$ for the largest such optimal constant over all feasible
pinnings $\tau$, including the empty one. For each pinning we
compute the conditional relative entropies using $\mu^\tau$.

\begin{corollary}[Uniform choices on a graph]\label{th:graph}
Consider a sequence of nonempty graphs without isolated vertices. At vertex $i$ give each neighbour and abstention prior probability $1/b_i$, where $b_i=1+\deg(i)$. Use one reward $R\ge1$ on all edges, possibly varying along the sequence. Suppose $R=o(\min_i b_i)$ and put
\[
 \ell_i=\log(b_i/R),\qquad t=\min_{ij\in E}(\ell_i+\ell_j).
\]
Then both $\Co$ and $\Ct$ are asymptotic to
\begin{equation}\label{sharp}
 \boxed{\displaystyle 1+\frac{\log R}{t}.}
\end{equation}
In particular, the formula is uniform in how the degrees vary from vertex to vertex.
\end{corollary}

\begin{proof}
Set $a_i=R/b_i=\exp(-\ell_i)$, $\alpha=\max_i a_i$, and $\ell_{\min}=\min_i\ell_i$. Thus $\ell_{\min}\to\infty$, $t\ge2\ell_{\min}$ and the bound on $\alpha$~\eqref{smallalpha} holds eventually. We first prove the upper bound for every initial pinning, always using the original $a_i,\ell_i,t$. This convention includes pinnings leaving no active pairs.

\paragraph{Choosing the reveal order.}
Give each free vertex an independent exponential clock of rate $\ell_i$. Reveal the coordinates in increasing order of their clock times. Integrating over the time of the first clock gives
\[
 \Pr(i\text{ precedes }j)=\frac{\ell_i}{\ell_i+\ell_j}.
\]
Use $s_i=(\ell_i-\sqrt{\ell_i})/\log(2R)$ for active options at $i$ and $S=\alpha^{-1/2}$ for all others in the entropy bound for a random order~\eqref{mainbound}. The expected additional coefficient of $e_{ij}$ for an initially active choice $j$ at $i$ is at most
\[
 \frac{1}{S}+\frac{\ell_i}{(\ell_i+\ell_j)s_i}
 \le \sqrt\alpha+\frac{\log(2R)}{t(1-1/\sqrt{\ell_{\min}})}.
\]
For other options it is at most $1/S$. Including the original coefficient one, this is bounded by $(1+o(1))(1+\log R/t)$. The rates make this bound valid in either direction of every edge.

\paragraph{The error for choices of people already revealed.}
For these options and abstention use the choice probability bounds~\eqref{prior} and the weighted error bound~\eqref{rweight}. Their total contribution to the last term in the entropy bound for a random order~\eqref{mainbound} is at most
\[
 96\alpha \Lambda(S,1+2\alpha)\sum_i e_i
 =O(\sqrt\alpha)\sum_i e_i ,
\]
since $(1+2\alpha)^S\le\exp(2\sqrt\alpha)$.

\paragraph{The error for choices of free neighbours.}
This time keep the dependence on the choice $a$ in the bound on $r_{ia}(F)$ in~\eqref{output}. Write $\Lambda_i=\Lambda(s_i,2R)$. For each active pair the bound by $L_{ia;jb}$ is deterministic, so averaging over the actual order gives
\begin{align*}
 \E_{\rm ord}\sum_i\Lambda_i\sum_{a\ {\rm active\ at}\ F_i} r_{ia}(F_i)
 &\le 4\sum_{j,b}m_{jb}\sum_{i,a\ {\rm initially\ active}}
 \frac{\ell_i}{\ell_i+\ell_a}\Lambda_i L_{ia;jb}\\
 &\le \frac{16}{t}\max_i(a_i\ell_i\Lambda_i)\sum_{j,b}m_{jb}.
\end{align*}
The second inequality uses the column bounds~\eqref{colL}. Write $x=\ell_i$ and $y=\log(2R)\ge\log 2$. Since $a_i(2R)^{s_i}=\exp(-\sqrt x)$, for $x\ge4$ we have
\[
 a_i\ell_i\Lambda_i=x(1/s_i+3+2s_i)\exp(-\sqrt x)
 \le C(y+x+x^2)\exp(-\sqrt x)
\]
for an absolute $C$. The maximum is $o(1+\log R)$ as $\ell_{\min}\to\infty$. By the bound on the total error for active options~\eqref{smallm}, this error is $o(1+\log R/t)\sum_i e_i$, even for very different degrees. This proves the desired upper bound.

\paragraph{A matching lower bound on the original distribution.}
Take an edge $ij$ attaining $t$ and let $\rho$ be $\mu$ conditioned on the event $E_{ij}=\{X_i=j,X_j=i\}$. We have $\mu_i(j)\le2/b_i$ and $P_j(x,i)\le R/b_j$. Therefore
\[
 \KL{\rho}{\mu}=\log\frac1{\mu(E_{ij})}
 \ge\log\frac{b_i b_j}{2R}=t+\log R-\log2.
\]
All local costs except $e_i,e_j$ vanish. Write $N_i$ for the number of neighbours choosing $i$. Under $\rho$ one of them is $j$, and each $k\ne j$ adjacent to $i$ chooses $i$ with probability at most $1/b_k$ because $i$ is already choosing $j$. With $b_{\min}=\min_k b_k$ we obtain
\begin{align*}
 e_i&=\E_\rho\log\frac{b_i+(R-1)N_i}{R}\\
 &\le\log\left(\frac{b_i}{R}+1+\frac{b_i}{b_{\min}}\right)
 \le\ell_i+\log(1+2\alpha).
\end{align*}
The same bound holds at $j$. Thus $\Co\ge (t+\log R-\log2)/(t+2\log(1+2\alpha))$. Since $\Co\le\Ct$, the proof is complete.
\end{proof}

\subsection{The threshold for uniform tensorisation on the complete graph}\label{sec:complete-graph}
For the complete graph, $b_i=n$ and $t=2\log(n/R)$. For $R=n^\gamma$ with fixed $0\le\gamma<1$, Corollary~\ref{th:graph} gives
\[
 \lim_{n\to\infty}\Co=\lim_{n\to\infty}\Ct
 =1+\frac{\gamma}{2(1-\gamma)}.
\]
\begin{center}
\begin{tabular}{lccccc}
\hline
Reward $R$ & $1$ & $n^{1/3}$ & $n^{1/2}$ & $n^{2/3}$ & $n^{3/4}$\\
\hline
Limiting constant & $1$ & $5/4$ & $3/2$ & $2$ & $5/2$\\
\hline
\end{tabular}
\end{center}
For example $R=n/\log n$ still satisfies $R=o(n)$, but the optimal constant is now asymptotic to $\log n/(2\log\log n)$.

\begin{corollary}[When a uniform constant exists]\label{cor:threshold}
For any sequence $R_n\ge1$ on the complete graph, the unpinned constants stay bounded if and only if there exists a fixed $\delta>0$ such that $R_n\le n^{1-\delta}$ eventually. The same equivalence holds for the worst constants over pinnings.
\end{corollary}
\begin{proof}
Sufficiency follows from the preceding formula for $R=o(n)$. The finitely many earlier systems have finite constants by comparison with the uniform product distribution on the support product (see Section~\ref{sec:delete}).

For necessity use the same event $E_{ij}$, now with any $R\ge1$. Symmetry gives $\mu(E_{ij})\le\mu_i(j)\le1/(n-1)$. The expected number of people choosing $i$ given the event is at most two. Consequently
\begin{equation}\label{lower}
 \Co\ge\frac{\log(n-1)}{2\log(2+n/R)} .
\end{equation}
If $\Co\le C$ then $R\le n/((n-1)^{1/(2C)}-2)$ once the denominator is positive. A fixed $\delta$, for example $1/(4C)$ for $C\ge1$, suffices eventually.
\end{proof}

\subsection{Tensorisation bounds from vertex deletion}\label{sec:delete}
We compare the sharp constant from Section~\ref{sec:sharp} with the
best bound that two vertex deletion inequalities can give for mutual
preferences. We then examine two examples with fixed rewards.

These inequalities underlie Shao and Shi's \href{\ssroot/optimal-coloring/Optimal/Step.lean}{\texttt{Optimal.pinnedAT\_step}, lines 83--111} at commit \texttt{1d16bbf}. We abstract the inequalities to finite distributions. Their step is for uniform colourings. Our examples test the extension of that step, and do not contradict their theorems.

A node of the deletion argument corresponds to a feasible pinning
$\tau$. Let $U$ be the set of free coordinates at this node and
write $k=|U|$. The comparison distribution $\nu$ can be any
distribution with $\operatorname{supp}(\nu)\subseteq
\operatorname{supp}(\mu^\tau)$.
Fix the terminal size $m$ in advance. We seek non-negative
coefficients $C_j$ such that $D\le\sum_{j\in U}C_j e_j$,
where $D=\KL{\nu}{\mu^\tau}$. The bound must hold at all
terminal nodes. At each node with $k>m$, choose $r_i\ge0$
with $P=\sum_{i\in U}r_i>1$. The coefficients may depend on
$\tau$ but must be independent of $\nu$. We require the \emph{weighted projection inequality}
\begin{equation}\label{delproj}
 \sum_{i\in U}r_i M_i\le D\qquad\text{for every admissible }\nu.
\end{equation}
Write $C_j^{i,a}$ for the child cost after revealing $X_i=a$. For each $i\ne j$, take $C_j^i\ge C_j^{i,a}$ for every feasible value $a$. The usual sufficient condition is the \emph{coordinatewise cost inequality}
\begin{equation}\label{deldrop}
 \sum_{i\ne j}r_i C_j^i\le (P-1)C_j\qquad(j\in U).
\end{equation}
We also consider the more flexible \emph{averaged cost inequality}
\begin{equation}\label{delavg}
 \sum_i r_i\,\E_{\nu_i}\sum_{j\ne i}C_j^{i,X_i}e_j^{i,X_i}
 \le (P-1)\sum_j C_j e_j\qquad\text{for every admissible }\nu.
\end{equation}
Here $e_j^{i,a}$ is the expected conditional relative entropy at $j$ for $\nu_i(a)>0$ after conditioning both $\nu$ and $\mu^\tau$ on $X_i=a$. Since $\E_{\nu_i} e_j^{i,X_i}=e_j$, the coordinatewise cost inequality~\eqref{deldrop} implies the averaged cost inequality~\eqref{delavg}. To see sufficiency, the chain rule~\eqref{eq:chain-rule} and induction bound $D-M_i$ by the expected child bound. Sum with weights $r_i$. By the weighted projection inequality~\eqref{delproj}, the resulting left side is at least $(P-1)D$. Now use the averaged cost inequality~\eqref{delavg} and divide by $P-1$.

\paragraph{A lower bound for either version.}
At each level choose a common next value such that the point mass on the corresponding constant configuration is feasible and has equal positive local costs. These costs are unchanged at the remaining free coordinates in every selected child. Write $A_k$ for the infimum of the average coefficient over nodes reachable by these choices at level $k$. Assume $A_m\ge1$, as holds in our full-support examples by choosing $\nu$ with density depending only on one nonconstant coordinate. The point-mass test of the averaged cost inequality~\eqref{delavg} at a parent gives
\[
 (P-1)\sum_{j\in U} C_j
 \ge\sum_i r_i\sum_{j\ne i}C_j^{i,a}\ge P(k-1)A_{k-1}.
\]
The same proof works if every free coordinate has its own prescribed value, with equal positive costs. Since $r_i\le1$ by a single-coordinate test of the weighted projection inequality~\eqref{delproj}, $P\le k$ in the examples. The logarithmic increment at each node satisfies
\begin{equation}\label{delratio}
 \log\frac{k^{-1}\sum_j C_j}{A_{k-1}}
 \ \ge\ \log\frac{1-1/k}{1-1/P}
 \ \ge\ \frac1P-\frac1k .
\end{equation}
A uniform bound at that size survives taking the infimum. The projection and cost inequalities can be tested with different comparison distributions because the same coefficients must pass both. This argument leaves open proofs using weights that depend on $\nu$, combining the two inequalities before bounding their errors, regrouping coordinates, or stopping on a larger structured class.

\paragraph{A useful comparison with independent coordinates.}\label{densitycomparison}
Suppose $\mu^\tau$ has density between $a>0$ and $b$ relative
to a product distribution. Its tensorisation constant is at most $b/a$.
Indeed, for $f\ge0$ the entropy functional under a distribution $\xi$
equals $\inf_{c>0}\E_\xi \dd(f,c)$. For the expected conditional
entropy at $i$, we minimise over positive functions of $X_{-i}$.
Both quantities therefore satisfy the same density bounds.
The product distribution has constant $1$ by the chain rule~\eqref{eq:chain-rule} and convexity. Apply these comparisons
to $f=\nu/\mu^\tau$. More generally, comparison with any distribution
satisfying approximate entropy tensorisation~\eqref{eq:et} with constant $C$ gives the bound $Cb/a$.

\subsubsection{The original model of mutual preferences}\label{sec:fixedcertificate}

On the complete graph each person has $n$ equally weighted options before rewards, including abstention. A reciprocated choice has weight $R\ge1$. We distinguish the best bound obtainable from the specified deletion inequalities from the optimal entropy tensorisation constant. Write $B_{n,m}(R)$ for the infimum, over certificates using the weighted projection inequality~\eqref{delproj} and the coordinatewise cost inequality~\eqref{deldrop} down to $m$ free coordinates, of the largest coefficient at the root. Terminal bounds must hold for all corresponding pinnings. The same conclusions hold for the averaged cost inequality~\eqref{delavg}. The lower bound uses the point-mass test, and the construction for the upper bound satisfies the stronger coordinatewise cost inequality~\eqref{deldrop}.

\begin{proposition}\label{prop:fixedcertificate}
Fix a terminal size $m\ge1$. For $\log R=o(\sqrt{\log n})$,
\[
 B_{n,m}(R)=(1+o(1))\sqrt R .
\]
In particular the limit for fixed $R$ is $\sqrt R$. For $R=n^\gamma$ with fixed $0<\gamma<1$, the lower bound
\[
 B_{n,m}(R)\ge (1-o(1))\left(\frac{n+1}{m+1}\right)^{\gamma/(2-\gamma)}
\]
holds even for varying $1\le m<n$. For fixed $m$, a sequence of rewards admits bounded certificates as $n$ grows if and only if the rewards stay bounded.
\end{proposition}

\begin{proof}
Put $L=\log n$ and $\alpha=R/n$. Initially assume $\alpha\le1/128$. For each feasible pinning $\tau$, let $p_i$ denote the updated probabilities before rewards, as in Section~\ref{sec:model}. We have
\begin{equation}\label{fcprior}
 (1+2\alpha)^{-1}p_i(a)\le\mu^\tau_i(a)\le(1+2\alpha)p_i(a).
\end{equation}
The first of the choice probability bounds~\eqref{prior} gives the lower estimate. If $a$ is a free neighbour of $i$, the full conditional formula gives
$\mu^\tau_i(a)\le p_i(a)(1+(R-1)\mu^\tau_a(i))$.
Here $\mu^\tau_a(i)\le2p_a(i)\le2/n$ by the two marginal inequalities preceding the choice probability bounds~\eqref{prior}. For any other option the conditional probability is at most $p_i(a)$.

\paragraph{Lower bound from a single reciprocated choice.}
Pin everyone outside the free set to abstain. For any two distinct free people $i,j$, every prior is still uniform. Pinning $X_i=j$ next changes the prior at $j$ for option $i$ to $R/(n+R-1)$. Applying the marginal probability bounds~\eqref{fcprior} twice gives
\[
 \mu^\tau(X_i=j,X_j=i)\ge
 \frac{R}{n(n+R-1)(1+2\alpha)^2}
 \ge \frac{R}{n^2(1+2\alpha)^3}.
\]
Let $\nu$ be $\mu^\tau$ conditioned on $X_i=j$ and $X_j=i$. With $x=\log(1+2\alpha)$, each of $M_i,M_j$ is at least $L-x$, and $D\le2L-\log R+3x$. Thus the weighted projection inequality~\eqref{delproj} gives
\[
 r_i+r_j\le\frac{2L-\log R+3x}{L-x}
 =\frac{2}{1+b_n},\qquad
 b_n=\frac{\log R-5x}{2L-\log R+3x}.
\]
At size $k>m$, summing over all pairs gives $P=\sum_i r_i\le k/(1+b_n)$. The configuration in which everyone abstains has local cost $\log n$ at every free coordinate. Along these restrictions the averaged cost inequality~\eqref{delavg} and the logarithmic increment bound~\eqref{delratio} give
\begin{equation}\label{fclower}
 \log B_{n,m}(R)\ge b_n\sum_{k=m+1}^n\frac1k .
\end{equation}
Indeed the logarithmic increment is at least $1/P-1/k\ge b_n/k$, and $A_m\ge1$. For fixed $m$ and $\log R=o(\sqrt L)$ the right side is $\tfrac12\log R+o(1)$. For $R=n^\gamma$ we have $b_n=\gamma/(2-\gamma)+O_\gamma(\alpha/L)$, and the harmonic sum is at least $\log((n+1)/(m+1))$. This proves the two lower bounds.

\paragraph{An upper bound on marginal divergence under every pinning.}
Suppose now that $w=1+\log R=o(\sqrt L)$. We will prove, uniformly over feasible pinnings $\tau$ and admissible distributions $\nu$,
\begin{equation}\label{fcEI}
 M:=\sum_i M_i\le (1+\varepsilon_n)D,\qquad
 \varepsilon_n=\frac{\log R}{2L}
      +O\left(\frac{(w+\log L)^2}{L^2}\right).
\end{equation}
Fix an order of the free coordinates. Write $X_{<i}$ for the
values preceding $i$. As in Section~\ref{sec:local}, let
$\nu_i^{<i}$ and $\pi_i^{<i}$ denote the conditional distributions
of $X_i$ given $X_{<i}$ under $\nu$ and $\mu^\tau$, respectively.
We average over the values of the preceding coordinates under $\nu$.
\[
 q_i=\E_\nu\pi_i^{<i},\qquad
 z_{jb}=\E_\nu|\nu_j^{<j}(b)-\pi_j^{<j}(b)|.
\]
Joint convexity, Pinsker's inequality~\eqref{eq:pinsker} and the chain rule~\eqref{eq:chain-rule} give
\begin{equation}\label{fcchain}
 \sum_i\KL{\nu_i}{q_i}\le D,\qquad
 \sum_{j,b}z_{jb}^2\le
 \sum_j\E_\nu\|\nu_j^{<j}-\pi_j^{<j}\|_1^2\le2D .
\end{equation}

\paragraph{A bound on prefix errors.}
Every conditional probability of any one option is between $1/(Rn)$ and $R/n$, since the $n$ weights in a full update are in $\{1,R\}$. Fix the event $X_i=a$. Let $U$ be the largest absolute change in its probability caused by requiring another free person to abstain, over all further pinnings leaving $i$ and that person free. Take $U=0$ if no such person exists.

Given any such prefix before $j$, put $\varphi_j(b)=\Pr_{\mu^\tau}(X_i=a\mid X_{<j},X_j=b)$ for $j<i$ in the order. The following comparison also works with any other pinning that leaves $i,j$ free. Changing $j$ from abstention to choosing a free $b$ multiplies the remaining weights by $1+(R-1)\1_{\{X_b=j\}}$. With $j$ abstaining, the probability of $X_b=j$ is at most $1/n$. The change in the probability of $X_i=a$ is therefore at most $\alpha$ times its absolute change on additionally conditioning on $X_b=j$. If $b=i$, the latter change is at most $\1_{\{a=j\}}+\alpha$. If $b\ne i$, choosing the abstaining $j$ has the same effect on the other free people as abstaining, so the latter change is at most $U$. A choice of a pinned person has no effect on anyone else. Averaging over the choice of $j$, which chooses $i$ with probability at most $\alpha$, gives
\[
 U\le\alpha^2(1+\alpha)+\alpha U,\qquad U\le3\alpha^2 .
\]
It follows that
\[
 |\varphi_j(b)-\varphi_j(0)|\le
 T_{ia,jb}:=\alpha\1_{\{b=i\}}(\1_{\{a=j\}}+\alpha)+3\alpha^3 .
\]
Set entries with $j$ not preceding $i$ to zero. Both the row sums and the column sums of $T$ are at most $\alpha+n\alpha^2+3n^2\alpha^3\le5R^3/n$.

Telescope the probability of $X_i=a$ under $\mu^\tau$ over the successive reveals before $i$, and average under $\nu$. Subtracting $\varphi_j(0)$ at each step gives
\[
 q_i(a)-\mu^\tau_i(a)=\sum_{j<i}\E_\nu\sum_b
 \big(\nu_j^{<j}(b)-\pi_j^{<j}(b)\big)\big(\varphi_j(b)-\varphi_j(0)\big).
\]
Thus $|q-\mu^\tau_{\rm marg}|\le Tz$ entrywise, where $\mu^\tau_{\rm marg}$ denotes the vector of all single-coordinate marginal probabilities. The Euclidean operator norm of $T$ is at most $5R^3/n$ by its row and column bounds. Using the bounds from the chain rule~\eqref{fcchain}, we obtain
\begin{equation}\label{fcerror}
 \sum_{i,a} h(q_i(a),\mu^\tau_i(a))
 \le Rn\sum_{i,a}(q_i(a)-\mu^\tau_i(a))^2
 \le \frac{50R^7}{n}D .
\end{equation}

\paragraph{Averaging over the order.}
Let $\mathcal P$ be the ordered pairs $(i,a)$ for which $a$ was free at the start and precedes $i$. Only these choices can have their prior weight increased by the prefix. The normalising sum of prior weights can only increase, so the marginal probability bounds~\eqref{fcprior} give, with $K=(1+2\alpha)^2$,
\[
 \frac{q_i(a)}{\mu^\tau_i(a)}\le
 \begin{cases}
 RK & (i,a)\in\mathcal P,\\
 K & (i,a)\notin\mathcal P.
 \end{cases}
\]
Use the scalar comparison~\eqref{scalar} with $u=\nu_i(a)$, $q=q_i(a)$, $v=\mu^\tau_i(a)$ and respective parameters
\[
 s=\frac{L-8w-5\log L}{\log(RK)+1/L},
 \qquad S=L^2 .
\]
For all sufficiently large $n$, $1\le s\le L^2$, $(RK)^s\le n\exp(-8w)L^{-5}$ and $K^S=1+o(1)$. Consequently the estimate on prefix errors~\eqref{fcerror} bounds the summed $\Lambda h$ terms by $O(D/L^3)$. Using the bounds from the chain rule~\eqref{fcchain} for the terms with coefficient one and for the $1/S$ terms gives
\[
 M\le (1+O(L^{-2}))D
 +\frac1s\sum_{(i,a)\in\mathcal P}\dd(\nu_i(a),q_i(a)).
\]
To remove the dependence of the summands on the order, apply the scalar comparison~\eqref{scalar} once more, interchanging $q_i(a)$ and $\mu^\tau_i(a)$. The ratio $\mu^\tau_i(a)/q_i(a)$ is at most $R^2$ by the full conditional bounds. With $s'=L/(8w)$ we have $(R^2)^{s'}\le n^{1/4}$. By the bound on prefix errors~\eqref{fcerror},
\[
 \sum_{(i,a)\in\mathcal P}\dd(\nu_i(a),q_i(a))
 \le (1+8w/L)\sum_{(i,a)\in\mathcal P}\dd(\nu_i(a),\mu^\tau_i(a))
       +o(D/L^2).
\]
In a uniform order each pair of initially free people occurs in $\mathcal P$ in the specified direction with probability $1/2$. All other terms are absent. The last sum of scalar divergences therefore has expectation at most $M/2$. Since
\[
 \frac1s=\frac{\log R}{L}+O\left(\frac{(w+\log L)^2}{L^2}\right),
\]
moving the resulting multiple of $M$ to the left proves the entropic independence bound~\eqref{fcEI}.

\paragraph{A certificate attaining the bound.}
Choose $\varepsilon_n\ge0$ as in the entropic independence bound~\eqref{fcEI}. At every size $k\ge2$ use $r_i=1/(1+\varepsilon_n)$ and the same cost $C_k$ at every free coordinate, with
\[
 C_1=1,\qquad
 C_k=\frac{k-1}{k-1-\varepsilon_n}C_{k-1}.
\]
For large $n$ we have $\varepsilon_n<1/2$, so $P>1$. The entropic independence bound~\eqref{fcEI} gives the weighted projection inequality~\eqref{delproj}. Direct substitution gives equality in the coordinatewise cost inequality~\eqref{deldrop}. Induction from one free coordinate supplies a valid terminal estimate at $m$. Finally
\[
 \log C_n=\sum_{j=1}^{n-1}-\log(1-\varepsilon_n/j)
 =\varepsilon_n(L+O(1))+O(\varepsilon_n^2)
 =\tfrac12\log R+o(1).
\]
Together with the certificate lower bound~\eqref{fclower} this proves the asserted asymptotic.

For fixed $m$, bounded rewards therefore admit bounded certificates for all sufficiently large $n$. Conversely, bounded certificates imply bounded tensorisation constants. Corollary~\ref{cor:threshold} then gives $R\le n^{1-\delta}$ eventually for some fixed $\delta>0$. In this range $\alpha\to0$ and the certificate lower bound~\eqref{fclower} implies that $\log B_{n,m}(R)$ diverges along any subsequence on which $R\to\infty$. Hence the rewards must be bounded.
\end{proof}

\subsubsection{A binary majority bonus}\label{sec:majority-bonus}

Give each of $n$ voters a sign $X_i\in\{-1,+1\}$. A non-negative total vote earns a single bonus of two, with ties counted in favour of the positive sign. The distribution is
\[
 \mu(x)\ \propto\ 1+\1_{\{\sum_i x_i\ge0\}}.
\]
Both the alphabet and the ratio between the largest and smallest weights are independent of $n$.

\begin{proposition}\label{majoritybonus}
The majority distribution has entropy tensorisation constant at most two after every pinning. For any fixed terminal size $m\ge1$, the average initial coefficient in a deletion proof satisfying the weighted projection inequality~\eqref{delproj} and either the coordinatewise cost inequality~\eqref{deldrop} or the averaged cost inequality~\eqref{delavg} is $\Omega_m(n^{1/8})$. The projection and cost inequalities must use the same weights $r_i$ at a given node for every admissible $\nu$.
\end{proposition}

\begin{proof}
Under every pinning the density relative to the uniform product distribution on the remaining signs has maximum-to-minimum ratio at most two. The comparison on page~\pageref{densitycomparison} gives the stated tensorisation bound.

\paragraph{A sequence of revealed signs.}
At a node with $k$ free voters let $s_k$ be the sum of the pinned signs. We prescribe the next sign $b_k$ independently of which voter is revealed. Put $k_0=\lfloor n/2\rfloor$. For large $n$ we can choose the first $n-k_0$ signs so that $s_{k_0}$ is an integer of the required parity within one of $-\sqrt{k_0}$. From then on we maintain
\[
 |s_k+\sqrt{k}|\le1.
\]
Indeed $|s_k+\sqrt{k-1}|\le 1+\sqrt{k}-\sqrt{k-1}\le2$, so one of the choices $s_{k-1}=s_k\pm1$ has the desired property. All these pinnings have positive probability.

\paragraph{What the projection forces.}
Let $\tau$ denote the pinning at this node. Let $T$ be the sum of the $k$ free signs and $P=\sum_i r_i$ over the free coordinates. Apply the weighted projection inequality~\eqref{delproj} to the distribution $\nu$ with density $1+u(T-\E_{\mu^\tau} T)$ relative to $\mu^\tau$ for small $u$. Divide by $u^2/2$ and let $u$ tend to zero. The second-order expansion of relative entropy gives
\[
 \sum_i r_i\Var_{\mu^\tau}(\E_{\mu^\tau}[T\mid X_i])\le\Var_{\mu^\tau} T .
\]
By exchangeability $\operatorname{Cov}_{\mu^\tau}(T,X_i)=\Var_{\mu^\tau}(T)/k$. Every function of a binary sign is affine in that sign, hence
\[
 \Var_{\mu^\tau}(\E_{\mu^\tau}[T\mid X_i])
 =\frac{(\Var_{\mu^\tau} T)^2}{k^2\Var_{\mu^\tau} X_i},
 \qquad P\le\frac{k^2}{\Var_{\mu^\tau} T}.
\]
We also have $P\le k$ at every level, since testing the weighted projection inequality~\eqref{delproj} with a nonconstant density depending only on $X_i$ gives $r_i\le1$.

\paragraph{The effect of the bonus.}
Under the uniform product distribution, $Z_k=T/\sqrt{k}$ converges in distribution to a standard normal random variable. At each prescribed node, $\mu^\tau$ reweights this product distribution by $1+\1_{\{Z_k\ge -s_k/\sqrt{k}\}}$. For $k\le k_0$ the threshold lies within $1/\sqrt{k}$ of one. Thus the first two moments of $Z_k$ converge to those of a standard normal reweighted by $1+\1_{\{Z\ge1\}}$. This holds along every sequence of such nodes as $k$ tends to infinity, since the normal has no atom at one and the product fourth moment is $3-2/k$.

Let $\phi$ denote the standard normal density and $Q=\int_1^\infty\phi(z)\,dz$. Integration gives
$\int_1^\infty z\phi(z)\,dz=\phi(1)$ and
$\int_1^\infty z^2\phi(z)\,dz=Q+\phi(1)$. The limiting expectation and second moment are therefore $h$ and $1+h$, where $h=\phi(1)/(1+Q)$. Since $0.16<h<0.25$, the limiting variance $1+h-h^2$ exceeds $1+1/8$. There is an absolute $k_*$ such that
\[
 \Var_{\mu^\tau} T\ge (1+1/8)k,\qquad
 \frac1P-\frac1k\ge\frac{1}{8k}
 \quad\text{for } k_*\le k\le k_0 .
\]

\paragraph{Why averaging over the revealed sign still incurs the loss.}
At each node test the cost inequality with the point mass on the configuration in which every free voter has the prescribed next sign $b_k$. By exchangeability the local costs are equal and positive. Revealing any one voter gives $b_k$ with certainty under this point mass and leaves each other local cost unchanged, because the values of all other coordinates stay fixed. Thus the averaged cost inequality~\eqref{delavg} gives the same summed bound as the coordinatewise cost inequality~\eqref{deldrop} on these children. The point mass and the small perturbation used in the projection test may differ because the coefficients are fixed before choosing $\nu$.

Take $A_k$ to be the infimum of the average coefficient over nodes reached by the prescribed signs in all possible deletion orders. Each selected child belongs to the next such family. By the logarithmic increment bound~\eqref{delratio}, the increment is at least $1/(8k)$ for $\max\{m+1,k_*\}\le k\le k_0$ and nonnegative at all other levels. Starting from $A_m\ge1$ we obtain
\[
 \log A_n\ge\frac18\sum_{k=\max\{m+1,k_*\}}^{\lfloor n/2\rfloor}\frac1k
 =\frac18\log n-O_m(1).
\]
This proves the lower bound.
\end{proof}

The example uses a single global interaction. It demonstrates a limitation of the two separate inequalities in the deletion proof, even when direct comparison with a product distribution suffices for tensorisation.
\subsubsection{A fixed pair reward with several choices per person}\label{sec:dyad}
Here the model changes. Each person may choose \emph{any subset} of the other people. The variable $X_i=(X_{ij}:j\ne i)$ is the row of choices made by person $i$. Each directed bit is zero or one. Each reciprocal pair gets reward two, exactly once. Thus
\[
 \mu(x)\propto\prod_{i<j}2^{x_{ij}x_{ji}}.
\]
Each coordinate is the entire row of choices of one person.
An update chooses a person uniformly and resamples that row.
The $n$ coordinates comprise $n(n-1)$ bits, so each coordinate
has $2^{n-1}$ possible values.

\begin{proposition}\label{dyad}
After any row pinning, entropy tensorises over the free rows with constant at most two. On the complete graph with $n\ge 2$ vertices, a proof satisfying the weighted projection inequality~\eqref{delproj} and either the coordinatewise cost inequality~\eqref{deldrop} or the averaged cost inequality~\eqref{delavg} requires an average root coefficient at least $((n+1)/(m+1))^{1/6}$.
\end{proposition}
\begin{proof}
The reference distribution factors over unordered pairs. A free pair has probabilities $(1,1,1,2)/5$ in the order $00,01,10,11$. A pair with a pinned endpoint is just a one-bit factor. By comparison with independent bits, each factor has entropy constant at most two.

Expand the joint divergence by revealing the independent factors in a fixed order. Apply the bound for each factor to the conditional distribution under $\nu$ given the preceding factors. For the cost of $X_{ij}$ this conditions on earlier factors and its mate $X_{ji}$ if free. Add all the remaining bits outside row $i$ to that conditioning. Under $\mu^\tau$, the conditional distribution of $X_{ij}$ depends only on its mate, so by convexity this can only increase the expected cost. Within row $i$ the terms now sum exactly to $e_i$ by the chain rule~\eqref{eq:chain-rule} in the inherited order. This proves the bound, including after any pinning.

For the lower bound, leave all previously deleted rows pinned to zero. For a free pair $i,j$, let $Y,Z$ be the centred, variance-one versions of $X_{ij},X_{ji}$. Each raw bit has probability $3/5$ of being one and their joint probability is $2/5$. Their correlation is $\xi=1/6$. Use density $1+u(Y+Z)$ for small $u$ in the weighted projection inequality~\eqref{delproj}. After division by $u^2/2$ the joint divergence tends to $2(1+\xi)$, while the two row divergences tend to $(1+\xi)^2$ each by binary regression. Thus $r_i+r_j\le2/(1+\xi)$. Summing over pairs gives $P\le k/(1+\xi)$. The point mass on all-zero rows has equal local costs $(n-1)\log2$. Apply the logarithmic increment bound~\eqref{delratio} and sum $1/(6k)$ over $k=m+1,\ldots,n$.
\end{proof}
The entropy bound gives $O(n\log(n/\varepsilon))$ row updates by entropy contraction~\eqref{eq:entropy-contraction} since the initial divergence is at most $\binom n2\log 5$. Each direct update samples $n-1$ bits. The example compares proofs for the specified rows. Regrouping the variables into independent pairs removes the obstruction.

\paragraph{Reducing the size of each alphabet.}
For large $n$ arrange the people on a cycle. Give each person an edge to the $h=\lfloor (\log_2 n)/2\rfloor$ nearest people in each direction. Use the same model only on these edges. This graph is connected and $2h$-regular, so there are $2^{2h}\le n$ possible choices per person. The entropy upper bound is unchanged. At every node with deleted rows fixed to zero, the all-zero point mass has equal local costs $2h\log 2$ at the remaining free coordinates. Thus the logarithmic increment bound~\eqref{delratio} applies to either cost inequality.

The free vertices with $r_i>6/7$ form an independent set by the pair test. The cyclic gaps between such vertices are at least $h+1$, so there are at most $s=\lfloor n/(h+1)\rfloor$ of them. Thus $P\le(6k+s)/7$. For $k>s$,
\[
 \frac1P-\frac1k\ge\frac{k-s}{k(6k+s)}
 \ge\frac1{6k}-\frac{7s}{36k^2}.
\]
For fixed $m$, summation from $s+1$ to $n$ gives a loss of order at least $(\log n)^{1/6}$, even with the averaged cost inequality~\eqref{delavg}.

\section*{Interpretation and open questions}
\addcontentsline{toc}{section}{Interpretation and open questions}
The common criterion uses conditional distributions after pinnings. The two ways of verifying it exploit different features of those distributions. For colourings we use bounded total direct influence to select small regular blocks and control the combined effect of exceptional vertices. In mutual preferences, a person can choose at most one recipient. Tracking that recipient controls the column sums even when the sum of separately maximised pairwise influences grows.

\paragraph{What the separations establish.}
For a fixed reward in the original one-choice model the deletion recurrence gives a bounded coefficient. For a growing reward the same recurrence can lose a diverging factor. The fixed-bonus examples show that growth of the interaction weight is unnecessary in other systems. Both have more elementary entropy proofs. Neither establishes that random restrictions are the only way to avoid the loss.

\paragraph{What remains open.}
One open question is whether we can obtain a separation combining a bounded alphabet, fixed pairwise interactions, a connected interaction graph after restriction, and an essential use of the general influence criterion in the upper bound. Another is to determine whether a deletion proof that combines its projection and cost estimates can match the sharp entropy constant for single choices.

\paragraph{Sources and verification.}
This draft uses the exact weighted projection statement in \href{\ssroot/optimal-coloring/Optimal/Field/Projected.lean}{\texttt{Optimal.Field.projected}} and compares with \href{\ssroot/optimal-coloring/Optimal/Step.lean}{\texttt{Optimal.pinnedAT\_step}}. Both are linked at the same commit as the \href{\ssroot/paper/v3.pdf}{Shao--Shi v3 announcement}. Their formal development does not certify the arguments in this manuscript. The averaged chain rule~\eqref{eq:chain-rule} has a precedent in \href{https://arxiv.org/pdf/1507.02803\#page=9}{Marton, proof of Theorem~1}. See also \href{https://arxiv.org/pdf/2106.04105}{Anari et al., Theorem~5} on entropic independence and \href{https://arxiv.org/pdf/2011.02075}{Chen, Liu and Vigoda, Lemmas 2.3 and 2.5} on random blocks and entropy. A full literature and priority assessment remains separate.

\appendix
\begingroup
\setlength{\parskip}{2pt}
\setlength{\abovedisplayskip}{6pt plus 2pt minus 3pt}
\setlength{\belowdisplayskip}{6pt plus 2pt minus 3pt}
\setlength{\belowdisplayshortskip}{4pt plus 2pt minus 2pt}
\section{Reversibility and non-negative eigenvalues of
Glauber dynamics}
\label{App:GL}

\begin{definition}[Reversibility]
\label{Def:reversibility}
A Markov chain with transition matrix $P$ and stationary
distribution $\mu$ is said to be \emph{reversible} with
respect to $\mu$ if, for every $x,y\in\mathcal X$,
\[
    \mu(x)P(x,y)=\mu(y)P(y,x).
\]
These equalities are referred to as the
\emph{detailed balance equations}.
\end{definition}

Let $\mu$ be a distribution on a finite product space and
let $\mathcal X=\operatorname{supp}(\mu)$. Write $P_i$
for the transition matrix of the heat-bath update at
coordinate $i$. The transition matrix of random-scan
Glauber dynamics is
\[
    P=\frac{1}{n}\sum_{i=1}^n P_i.
\]
Both properties follow from a single observation about
the configurations immediately before and after an update.

\paragraph{Reversibility.}

Fix $i$. Draw $X$ from $\mu$ and let $Y$ be the
configuration obtained by updating coordinate $i$ of $X$.
The two configurations agree outside $i$. Conditional
on $X_{-i}$, the values $X_i$ and $Y_i$ are independent
draws from the same distribution
$\mu_i(\cdot\mid X_{-i})$. Hence interchanging $X$
and $Y$ leaves their joint distribution unchanged.
For all $x,y\in\mathcal X$, this gives
\[
    \mu(x)P_i(x,y)
    =\Pr(X=x,Y=y)
    =\Pr(X=y,Y=x)
    =\mu(y)P_i(y,x).
\]
Averaging over $i$ gives detailed balance for $P$.
In particular, $\mu$ is stationary.

\paragraph{The action of an update on a function.}

Let $f:\mathcal X\to\mathbb R$ assign a real number to
each configuration. We view $f$ as a column vector with
one entry per configuration. The entry of $P_i f$ at $x$
is the expected value of $f$ after updating $i$ from $x$.
Thus
\[
    (P_i f)(x)
    =\sum_{y\in\mathcal X} P_i(x,y)f(y)
    =\mathbb E_\mu[f(X)\mid X_{-i}=x_{-i}].
\]

\paragraph{Non-negative eigenvalues.}

For the pair $(X,Y)$ above, conditional independence
and the equality of the two conditional distributions
give
\begin{align*}
    \mathbb E_\mu[f(X)(P_i f)(X)]
    &=\mathbb E[f(X)f(Y)]\\
    &=\mathbb E_\mu\!\left[
        \bigl(\mathbb E_\mu[f(X)\mid X_{-i}]\bigr)^2
      \right]\\
    &\geq 0.
\end{align*}

By reversibility, $P$ is self-adjoint in the inner
product
\[
    \langle f,g\rangle_\mu
    =\mathbb E_\mu[f(X)g(X)].
\]
Its eigenvalues are therefore real. For any eigenvalue
$\lambda$, choose a non-zero real eigenfunction $f$
with $Pf=\lambda f$. Averaging the preceding identity
over $i$ gives
\[
    \lambda\,\mathbb E_\mu[f(X)^2]
    =\frac{1}{n}\sum_{i=1}^n
      \mathbb E_\mu\!\left[
        \bigl(\mathbb E_\mu[f(X)\mid X_{-i}]\bigr)^2
      \right]
    \geq 0.
\]
Since $\mu$ is positive on $\mathcal X$, we have
$\mathbb E_\mu[f(X)^2]>0$, so $\lambda\geq 0$.

Consequently, if the chain is irreducible and has
at least two states,
\[
    \operatorname{gap}_*(P)
    =\operatorname{gap}(P)
    =1-\lambda_2,
    \qquad
    t_{\mathrm{rel}}
    =\frac{1}{1-\lambda_2}.
\]

\par\endgroup
\clearpage
\section{A full-support counterexample}
\label{App:full-support}

Fix $n\geq 2$ and put $u=2^{-n}$. Let $X_1$ be a fair bit.
Given $X_1$, let $X_2$ agree with $X_1$ with probability
$1-u$ and disagree with probability $u$. Thus
\[
    \mu_{12}(00)=\mu_{12}(11)=\frac{1-u}{2},
    \qquad
    \mu_{12}(01)=\mu_{12}(10)=\frac{u}{2}.
\]
The remaining $n-2$ bits are independent fair bits,
independent of the first pair. The resulting distribution
$\mu$ assigns positive probability to every configuration
in $\{0,1\}^n$, so single-coordinate \GL is irreducible.

\paragraph{Uniform entropic independence.}
Fix any pinning and write $\nu$ for the conditional
distribution on the free coordinates. If both $X_1$ and
$X_2$ are free, put them in one block. Put each remaining
free coordinate in a block of its own. The blocks are
independent under $\nu$, and each block has size at most two.

Let $\rho$ be any distribution on the free coordinates.
For $i$ in a block $B$, the data processing inequality gives
$\KL{\rho_i}{\nu_i}\leq \KL{\rho_B}{\nu_B}$.
Applying the product bound from Section~\ref{Sec:intro-human}
to the blocks gives
\[
    \sum_i \KL{\rho_i}{\nu_i}
    \leq \sum_B |B|\,\KL{\rho_B}{\nu_B}
    \leq 2\sum_B \KL{\rho_B}{\nu_B}
    \leq 2\KL{\rho}{\nu}.
\]
Thus entropic independence~\eqref{eq:ei} holds with $A=2$ after every pinning.

\paragraph{A lower bound on the tensorisation constant.}
Return to the unpinned distribution $\mu$. Let
$E=\{X_1=X_2=0\}$ and take $\rho=\mu(\cdot\mid E)$.
Conditioning on $E$ gives
$D=\log(1/\mu(E))=\log(2/(1-u))$.
Under $\rho$, the first bit is always zero. Under $\mu$,
given that the second bit is zero, the first bit is zero
with probability $1-u$. The same calculation applies to the
second bit. The conditional distributions of all other bits are
unchanged. Hence
\[
    e_1=e_2=\log\frac{1}{1-u},
    \qquad e_i=0\quad (i\geq 3).
\]
Substituting into approximate entropy tensorisation~\eqref{eq:et} and using
$\log(1/(1-u))\leq u/(1-u)\leq 2u$, we obtain
\[
    C\geq \frac{\log(2/(1-u))}{2\log(1/(1-u))}
    \geq \frac{\log 2}{4u}
    = \frac{\log 2}{4}\,2^n.
\]

\paragraph{A lower bound on the mixing time.}
Start \GL from any $x\in E$. A joint update of the first
two bits would produce $11$ with probability $(1-u)/2$.
A single-coordinate update leaves $E$ only if we select one
of the first two bits (probability $2/n$) and resample it
as $1$ (conditional probability $u$). Thus the probability
of leaving $E$ at each step while in $E$ is $2u/n$.
For every integer $0\leq t\leq n/(16u)$,
\[
    P^t(x,E)\geq
    \Pr\bigl(X^{(s)}\in E\text{ for all }0\leq s\leq t
        \mid X^{(0)}=x\bigr)
    =\left(1-\frac{2u}{n}\right)^t
    \geq 1-\frac{2ut}{n}\geq\frac78.
\]
Since $\mu(E)=(1-u)/2<1/2$, the total variation distance
from stationarity is at least $P^t(x,E)-\mu(E)>3/8$.
It follows that
\[
    t_{\mathrm{mix}}(1/4)>\frac{n}{16u}=\frac{n2^n}{16}.
\]
\clearpage

\phantomsection
\addcontentsline{toc}{section}{References}

\newcommand{\etalchar}[1]{$^{#1}$}

\end{document}